\documentclass[aps,prx,reprint,amsmath,amssymb,nofootinbib,longbibliography,floatfix]{revtex4-2}

\usepackage{silence}
\usepackage{graphicx}
\usepackage{booktabs}
\usepackage{multirow}
\usepackage{mathtools}
\usepackage{braket}
\usepackage{bbm}
\usepackage{algorithmic}
\usepackage{placeins}
\usepackage{hyperref}

\hypersetup{colorlinks=true, linkcolor=blue, citecolor=blue, urlcolor=blue}

\makeatletter
\newcounter{algorithm}
\newcommand*{\algorithmname}{Algorithm}
\newcommand*{\fps@algorithm}{tbp}
\newcommand*{\ftype@algorithm}{4}
\newcommand*{\ext@algorithm}{loa}
\newcommand*{\fnum@algorithm}{\algorithmname~\thealgorithm}
\expandafter\newbox\csname fbox@\ftype@algorithm\endcsname
\expandafter\setbox\csname fbox@\ftype@algorithm\endcsname\hbox{}
\long\def\alg@makecaption#1#2{\hrule height.8pt depth0pt\kern2pt\noindent{\bfseries #1}~#2\par\kern2pt\hrule\kern2pt}
\newenvironment{algorithm}[1][tbp]{\let\@makecaption\alg@makecaption\@float{algorithm}[#1]\raggedright}{\par\kern2pt\hrule\relax\end@float}
\let\HQ@check@deferlist@stuck\check@deferlist@stuck
\def\check@deferlist@stuck#1{\ifx#1\do@startpage\else\HQ@check@deferlist@stuck#1\fi}
\makeatother

\newcommand{\pittsburgh}{\texttt{ibm\_\allowbreak pittsburgh}}

\begin{document}

\title{Holographic Quantum Recurrent Neural Networks\texorpdfstring{\\}{} for Single-Shot Generative Modeling}

\author{Jiwon Choi}
\email{w@yonsei.ac.kr}
\author{Chae-Yeun Park}
\email{chae-yeun@yonsei.ac.kr}
\affiliation{School of Integrated Technology, Yonsei University, Seoul, Republic of Korea}

\date{\today}

\begin{abstract}
We introduce the holographic quantum recurrent neural network (HQRNN), a parameterized quantum circuit architecture for generative modeling and sequential forecasting.
The HQRNN partitions qubits into data and hidden registers coupled via cross-register Ising-$ZZ$ interactions.
Partial measurement of the data register induces a non-unitary update of the unmeasured hidden register, establishing an intrinsic recurrent memory mechanism even without explicit time-encoding or measurement-feedback loops.
Such an architecture enables modeling a classically intractable probability distribution even in a short-depth limit.
In noiseless simulation, the HQRNN attains the best balance between novelty and coverage of the data distribution among six classical generative models with matched parameter budgets.
Trained on real IBM hardware, it generates human-recognizable, downsampled MNIST images of the digits 0 and 1 using only 14 qubits, without any classical post-processing.
We further extend our model to time-series forecasting by encoding binary representations of the rates of change into computational basis states.
Such an encoding enables single-shot inference: with a depth-1 circuit of only 78 trainable parameters, the HQRNN attains the highest total return and directional accuracy on two financial time series among classical statistical baselines.
\end{abstract}

\maketitle

\section{Introduction}
\label{sec:intro}

Quantum machine learning (QML) aims to use near-term quantum hardware for machine learning tasks that are intractable or inefficient for classical computers.
Its central primitive is the parameterized quantum circuit (PQC), a quantum ansatz whose parameters are updated by a classical optimizer~\cite{cerezo2021vqa,benedetti2019pqc,bharti2022nisq}.
On noisy intermediate-scale quantum (NISQ) devices~\cite{preskill2018nisq}, which have tens to hundreds of qubits without full error correction, PQC-based models can represent probability distributions over exponentially large Hilbert spaces at hardware-compatible circuit depths.
Together with the probabilistic nature of quantum measurement, this makes PQCs a natural candidate for generative modeling.

Quantum generative models have been pursued along several directions, including quantum circuit Born machines~\cite{liu2018differentiable,benedetti2019generative}, quantum Boltzmann machines~\cite{amin2018qbm}, and quantum generative adversarial networks (GANs)~\cite{lloyd2018qgan,dallaire2018qgan,sekwao2025ionqqgan}.
However, many of these models rely so heavily on classical pre- and post-processing that their quantum contribution becomes unclear, or they cannot be executed on physical quantum hardware~\cite{schuld2022quantum,cerezo2022challenges,gujju2024quantum}.
Models that do run entirely on quantum hardware have mostly been demonstrated on simple, low-dimensional distributions such as the \texttt{Bars-and-Stripes} dataset~\cite{benedetti2019generative,hamilton2019generative}.
Furthermore, extending these models to structured, multi-modal distributions remains challenging due to training instabilities~\cite{anschuetz2022quantum}, mode collapse~\cite{salimans2016improved}, and the absence of effective loss functions that are both differentiable and robust to finite-shot noise~\cite{liu2018differentiable,gretton2012kernel}.

Sequential modeling presents an additional opportunity for quantum architectures.
Classically, gated recurrent units (GRUs)~\cite{cho2014gru} and long short-term memory (LSTM)~\cite{hochreiter1997lstm} networks are widely used to model temporally correlated data.
Quantum approaches to temporal data include quantum reservoir computing~\cite{fujii2017qrc,kutvonen2020qrc,fry2023qrc,mujal2023qrc}, which uses fixed quantum dynamics as a feature map, and vartional quantum recurrent neural network (vQRNN) by \citet{takaki2021learning}, which utilizes the joint time-evolution between data and hidden qubits to model temporal correlation.
More recently, Li~et~al.~\cite{li2023qrnn} proposed the quantum recurrent neural network, a hardware-efficient model in which partial measurement of a data register induces a non-unitary update of a hidden register, providing a measurement-driven recurrent memory.
However, Li~et~al.~\cite{li2023qrnn} encodes min--max-normalized values $x\in[0,1]$ as rotation angles $\arccos x$ and predicts the next value from the expectation value of a single-qubit observable.
Each prediction therefore requires many shots, and since each shot leaves the hidden register in a different state, the memory effect of partial measurement is averaged out.
Moreover, copying the same value onto every data qubit severely limits the expressivity of the encoding.

In this paper, we introduce the \emph{holographic quantum recurrent neural network} (HQRNN), which addresses these limitations.
Instead of a uniform nearest-neighbor coupling, the HQRNN uses register-specific entanglement topologies motivated by the holographic simulation of two-dimensional (2D) shallow circuits~\cite{kim2017holographic}: ring couplings within each register and cross-register Ising-$ZZ$ couplings between them.
This connectivity lets the HQRNN represent classically intractable distributions even at shallow depth: in Sec.~\ref{sec:hard_dist}, we show that a specific parameter choice reproduces the output distribution of a 2D instantaneous quantum polynomial-time (IQP) circuit, which is hard to sample from classically.
In practice, this entanglement, combined with successive partial measurements, lets the circuit identify the current time step and carry memory across the sequence.

The HQRNN also removes the shot overhead noted above for the quantum recurrent neural network by using single-shot readout.
Unlike the expectation-value readout of Li~et~al.~\cite{li2023qrnn}, which must be estimated from repeated circuit executions, the HQRNN uses the bitstring measured on the data register at each step directly as its output.
For image generation, each bitstring is one row of a binary image, so the whole image is recovered by stacking the consecutive mid-circuit measurement outcomes.
For time-series forecasting, we introduce binary decomposition encoding (BDE), which maps each rate of change to a computational basis state, so that a single shot yields one prediction; the encoding range is set by a hyperparameter rather than by the historical data, and rates beyond this range are clipped.

To train the HQRNN, we introduce Gap-Matching maximum mean discrepancy (MMD), which suppresses mode collapse by constraining the inter-class distance, and the find--fight--flee mode scheduler (FFF-mode scheduler), a learning-rate scheduler that switches between exploration, exploitation, and escape modes to escape spurious local minima.
With these techniques, the HQRNN attains the best balance between novelty and coverage among six classical generative models with matched parameter budgets in generating the handwritten digits 0 and 1.
For forecasting, a depth-1 circuit with only 78 trainable parameters attains the highest total return and directional accuracy on two financial time series among classical statistical baselines.
Because the HQRNN has no auxiliary classical machine learning components, every loss evaluation and every sample can be obtained on quantum hardware, with only the parameter updates computed classically: a 14-qubit generator trained in this way on the IBM Heron r3 processor \pittsburgh{} produces recognizable digits without classical post-processing.

The rest of this paper is organized as follows.
Section~\ref{sec:related} reviews related work, and Sec.~\ref{sec:method} introduces the HQRNN architecture, its classical hardness, and the common training framework.
Sections~\ref{sec:gen_model} and~\ref{sec:ts_pred} present image generation and time-series forecasting, respectively.
We conclude with final remarks in Sec.~\ref{sec:conclusion}.

\section{Related Work}
\label{sec:related}

\subsection{Quantum Generative Models}

Quantum circuit Born machines~\cite{liu2018differentiable} represent probability distributions as the measurement probabilities of a parameterized quantum circuit, which is trainable by minimizing the kernelized MMD~\cite{gretton2012kernel}.
Benedetti~et~al.~\cite{benedetti2019generative} established the Bars-and-Stripes dataset as a canonical benchmark for such models and demonstrated that entanglement is a necessary resource for learning structured image distributions.
Quantum GANs~\cite{lloyd2018qgan,dallaire2018qgan,sekwao2025ionqqgan} extend the adversarial framework to quantum generators or discriminators, offering theoretical speedups in certain regimes and hardware demonstrations on trapped-ion devices.
Quantum Boltzmann machines~\cite{amin2018qbm} define Gibbs distributions over parameterized Hamiltonians; while expressive, their training \textit{and} inference are expensive even on fault-tolerant hardware~\cite{wiebe2019qbm}.
Our work extends Born-machine-style training to a recurrent architecture.
Moving beyond a na\"{i}ve one-qubit-per-pixel mapping, we partition the quantum system into dedicated data qubits for active generation and hidden qubits for maintaining spatial memory.
By repeatedly reusing these qubits across multiple time steps, the model iteratively synthesizes structured sequential data, such as images, row by row.

\subsection{Quantum Recurrent Models and Time-Series Forecasting}

Several quantum architectures have been proposed for sequential modeling.
Bausch~\cite{bausch2020qrnn} introduced an early quantum recurrent neural network using quantum neurons and amplitude amplification to implement nonlinearity.
Li~et~al.~\cite{li2023qrnn} established a more hardware-efficient template in which data and hidden registers are coupled by parameterized gates, with partial measurement of the data register providing the recurrent update.
The Quantum Recurrent Unit~\cite{wu2026qru} reduces circuit overhead further by sharing parameters across time steps, achieving constant depth.

In the specific domain of time-series forecasting, PQC-based models~\cite{emmanoulopoulos2022qml} have been shown to match classical bidirectional LSTM (BiLSTM) networks on deterministic signals with noise using far fewer parameters.
Hybrid quantum-classical approaches combine PQCs with classical networks, either by realizing the recurrent core as a PQC controlled by a classical feedforward network~\cite{xu2025hybrid} or by integrating a PQC into an LSTM network for stock price prediction~\cite{kea2024hybrid}.
Quantum reservoir computing~\cite{kutvonen2020qrc,fry2023qrc,mujal2023qrc} takes a different route, training only a classical readout layer on top of fixed quantum dynamics, achieving competitive performance on financial and chaotic time series while avoiding full PQC optimization, although this performance relies on accurately estimated expectation values (Appendix~\ref{App:QuantumBaselines}).

However, inference from such QML models often relies on the expectation value of a Pauli operator, which requires many measurement shots, as we also observe for quantum baselines of the same size as the HQRNN (Sec.~\ref{sec:ts_results} and Appendix~\ref{App:QuantumBaselines}).
Each shot requires a full execution of the circuit followed by a readout, which on superconducting processors is much slower than a gate: on the IBM Heron r3 processor \pittsburgh{} used in this work, for example, a readout instruction lasts about $2.6~\mu\mathrm{s}$, roughly 30 times the duration of a two-qubit controlled-$Z$ (CZ) gate (about $90~\mathrm{ns}$)~\cite{barron2026observable}.
This inference overhead is therefore one of the main bottlenecks for running QML models on real hardware.
While recent work has begun addressing the shot overhead problem---notably Yomo~\cite{yomo2025}, which replaces the expectation-value readout with probability aggregation for single-shot classification---this approach is not directly applicable to tasks other than classification.
In contrast to the expectation-value readout of Li~et~al.~\cite{li2023qrnn}, the HQRNN directly uses the bitstring obtained from a single measurement shot.
In generative modeling, we interpret this bitstring as a row of a binary image; for sequential data, we interpret it as a binary encoding of a rate of change.
This enables single-shot inference, with an encoding range that is set by a hyperparameter rather than by the historical data.

\begin{figure*}
\centering
\includegraphics[width=\linewidth]{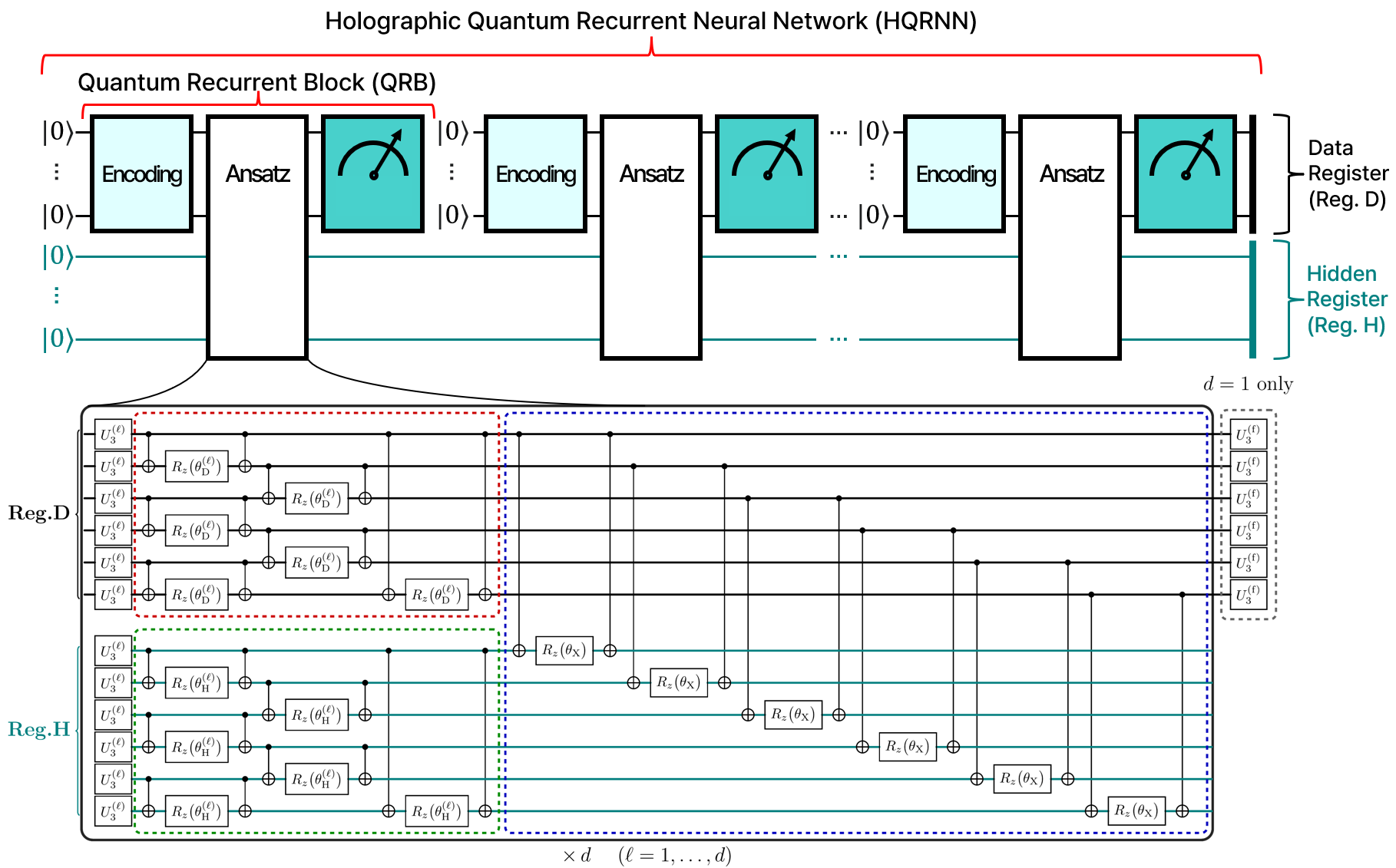}
\caption{Architecture of the HQRNN.
The qubits are partitioned into a data register (Reg.D) and a hidden register (Reg.H).
In each recurrent step, ring couplings within Reg.D (red dashed) and Reg.H (green dashed) and cross-register $ZZ$ couplings (blue dashed) form the ansatz, after which Reg.D is measured and Reg.H is carried over to the next step.
Each $ZZ$ coupling is drawn as a controlled-NOT (CNOT)--$R_z$--CNOT sequence, and the ansatz layer is repeated $d$ times; the final $U_3$ layer on Reg.D (gray dashed) is used only for $d=1$.}
\label{fig:architecture}
\end{figure*}

\section{Method}
\label{sec:method}

\subsection{Architecture}
\label{sec:architecture}

Our architecture builds upon the quantum recurrent neural network introduced by Li~et~al.~\cite{li2023qrnn}.
As illustrated in Fig.~\ref{fig:architecture}, the circuit partitions qubits into two functional registers: a data register (Reg.D) and a hidden register (Reg.H).
Reg.D serves as the observable subsystem in which input data are encoded; partial measurements are restricted to Reg.D to extract the readout at each time step, corresponding to the next predicted value in a time-series task or to the next row of pixels in an image-generation task.
Following Ref.~\cite{li2023qrnn}, we call one recurrent step a quantum recurrent block (QRB); it consists of data encoding, the parameterized ansatz, and the measurement of Reg.D (Fig.~\ref{fig:architecture}).

The parameterized quantum circuit (ansatz) employs Ising-$ZZ$ entangling gates to establish intra-register ring couplings within Reg.D and Reg.H, alongside cross-register $ZZ$ couplings between the two to enable information transfer.
Under this entanglement topology, partial measurement of Reg.D collapses its state for readout while inducing a conditional, non-unitary update of Reg.H (Appendix~\ref{App:MeasurementDynamics}).
Section~\ref{sec:TS} verifies this mechanism directly: when every step receives the same input, Reg.H alone allows the circuit to produce a different target at each step (Fig.~\ref{fig:time_separability}).
By propagating this memory, the network acquires \emph{temporal discrimination}, i.e., the ability to identify the position of the current measurement within the sequence, without auxiliary qubits or explicit time-encoding parameters.
Using this positional awareness, our model can synthesize full sequential data (e.g., images) through consecutive partial measurements from a single initial state (e.g., $\ket{0}$).

\subsection{Generating Classically Hard Distributions with HQRNN}
\label{sec:hard_dist}

When the depth $d$ of the ansatz is polynomially large, the circuit is universal, and the circuit can generate a classically hard probability distribution~\cite{aaronson2005quantum}.
This is because the output probability of a universal circuit can encode \#P-hard problems, and classically sampling from such a distribution implies the collapse of the polynomial hierarchy, which is widely believed not to be true~\cite{hangleiter2023computational,arute2019quantum}.

\begin{figure}
\centering
\includegraphics[width=\linewidth]{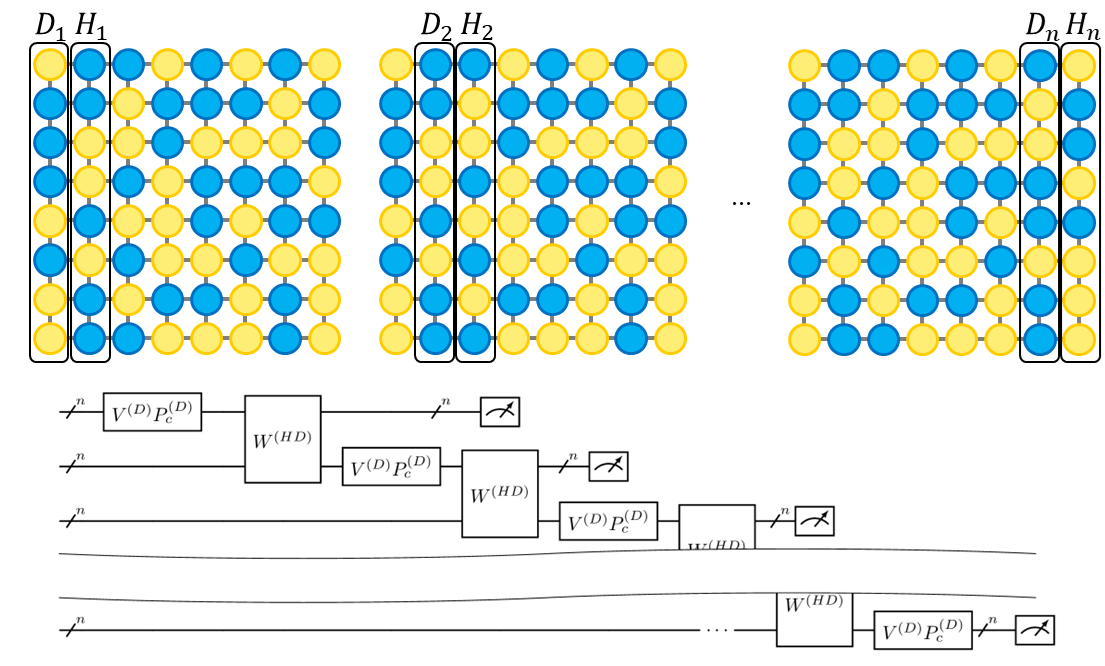}
\caption{Mapping of the 2D IQP circuit onto the HQRNN.
Top: square lattice of Architecture~I of Ref.~\cite{bermejo2018architectures}, in which blue and yellow dots indicate the two values of the phase $\beta_{r,c}\in\{0,\pi/4\}$; boxes mark the two columns held by Reg.D and Reg.H at successive recurrent steps.
Bottom: using the commutativity of its gates, the IQP circuit is rearranged into a column-by-column sequence, in which each wire carries one column of $n$ qubits.
With SWAP gates added between the data and hidden qubits, the HQRNN implements this sequence at constant depth per QRB.}
\label{fig:iqp-hqrnn}
\end{figure}

However, with the HQRNN, even a short-depth circuit of $d=O(1)$ can generate a classically hard distribution.
This is because the HQRNN can model a two-dimensional IQP circuit whose sampling problem is still classically hard.
We consider Architecture~I of Ref.~\cite{bermejo2018architectures}, depicted in Fig.~\ref{fig:iqp-hqrnn}.
Let $\Lambda_{n,m}$ be an $n\times m$ square lattice with $N=nm$ vertices, and write $q_{r,c}$ for the qubit in row $r$ and column $c$.
For a random phase configuration $\boldsymbol{\beta}=\{\beta_{r,c}\}$, with $\beta_{r,c}\in\{0,\pi/4\}$, the circuit prepares
\begin{align}
\ket{\Psi_{\boldsymbol{\beta}}} = \left(\prod_{\langle u,v\rangle\in E(\Lambda_{n,m})} \mathrm{CZ}_{u,v}\right) \bigotimes_{r=1}^{n}\bigotimes_{c=1}^{m} \ket{+_{\beta_{r,c}}}, \label{eq:iqp_target_state}
\end{align}
where $\ket{+_{\beta}}=(\ket{0}+e^{i\beta}\ket{1})/\sqrt{2}$.
All qubits are then measured in the $X$ basis.
If $\mathbf{x}=(\mathbf{x}_1,\ldots,\mathbf{x}_m)$ denotes the measurement outcomes grouped by columns, the target distribution is
\begin{equation}
p_{\mathrm{IQP}}(\mathbf{x}\mid\boldsymbol{\beta}) = \left| \left(\bigotimes_{c=1}^{m}{}_X\!\bra{\mathbf{x}_c}\right) \ket{\Psi_{\boldsymbol{\beta}}} \right|^2. \label{eq:iqp_target_probability}
\end{equation}

The two-dimensional circuit in Eq.~\eqref{eq:iqp_target_state} can be executed holographically, one column at a time.
We use $n$ data qubits $D_1,\ldots,D_n$ and $n$ hidden qubits $H_1,\ldots,H_n$.
The hidden register stores the active boundary column, whereas the data register is reset and reused to introduce the next column.
Define
\begin{align}
P_c^{(D)} &=\bigotimes_{r=1}^{n} U_3^{(D_r)}\!\left(\frac{\pi}{2},\beta_{r,c},\pi\right), \label{eq:iqp_column_preparation}\\
V^{(D)} &=\prod_{r=1}^{n-1}\mathrm{CZ}_{D_r,D_{r+1}}, \qquad W^{(HD)}=\prod_{r=1}^{n}\mathrm{CZ}_{H_r,D_r}, \label{eq:iqp_column_entanglers}\\
S^{(HD)} &=\prod_{r=1}^{n}\mathrm{SWAP}_{H_r,D_r}. \label{eq:iqp_transversal_swap}
\end{align}
Here, $P_c^{(D)}\ket{0}^{\otimes n}$ prepares column $c$, $V^{(D)}$ creates its vertical lattice edges, $W^{(HD)}$ creates the horizontal edges connecting it to the preceding column, and $S^{(HD)}$ exchanges the roles of the two registers.

The first QRB applies $S^{(HD)}V^{(D)}P_1^{(D)}$; its data-register measurement acts only on the initial dummy state and is discarded.
For $c=2,\ldots,m$, the $c$th QRB applies
\begin{equation}
Q_c=S^{(HD)}W^{(HD)}V^{(D)}P_c^{(D)}, \label{eq:iqp_recurrent_block}
\end{equation}
followed by an $X$-basis measurement and reset of Reg.D.
Immediately before the swap, Reg.H contains column $c-1$ and Reg.D contains column $c$, with every horizontal interaction between them already applied.
The swap therefore transfers the completed column $c-1$ to Reg.D for measurement and leaves column $c$ in Reg.H as the boundary state for the next QRB.
After the $m$th QRB, one final swap transfers the last hidden column to Reg.D for readout.

This construction preserves not only the final state but the full joint measurement distribution.
Indeed, a column is measured only after all quantum gates incident on that column have been applied.
All later gates act exclusively on the remaining unmeasured columns, so each column measurement may be advanced to the corresponding recurrent step without changing any joint probability.
Equivalently, an induction over the columns shows that, conditioned on $\mathbf{x}_1,\ldots,\mathbf{x}_{c-1}$, Reg.H stores exactly the unnormalized boundary state obtained by contracting the first $c-1$ $X$-basis outcomes in the original two-dimensional circuit.
Consequently, for every fixed $\boldsymbol{\beta}$ and every output string $\mathbf{x}$,
\begin{equation}
p_{\mathrm{HQRNN}}(\mathbf{x}\mid\boldsymbol{\beta}) =p_{\mathrm{IQP}}(\mathbf{x}\mid\boldsymbol{\beta}). \label{eq:hqrnn_iqp_distribution_equality}
\end{equation}
Drawing $\boldsymbol{\beta}$ from the random ensemble prescribed in Architecture~I therefore reproduces its complete sampling experiment.

All operations above belong to the HQRNN gate family.
In particular,
\begin{equation}
\mathrm{CZ}_{a,b} =e^{i\pi/4} R_z^{(a)}\!\left(\frac{\pi}{2}\right) R_z^{(b)}\!\left(\frac{\pi}{2}\right) R_{zz}^{(a,b)}\!\left(-\frac{\pi}{2}\right), \label{eq:cz_from_rzz}
\end{equation}
and the local $R_z$ rotations can be absorbed into neighboring $U_3$ gates.
Moreover, a transversal swap is synthesized from three parallel controlled-NOT (CNOT) layers, with $\mathrm{CNOT}_{a\rightarrow b}=(I_a\otimes H_b)\mathrm{CZ}_{a,b} (I_a\otimes H_b)$.
The vertical nearest-neighbor gates require two even--odd layers, the horizontal gates form one parallel layer, and all row-wise swaps are parallel.
Hence, each QRB requires a constant ansatz depth $d=d_0$, independent of $n$ and $m$.
The holographic construction uses $2n$ physical qubits and $m+O(1)$ recurrent steps, exchanging the $nm$-qubit spatial width of the original circuit for recurrent depth~\cite{kim2017holographic}.

This complexity result shows that the family of output distributions of the HQRNN contains classically hard distributions.
Complete details on the correspondence between our HQRNN model and 2D IQP circuits are provided in Appendix~\ref{App:HolographicIQP}.

\subsection{Common Training Framework}
\label{sec:related_training}

For training the HQRNN, we use the following framework for both target tasks: image generation and sequential forecasting.

\paragraph{Training objectives and optimization}
Training PQC-based generative models faces three compounding challenges that jointly motivate our framework.

First, since gradient magnitudes decay exponentially \textit{on average} with the number of qubits in deep PQCs~\cite{mcclean2018barren,wang2021noise}, the parameters must be initialized carefully~\cite{zhang2022escaping,park2024hamiltonian}.
However, no such initialization scheme is known for complex loss functions such as the MMD we use here, and even with good initialization, the loss landscape can be rugged, with many spurious local minima~\cite{you2021exponentially}.

Second, standard negative log-likelihood (NLL)~\cite{goodfellow2016deep} is impractical under finite-shot constraints: an outcome that is not observed has zero empirical probability, so that the loss diverges.
Maximum mean discrepancy (MMD)~\cite{gretton2012kernel} with the radial basis function (RBF) kernel $k(x,x')=\exp(-\gamma\|x-x'\|^2)$ avoids this divergence, as it compares sets of samples rather than per-outcome log-probabilities and therefore remains finite for any number of shots.
With exact probabilities in noiseless simulation, NLL is well defined, and we use it in Sec.~\ref{sec:TS}.
For samples $\{x_i\}_{i=1}^{n_P}$ drawn from $P$ and $\{y_j\}_{j=1}^{n_Q}$ drawn from $Q$, the empirical estimator is
\begin{multline}
\widehat{\mathrm{MMD}^2}(P,Q) = \frac{1}{n_P^2}\sum_{i,j} k(x_i,x_j) \\
- \frac{2}{n_P n_Q}\sum_{i,j} k(x_i,y_j) + \frac{1}{n_Q^2}\sum_{i,j} k(y_i,y_j).
\end{multline}
Crucially, the RBF kernel is characteristic---$\mathrm{MMD}(P,Q)=0 \Leftrightarrow P=Q$~\cite{gretton2012kernel}---guaranteeing that the global minimum of the loss coincides with exact distribution matching.

Third, even with a suitable loss, multi-modal generative models~\cite{goodfellow2014gan,salimans2016improved} are prone to mode collapse, where the generator concentrates on a subset of the target distribution.
Standard MMD provides no inter-class geometric constraint, leaving this failure mode unaddressed.
Separately, the non-convex loss landscapes of PQCs can cause fixed schedules such as cosine annealing~\cite{loshchilov2017sgdr} to converge prematurely to suboptimal minima.
These two limitations---distributional collapse and optimization stagnation---motivate the Gap-Matching MMD with inter-class regularization, which we introduce below for image generation, and the FFF-mode scheduler.

\paragraph{FFF-mode scheduler}
To address the rugged, non-convex loss landscapes of parameterized quantum circuits~\cite{you2021exponentially,anschuetz2022quantum}, we introduce the FFF-mode scheduler [Fig.~\ref{fig:results1}(b)], a dynamic state machine with three operating modes:
\begin{itemize}
\item \emph{Find Mode (exploration):} Cosine annealing with warm restarts, as in stochastic gradient descent with warm restarts (SGDR)~\cite{loshchilov2017sgdr}, performs a global search to locate promising loss basins.
\item \emph{Fight Mode (exploitation):} Upon detecting a new global best, a sharp loss drop, or sustained high loss volatility, the learning rate is reduced and decayed exponentially to exploit the identified basin.
\item \emph{Flee Mode (escape):} If progress stagnates beyond a patience threshold, the learning rate is linearly increased to escape the stagnation region before returning to Find Mode.
\end{itemize}
The transition logic and the complete algorithm of the FFF-mode scheduler are detailed in Appendix~\ref{App:pse}.

\subsection{Evaluating Time Separability}
\label{sec:TS}

\begin{figure}[t]
\centering
\includegraphics[width=\linewidth]{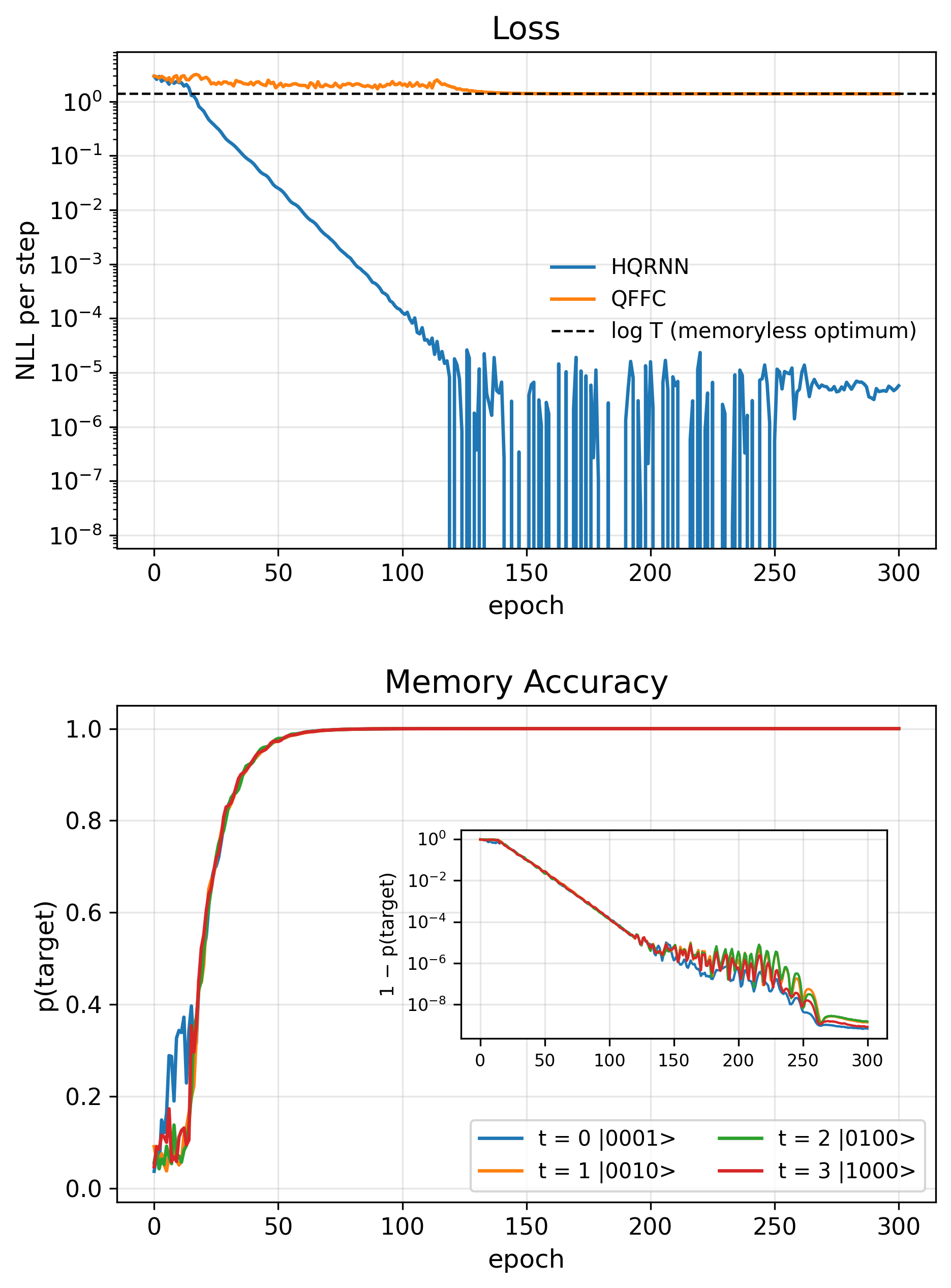}
\caption{Time separability of the HQRNN ($n_D=n_H=T=4$).
(a)~Per-step NLL of the memory-driven HQRNN and of a quantum feed-forward circuit (QFFC) without Reg.H.
The dashed line marks the memoryless optimum $\log T$ [Eq.~\eqref{eq:memoryless_bound}].
(b)~Probability of the target bitstring at each step $t$ for the memory-driven HQRNN.
Inset: $1-p(\mathrm{target})$ on a logarithmic scale.
}
\label{fig:time_separability}
\end{figure}

We first test whether Reg.H alone can make otherwise identical time steps distinguishable.
We use $n_D=n_H=4$ qubits and $T=4$ time steps.
The target at step $t\in\{0,\ldots,T-1\}$ is the bitstring with a single 1 at position $t$, i.e., $\ket{0001}$, $\ket{0010}$, $\ket{0100}$, and $\ket{1000}$, so that consecutive targets differ only in the position of the 1.
The HQRNN is operated in the memory-driven mode: Reg.D is reset to $\ket{0}^{\otimes n_D}$ at the beginning of every step, so that the data input is identical at every step, and only Reg.H, which carries the post-measurement state of the previous step, can differ between steps.
We compare the results with a quantum feed-forward circuit (QFFC) of the same depth $d$ that has only data qubits: encoding layers, single-qubit gates, and intra-register $ZZ$ couplings, without a hidden register.
Both circuits are trained in noiseless simulation to minimize the per-step negative log-likelihood (NLL) of the target sequence, $-\frac{1}{T}\sum_{t}\log p(\mathbf{x}_t\mid\mathbf{x}_{<t})$, where $\mathbf{x}_t$ denotes the target bitstring at step $t$.

Without Reg.H, the circuit applies the same operation to the same input at every step and therefore produces the same output distribution $p$ at every step.
Since the $T$ targets are distinct outcomes of this single distribution, $\sum_t p(\mathbf{x}_t)\le 1$, and Jensen's inequality gives
\begin{equation}
-\frac{1}{T}\sum_{t=0}^{T-1}\log p(\mathbf{x}_t) \;\ge\; -\log\!\left(\frac{1}{T}\sum_{t=0}^{T-1}p(\mathbf{x}_t)\right) \;\ge\; \log T, \label{eq:memoryless_bound}
\end{equation}
with equality when $p(\mathbf{x}_t)=1/T$ for every $t$.
We refer to $\log T$ as the memoryless optimum.
Figure~\ref{fig:time_separability}(a) shows that the QFFC converges to this bound, whereas the NLL of the memory-driven HQRNN decreases by about five orders of magnitude within the first 120 epochs.
Correspondingly, the probability of the target bitstring of the HQRNN approaches unity at every step [Fig.~\ref{fig:time_separability}(b)], and $1-p(\mathrm{target})$ continues to decrease, to about $10^{-9}$ at epoch 300, long after $p(\mathrm{target})$ appears saturated (inset).

This near-perfect discrimination implies that the states of Reg.H entering different steps become nearly orthogonal.
Let $\ket{h_t}$ denote the state of Reg.H entering step $t$, conditioned on the preceding targets, and let $\varepsilon_t=1-p(\mathbf{x}_t\mid\mathbf{x}_{<t})$.
Because Reg.D enters every step in the same state and the circuit parameters are shared across steps, the probability of observing $\mathbf{x}_t$ for a hidden state $\ket{h}$ is $\bra{h}E_t^\dagger E_t\ket{h}$, where $E_t = \braket{\mathbf{x}_t|U|0^{n_D}}$ is an operator acting on Reg.H and $U$ is the circuit acting on the data and hidden qubits in one time step.
Since $\mathbf{x}_s\neq\mathbf{x}_t$ for $s\neq t$, $\bra{h_s}E_t^\dagger E_t\ket{h_s}\le\varepsilon_s$, so the trace distance between the two hidden states is at least $1-\varepsilon_s-\varepsilon_t$, and
\begin{equation}
|\braket{h_s|h_t}|^2 \le 1-(1-\varepsilon_s-\varepsilon_t)^2 \le 2(\varepsilon_s+\varepsilon_t). \label{eq:orthogonality_bound}
\end{equation}
As $p(\mathrm{target})\to1$, the hidden states at different steps therefore become mutually orthogonal: Reg.H acts as an internal clock, and time separability is achieved through Reg.H alone.

\section{HQRNN for Image Generation}
\label{sec:gen_model}

\subsection{Row-Wise Generative Modeling}
\label{sec:rowwise}

We apply the HQRNN framework to the generation of \(7{\times}7\) binary images, extending beyond established quantum generative benchmarks such as the Bars-and-Stripes problem~\cite{benedetti2019generative}.
Rather than mapping a single pixel to a single qubit, we adopt a row-wise strategy in which a single measurement of Reg.D ($n_D=7$) yields one complete image row, while Reg.H retains the spatial context across the seven steps.

The input of Reg.D at each step can be chosen in three ways.
In the \emph{teacher-forcing} mode, Reg.D is reset before every step and loaded with the preceding row of a training image; the circuit must therefore receive classical data at every step, and each training sequence requires its own circuit instance.
In the \emph{memory-driven} mode, Reg.D is reset to $\ket{0}^{\otimes n_D}$ at every step, so that temporal information is carried by Reg.H alone (Sec.~\ref{sec:TS}).
In the \emph{autoregressive} mode, the row generated at one step serves as the input of the next step.
Because a $Z$-basis measurement leaves each data qubit in the computational basis state of the measured bit, which is exactly the encoding of that bit (Appendix~\ref{App:BDE}), the next QRB acts directly on the post-measurement state, without reset, re-encoding, or classical feed-forward.
The QRBs therefore unroll into a single static circuit in which one shot yields one complete image.
Reloading the measured row through classical control would add classical feed-forward and re-encoding to the mid-circuit measurement at every step.
On superconducting hardware, a feed-forward operation adds a classical latency of several hundred nanoseconds~\cite{baumer2024qft}, during which Reg.H idles, on top of the readout itself, which already takes about 30 times longer than a two-qubit gate~\cite{barron2026observable}.
On trapped-ion hardware, two-qubit gates and state detection both take tens to hundreds of microseconds~\cite{bruzewicz2019trapped}, so this overhead is less pronounced.
Throughout this work, images are generated in the autoregressive mode.

\begin{figure*}
\centering
\includegraphics[width=\linewidth]{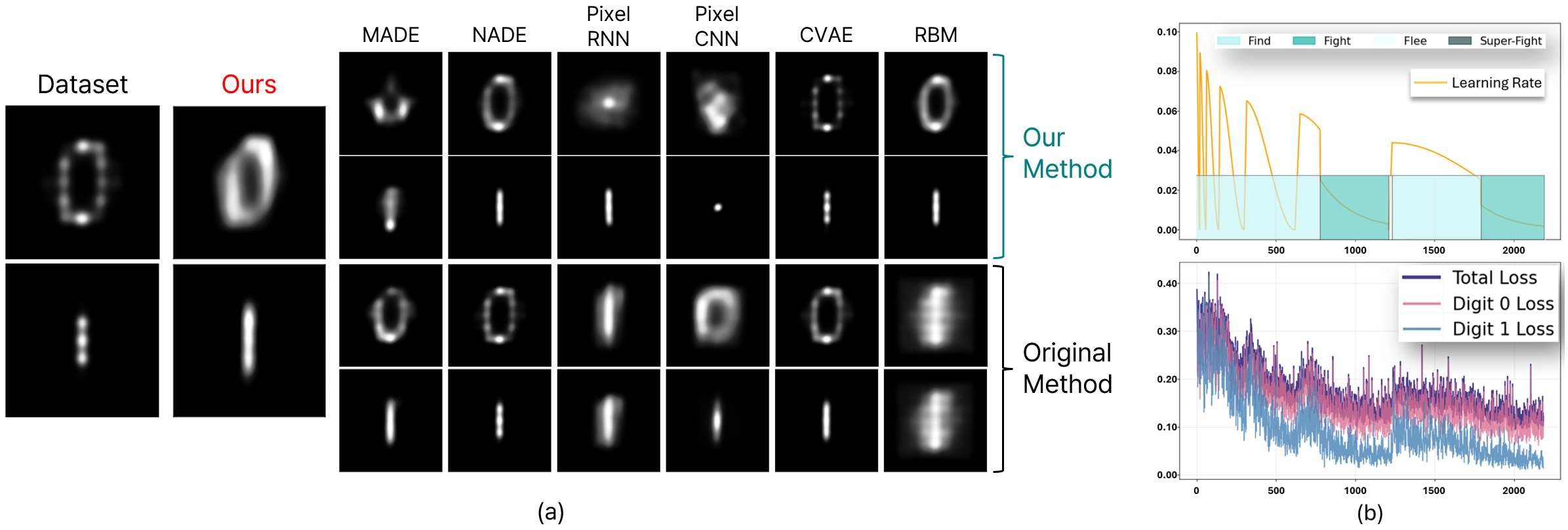}
\caption{Digit generation in noiseless simulation.
(a)~KDE-stacked samples of the digits 0 and 1 for the training data (Dataset), the HQRNN (Ours), and six classical baselines.
Each baseline is trained with the proposed framework (Our Method, upper two rows) and with its native training objective (Original Method, lower two rows).
(b)~Learning rate, shaded by the mode of the FFF-mode scheduler (top), and total and per-class losses (bottom) during training of the HQRNN.}
\label{fig:results1}
\end{figure*}

Because every shot samples the Born distribution of the circuit, the HQRNN generates a different image in each shot.
The model learns the distribution of each row conditioned on the preceding rows, which it accesses through Reg.D and Reg.H, so sampled rows can recombine into images that do not appear in the training set instead of reproducing training images verbatim.
Whether such recombinations are both novel and faithful to the data is quantified by the novelty and coverage metrics (Sec.~\ref{sec:gen_setup}); the classical baselines that attain the highest coverage in Table~\ref{tab:fair_comparison} have markedly lower novelty (Sec.~\ref{sec:gen_results}).
For qualitative inspection, we align the generated binary samples by their center of mass, stack them, and render the stack with kernel density estimation (KDE), which reveals the underlying density of the generated distribution [Fig.~\ref{fig:results1}(a) and Fig.~\ref{fig:hardware} (bottom)].

\begin{table*}
\centering
\caption{Ablation of the proposed training components in digit generation.
Each row below the first removes one component from the full model.
The best value in each column is shown in bold.}
\label{tab:ablation}
\begin{tabular}{@{}lccccccc@{}}
\toprule
Model Variant & CNN Acc & BFD & Hamming Div. & Uniqueness & Novelty & Coverage & H-Mean \\
& (\%) $\uparrow$ & $\downarrow$ & (\%) $\uparrow$ & (\%) $\uparrow$ & (\%) $\uparrow$ & (\%) $\uparrow$ & $\uparrow$ \\
\midrule
Ours (Full) & \textbf{89.85} & \textbf{2.32} & 18.65 & 49.45 & 84.90 & \textbf{60.57} & \textbf{70.70} \\
w/o Gap-Matching & 83.22 & 2.68 & 17.02 & 57.70 & \textbf{90.26} & 57.83 & 70.49 \\
w/o MMD Loss & 85.38 & 3.28 & \textbf{21.23} & \textbf{76.43} & 88.99 & 52.24 & 65.83 \\
w/o FFF-mode scheduler & 86.96 & 2.55 & 20.05 & 68.27 & 85.87 & 56.61 & 68.23 \\
w/o Adaptive Class Weighting & 88.28 & 2.68 & 17.92 & 63.49 & 81.57 & 52.64 & 63.99 \\
\bottomrule
\end{tabular}
\end{table*}

\begin{table*}
\centering
\caption{Comparison of the HQRNN with six classical generative models of 410--420 parameters each, all trained with the proposed framework.
The best value in each column is shown in bold.}
\label{tab:fair_comparison}
\begin{tabular}{@{}lccccccc@{}}
\toprule
Model & CNN Acc & BFD & Hamming Div. & Uniqueness & Novelty & Coverage & H-Mean \\
& (\%) $\uparrow$ & $\downarrow$ & (\%) $\uparrow$ & (\%) $\uparrow$ & (\%) $\uparrow$ & (\%) $\uparrow$ & $\uparrow$ \\
\midrule
Ours (HQRNN) & 89.85 & 2.32 & \textbf{18.65} & 49.45 & 84.90 & 60.57 & \textbf{70.70} \\
MADE & 80.48 & 2.36 & 14.20 & \textbf{57.76} & 97.99 & 31.71 & 47.91 \\
NADE & \textbf{99.18} & 0.88 & 9.87 & 48.81 & 55.17 & 73.78 & 63.13 \\
PixelRNN & 88.77 & 3.33 & 9.47 & 45.02 & 58.04 & 33.03 & 42.10 \\
PixelCNN & 79.32 & 3.97 & 10.58 & 24.92 & \textbf{99.88} & 8.94 & 16.42 \\
CVAE & 95.89 & \textbf{0.30} & 10.05 & 12.79 & 38.51 & \textbf{86.99} & 53.39 \\
RBM & 98.90 & 0.90 & 9.37 & 47.62 & 55.08 & 66.26 & 60.16 \\
\bottomrule
\end{tabular}
\end{table*}

\subsection{Training for Multimodal Image Generation}

\paragraph{Gap-Matching MMD}
As mentioned in Sec.~\ref{sec:related_training}, we use MMD as our base empirical loss.
With the per-class MMD alone, however, the model exhibits a bias toward the relatively easier class when generating the digits 0 and 1: training favors digit~1, and the features of the two classes mix, producing ambiguous blended shapes rather than clear individual digits.
The per-class MMD compares each generated class only with the data of the same class and imposes no inter-class constraint.

To address this, we introduce a Gap-Matching regularization term.
For class \(c\in\{0,1\}\) with complement \(\bar{c}\), the class-specific loss is:
\begin{align}
L_c &= \mathrm{MMD} \left(P^{(c)},Q^{(c)}\right) \nonumber \\
&\quad + \lambda \left(\mathrm{MMD}\!\left(P^{(c)}, Q^{(\bar{c})}\right) - \mathrm{MMD}_{\mathrm{target}}\right)^{\!2} \label{eq:gap_loss}
\end{align}
where \(P\) and \(Q\) denote the generated and real distributions, \(\mathrm{MMD}_{\mathrm{target}}=\mathrm{MMD}(Q^{(0)},Q^{(1)})\) is the precomputed inter-class distance of the real data, and \(\lambda\) is a penalty weight.
By squaring the gap, this formulation ensures positivity and a self-annealing signal: the correction vanishes as the inter-class distance approaches \(\mathrm{MMD}_{\mathrm{target}}\).
The gap term thus constrains the inter-class distance in addition to the shape of the individual classes.
It leaves the global minimum of the loss unchanged (Lemma~E.2 in Appendix~\ref{App:GapMMD}) and acts as a regularizer of the training path that counteracts the collapse toward the easier class.

\paragraph{Adaptive Class Weighting}
To address unequal per-class loss magnitudes, we employ Adaptive Class Weighting via a LogSumExp-based total loss:
\begin{equation}
L_{\mathrm{total}} = \frac{1}{k}\log\!\left(\exp(kL_0)+\exp(kL_1)\right) \label{eq:lse_loss}
\end{equation}
where \(k\) is a temperature parameter.
As \(k\) increases, \(L_{\mathrm{total}}\) approximates \(\max(L_0,L_1)\), dynamically assigning greater gradient weight to the class with the higher loss.
By forcing the optimizer to focus heavily on the harder class early in training and smoothly transitioning to a balanced optimization as the loss gap narrows, this active rebalancing further mitigates mode collapse for both classes.

\subsection{Experimental Setup}
\label{sec:gen_setup}

\paragraph{MNIST preprocessing}
For image generation, we use the Modified National Institute of Standards and Technology (MNIST) dataset~\cite{lecun1998mnist}, specifically sourced from the Digits Mini Dataset~\cite{movsisyan2023digits} and the MNIST Handwritten Digits collection~\cite{achahboun2023mnist} available on Kaggle.
Images are downscaled by a factor of 4 along each side, from \(28{\times}28\) to \(7{\times}7\) pixels, and binarized at a threshold of 0.5 to produce \(7{\times}7\) binary matrices.
We use only the digits 0 and 1, which form the two classes of the class-conditional generation task.

\paragraph{Baselines}
For digit generation, we compare against six classical generative models: the masked autoencoder for distribution estimation (MADE)~\cite{germain2015made} and the neural autoregressive distribution estimator (NADE)~\cite{uria2016nade} (autoregressive), PixelRNN and PixelCNN~\cite{oord2016pixel} (spatially structured autoregressive), the conditional variational autoencoder (CVAE)~\cite{sohn2015cvae} (latent variable), and the restricted Boltzmann machine (RBM)~\cite{hinton2012rbm} (energy-based).
All classical models are constrained to approximately 410--420 parameters.
For the qualitative visualization presented in Fig.~\ref{fig:results1}(a), each classical model is shown under two training protocols: (i)~the proposed framework (Gap-Matching MMD, FFF-mode scheduler, and Adaptive Class Weighting); and (ii)~each model's native training objective.

\paragraph{Evaluation metrics}
For the generative task, performance is assessed across three dimensions: (1)~\emph{Generation Quality}, measured by CNN accuracy (structural validity via a pretrained convolutional neural network (CNN) classifier implemented in Flax~\cite{flax2020}) and binary Fr\'{e}chet distance (BFD), the Fr\'{e}chet distance~\cite{heusel2017fid} evaluated directly on the binary pixel vectors; (2)~\emph{Sample Diversity}, quantified by Hamming diversity and uniqueness; and (3)~\emph{Meaningful Generalization}, assessed by novelty, coverage~\cite{naeem2020reliable}, and their harmonic mean H-mean.
All metrics are defined in Appendix~\ref{App:EvalMetrics} and evaluated at the checkpoint with the lowest training loss.

\subsection{Results}
\label{sec:gen_results}

\paragraph{Ablation study}
Table~\ref{tab:ablation} presents the ablation study.
The full model achieves the best scores on CNN accuracy, BFD, coverage, and H-mean.
Removing Gap-Matching causes a pronounced drop in CNN accuracy, consistent with the inter-class geometric constraint being essential for separating the two digit classes during training.
Replacing MMD with NLL improves raw diversity metrics (Hamming diversity, uniqueness) but degrades quality and H-mean, reflecting NLL's tendency to spread probability over many outcomes at the expense of sample fidelity.
Removing the FFF-mode scheduler or Adaptive Class Weighting each produces measurable degradation in H-mean, confirming that all four components contribute complementary benefits.

\begin{figure}[t]
\centering
\includegraphics[width=\linewidth]{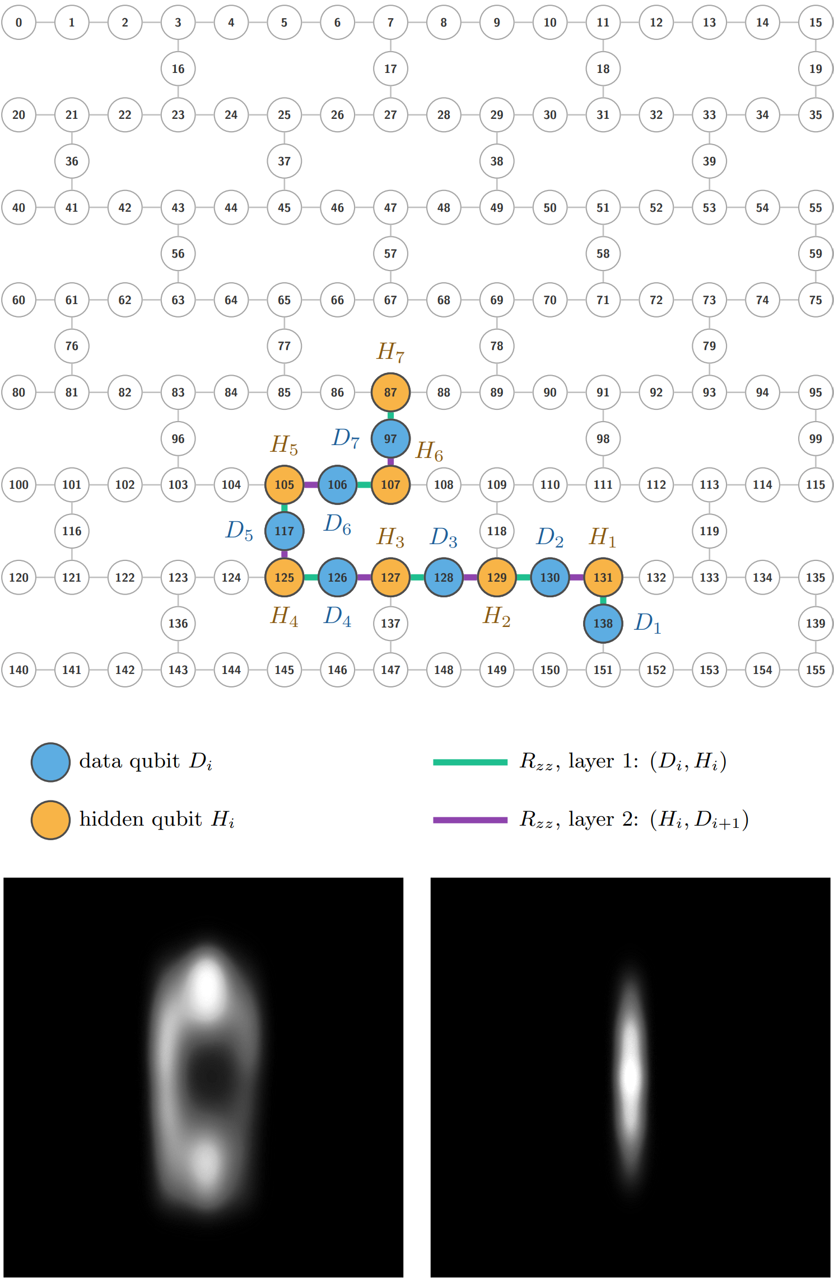}
\caption{Digit generation on \pittsburgh{}.
Top: layout of the data qubits $D_i$ and hidden qubits $H_i$ on the heavy-hex coupling map.
The 14 qubits form a path along which $D_i$ and $H_i$ alternate, and each of its 13 couplers carries an $R_{zz}$ gate of the zigzag chain.
Bottom: KDE-stacked samples of the digits 0 and 1 generated on the processor.}
\label{fig:hardware}
\end{figure}

\paragraph{Comparison with classical baselines}
Table~\ref{tab:fair_comparison} compares the HQRNN against six classical baselines under a controlled parameter budget.
Models with high CNN accuracy or low BFD (NADE, CVAE, RBM) exhibit low novelty paired with high coverage, a pattern consistent with overfitting to the training distribution.
CVAE, for instance, achieves 86.99\% coverage but only 38.51\% novelty.
H-mean, the harmonic mean of novelty and coverage, is the central metric capturing the quality--diversity trade-off, analogous to the $F_1$ summary of precision and recall~\cite{sajjadi2018precision}: high coverage means that the samples span the true data distribution, while high novelty indicates generation beyond the memorized training set.
The HQRNN achieves the highest H-mean across all models, demonstrating the best balance between fidelity to the data distribution and novelty.

\paragraph{Generated samples}
Figure~\ref{fig:results1}(a) shows KDE-stacked visualizations of generated digits.
As noted in Sec.~\ref{sec:gen_setup}, the training data consist of binarized \(7{\times}7\) images; KDE renderings of the dataset itself therefore appear as sparse, discrete point distributions rather than smooth contours.
With their native training objectives, RBM and PixelRNN produce degenerate outputs, while NADE and CVAE generate samples closely mirroring the training set.
Applying the proposed framework improves output quality across several baselines: NADE generates more diverse structures, PixelRNN produces outputs with visible class separation, and RBM generates recognizable digit shapes.
These results indicate that the proposed training framework is not exclusive to quantum architectures and can benefit classical models as well.

\subsection{Demonstration on IBM Quantum Hardware}
\label{sec:hardware}

We trained and sampled the digit generator on \pittsburgh{}, a 156-qubit IBM Heron r3 processor~\cite{ibm2025pittsburgh}: all loss evaluations and samples were obtained on the processor, and only the parameter updates were computed classically.
The dataset and task are those of Sec.~\ref{sec:gen_setup}, with $n_D=n_H=7$, i.e., 14 physical qubits.
The circuit is adapted to the hardware in two respects (Appendix~\ref{App:HW_Setup}).
First, the ring couplings of Fig.~\ref{fig:architecture} cannot be mapped onto the heavy-hex lattice of IBM processors~\cite{chamberland2020topological} without SWAP gates; we therefore place the 14 qubits on a physical path along which data and hidden qubits alternate, $D_1$--$H_1$--$D_2$--$H_2$--$\cdots$--$D_7$--$H_7$, and apply an $R_{zz}$ coupling on every edge of this path, i.e., on the pairs $(D_i,H_i)$ and $(H_i,D_{i+1})$ [Fig.~\ref{fig:hardware} (top)].
This zigzag chain uses only cross-register couplings, requires no SWAP gate, and joins all 14 qubits into a single connected interaction graph, so that neighboring pixels of a row can be correlated through the hidden qubit they share.
Second, to limit error accumulation from gate noise and decoherence, we reduce the ansatz depth to $d=1$.
With a single $U_3$--$R_{zz}$ layer, the ansatz of every QRB would end on the diagonal $R_{zz}$ gates, leaving the measurement statistics of Reg.D independent of Reg.H and of the class label.
We therefore append a final layer of $U_3$ gates on Reg.D to the ansatz of every QRB.
The resulting circuit has 90 trainable parameters.

Since the parameter-shift rule~\cite{mitarai2018qcl} requires two circuit evaluations per parameter, we instead estimate gradients with simultaneous perturbation stochastic approximation (SPSA)~\cite{spall1992spsa}, which requires two loss evaluations per perturbation direction regardless of the number of parameters.
At each epoch, the gradient estimate is averaged over 8 random perturbation directions, and both class labels are sampled with 256 shots for every perturbed parameter set, so that one epoch is a single job of 8{,}192 shots.
Training runs for 2{,}000 epochs with a noise-adaptive variant of the FFF-mode scheduler.
Despite the reduced circuit and training budget, the HQRNN still generates human-readable digits on noisy quantum hardware [Fig.~\ref{fig:hardware} (bottom)].
The circuit, the training procedure, and the training dynamics are detailed in Appendix~\ref{App:Real_Hardware}.

\section{HQRNN for Sequential Modeling}
\label{sec:ts_pred}

\subsection{Binary Decomposition Encoding}
\label{sec:bde}

Conventional angle encoding~\cite{schuld2021encoding} maps scalar values to rotation angles via non-linear functions (e.g., \(\arccos\), \(\arctan\)).
When decoding the output value, which is often the expectation value of a projector $P$ and thus lies in $[0,1]$, one rescales it to a range of interest.
For example, Li~et~al.~\cite{li2023qrnn} min--max normalize historical values to $x\in[0,1]$, encodes each value as the rotation angle $\theta=\arccos x$ of $R_{y}(\theta)=e^{-i(\theta/2) Y}$ gates applied to every qubit of the data register, and decodes the probability $\tilde{y}=\langle (I-Z)/2 \rangle$ of measuring $|1\rangle$ on one data qubit, which is between $0$ and $1$, by rescaling it to $y = (x_{\rm max} - x_{\rm min})\tilde{y} + x_{\rm min}$, where $x_{\rm min}$ and $x_{\rm max}$ are the minimum and maximum of all historical values, respectively.
These common encoding and decoding schemes cannot represent values outside the historical range and are subject to significant shot noise.
We need $O(1/\epsilon^2)$ shots to estimate the expectation value of $P$ within an error of $\epsilon$, and the error also rescales to $(x_{\rm max} - x_{\rm min}) \epsilon$ when applied to $y$.
Thus, as $(x_{\rm max} - x_{\rm min})$ gets larger, more shots are needed and the algorithm loses its efficiency.
For two expectation-value-based quantum models of the same size as the HQRNN, the forecasting performance indeed depends strongly on the number of shots per prediction (Appendix~\ref{App:QuantumBaselines}).
To overcome these limitations, we introduce \emph{binary decomposition encoding} of the rates of change.

In our model, the input and output are rates of change, and each rate is mapped deterministically to a computational basis state \(|x\rangle\in\{|0\rangle,|1\rangle\}^{\otimes n_D}\).
Instead of using the empirical minimum and maximum of the historical data, the encoding range is set by a resolution exponent $\nu$, a hyperparameter that fixes the resolution $\Delta=2^{-\nu}$ and can be adjusted to the characteristics of the data.
Each rate is represented in sign--magnitude form: the most significant bit encodes the sign, and the remaining $n_D-1$ bits encode the magnitude in units of $\Delta$.
For instance, a 6-qubit computational basis state $| b_5 \cdots b_0 \rangle$ represents the value
\begin{align}
(-1)^{b_5} \sum_{j=0}^4 b_j 2^{j-\nu}, \label{eq:bde}
\end{align}
which achieves a resolution of approximately 0.1\% for $\nu=10$, sufficient to capture small variations in daily financial returns (Appendix~\ref{App:BDE}).

By encoding the rates of change rather than bounded absolute values, the encoding range is anchored to a tunable hyperparameter rather than to the historical data range: every rate within $\pm S$, with $S=(2^{n_D-1}-1)\Delta$, is representable, and rates beyond $\pm S$ are clipped (Appendix~\ref{App:BDE}).
In our experiments, $n_D=6$ and $\nu=10$ for both datasets, so that $S\approx3.03\%$; 1 of the 200 daily rates of the S\&P~500 evaluation window and 35 of those of Bitcoin exceed this range and are clipped.
Since $S$ is smaller than the largest observed daily changes, no prediction in these experiments lies outside the observed range.

\subsection{Sequential Forecasting Protocol}
\label{sec:ts_protocol}

Readout from the model follows the same principle: the measured bitstring of Reg.D is decoded as a binary-encoded rate of change.
Each measurement shot therefore yields one predicted rate directly, so that a prediction requires a single shot instead of an expectation value estimated from repeated shots.
To forecast the rate on a given day, the $L_{\mathrm{seq}}$ observed rates preceding that day are loaded into Reg.D, one per step, and the measurement after the final step gives the predicted rate.
The time-series model uses a single ansatz layer ($d=1$), followed in every QRB by a final layer of $U_3$ gates on Reg.D; without this layer, the ansatz of every QRB would end on the diagonal $R_{zz}$ layer, and the measurement statistics of Reg.D would not depend on Reg.H (Appendix~\ref{App:GateDerivation}).
This procedure is repeated for each of the 200 evaluation days; since only the preceding days are loaded, every prediction uses only past observations.
The predicted price trajectory is then reconstructed by compounding the predicted rates from the initial price, without re-anchoring to the observed price; this compounded price is the predicted price used for the trading decisions and metrics (Appendix~\ref{App:EvalMetrics}).
\begin{table*}
\centering
\caption{Forecasting performance on Bitcoin and the S\&P~500 over the 200-day evaluation window.
The HQRNN (Ours) uses a single shot per prediction; for the QRC~\cite{mujal2023qrc} and the vQRNN~\cite{takaki2021learning}, the number of shots per prediction is given in parentheses, and their rows are from a single run (seed 42).
MDD is the magnitude of the maximum drawdown, and Rate RMSE, the root-mean-square error (RMSE) of the predicted rates, is in percentage points.
The best value in each column of each panel is shown in bold.}
\label{tab:performance}
\begin{tabular}{@{}lcccccc@{}}
\toprule
Model & Return (\%) $\uparrow$ & Sharpe $\uparrow$ & MDD (\%) $\downarrow$ & Rate RMSE $\downarrow$ & Dir.\ Acc.\ (\%) $\uparrow$ & Info.\ Coeff.\ $\uparrow$ \\
\midrule
\multicolumn{7}{l}{\textit{Panel A: Bitcoin}} \\
\midrule
Ours & \textbf{80.39} & \textbf{2.80} & 13.35 & 3.49 & \textbf{55.50} & \textbf{0.229} \\
QRC (10 shots) & 17.43 & 0.76 & 24.78 & 25.16 & 52.0 & 0.072 \\
QRC (1000 shots) & 12.80 & 0.80 & \textbf{10.77} & 25.48 & 51.5 & 0.063 \\
vQRNN (10 shots) & 11.89 & 0.66 & 15.83 & 13.11 & 50.0 & 0.080 \\
vQRNN (1000 shots) & 7.89 & 0.47 & 19.07 & 12.88 & 52.0 & 0.084 \\
MA & 16.98 & 0.85 & 13.74 & 3.75 & 51.00 & 0.147 \\
Momentum & 16.26 & 0.92 & 15.69 & 6.36 & 51.00 & -0.114 \\
LinearReg & 4.39 & 0.34 & 25.32 & 3.16 & 50.00 & 0.033 \\
ARIMA (Value) & -3.84 & -0.06 & 20.49 & 2.60 & 47.00 & -0.071 \\
ARIMA (Rate) & 8.15 & 0.48 & 18.08 & \textbf{2.54} & 48.50 & -0.009 \\
\midrule
\multicolumn{7}{l}{\textit{Panel B: S\&P~500}} \\
\midrule
Ours & \textbf{18.09} & 1.90 & 8.73 & 1.43 & \textbf{60.50} & 0.098 \\
QRC (10 shots) & 2.45 & 0.96 & \textbf{1.32} & 30.63 & 41.5 & 0.057 \\
QRC (1000 shots) & 6.40 & 0.79 & 8.73 & 10.74 & 52.5 & -0.039 \\
vQRNN (10 shots) & 5.51 & 0.93 & 4.19 & 2.04 & 46.0 & \textbf{0.205} \\
vQRNN (1000 shots) & 16.29 & \textbf{2.41} & 4.19 & 1.98 & 52.0 & 0.198 \\
MA & 8.84 & 1.32 & 4.67 & 1.55 & 48.50 & 0.020 \\
Momentum & 12.95 & 1.97 & 2.60 & 2.54 & 51.00 & -0.034 \\
LinearReg & 11.41 & 1.53 & 6.77 & 1.08 & 55.00 & 0.001 \\
ARIMA (Value) & 7.50 & 1.04 & 8.54 & 0.85 & 50.50 & -0.017 \\
ARIMA (Rate) & 9.74 & 1.20 & 8.27 & \textbf{0.84} & 53.00 & -0.009 \\
\bottomrule
\end{tabular}
\end{table*}

\subsection{Experimental Setup}
\label{sec:ts_setup}

\paragraph{Datasets}
We use daily opening prices of Bitcoin and the S\&P~500 index.
The model is trained and evaluated on the daily rates of change of the opening price, with predictions made by the protocol of Sec.~\ref{sec:ts_protocol} over a 200-day evaluation window.
The first 160 days of each window belong to the training data, and the last 40 days are held out from training; all metrics are computed over the full 200 days.

\paragraph{Training}
The model is trained in noiseless simulation with exact output probabilities, without shot sampling.
For a batch of 64 input windows, the circuit yields 64 output probability vectors over the $2^{n_D}=64$ basis states of Reg.D, and the loss is the MMD of Sec.~\ref{sec:related_training} between these probability vectors and the target histogram.
The Gaussian kernel, with bandwidth $\sigma=3$ [$\gamma=1/(2\sigma^2)$], acts on these 64-dimensional vectors themselves, not on bitstrings or decoded rates.
Sampling is used only at inference, with a single shot per evaluation day.

\paragraph{Baselines}
We compare the performance of the HQRNN against moving average (MA), na\"{i}ve persistence (Momentum), linear regression, and autoregressive integrated moving average (ARIMA)~\cite{brockwell2016timeseries} (in value-based and rate-based configurations).
The ARIMA$(p,d,q)$ models are used with $d=q=0$, i.e., as autoregressive AR$(p)$ models (Appendix~\ref{App:ClassicalBaselineDesc}).
Predicted price trajectories and cumulative returns are shown in Appendix~\ref{App:OursClassical}.

\paragraph{Evaluation metrics}
For forecasting, a low root-mean-square error (RMSE) of the predicted rates (rate RMSE) does not by itself indicate a useful forecast~\cite{maciejowska2025evaluation}: daily rates of change are small and centered near zero, so that a forecast that stays close to zero attains a low rate RMSE while carrying little directional information, as the ARIMA (Rate) baseline illustrates (Sec.~\ref{sec:ts_results}).
We therefore adopt a trading-oriented evaluation framework assessing: (1)~\emph{Profitability} (total return and Sharpe ratio~\cite{sharpe1994sharpe}); (2)~\emph{Risk Management} (maximum drawdown, MDD); and (3)~\emph{Forecasting Precision} (directional accuracy, information coefficient, and rate RMSE as a baseline precision reference).
Profitability and risk are measured for a hold-asset or hold-cash strategy without short positions: on each day, the asset is held when the predicted price exceeds the previous opening price, and cash is held otherwise.
All metrics are defined in Appendix~\ref{App:EvalMetrics}; the HQRNN and the vQRNN are evaluated at the checkpoint with the lowest training loss.

\subsection{Results}
\label{sec:ts_results}

Table~\ref{tab:performance} reports results on two datasets.
Besides the classical baselines, it lists two quantum models of the same size as the HQRNN (12 qubits, 78 parameters): the QRC of Mujal~et~al.~\cite{mujal2023qrc} and the vQRNN of Takaki~et~al.~\cite{takaki2021learning}.
Unlike the HQRNN, which needs a single shot per prediction, the QRC and the vQRNN do not yield meaningful predictions from a single shot; we therefore report them with 10 and 1000 shots per prediction and give the results for all shot counts in Appendix~\ref{App:QuantumBaselines}.
Among the models in this table, the HQRNN attains the best value in four of the six metrics on Bitcoin (Panel~A), all except MDD and rate RMSE.
On the S\&P~500 (Panel~B), it posts the highest return and directional accuracy, whereas the vQRNN attains the highest Sharpe ratio (1000 shots) and information coefficient (10 shots), and the QRC with 10 shots the smallest MDD.
Across all models in this table, the HQRNN attains the highest total return and the highest directional accuracy on both datasets.
Its predicted price is built from the predicted rates alone: the 200 rates are compounded from the initial price, and the result is never reset to the previous day's observed price, so that the errors of all previous predictions remain in it (Sec.~\ref{sec:ts_protocol}).
ARIMA (Rate), whose one-step forecasts are re-anchored every day and therefore stay close to the previous opening price, attains the lowest rate RMSE on both datasets but earns only 8.15\% and 9.74\%, illustrating the gap between pointwise accuracy and trading performance noted in Sec.~\ref{sec:ts_setup}.
On the 40 held-out days alone, the strategy also exceeds a passive buy-and-hold position on both datasets, returning 14.12\% versus 12.65\% on Bitcoin and 5.14\% versus 4.22\% on the S\&P~500.
The time-series forecasting performance of the HQRNN is examined further in Appendix~\ref{App:PerformanceComparison}, which reports systematic ablations over circuit depth, register size, learning-rate schedule, and training objective across multiple random seeds.

\section{Conclusion}
\label{sec:conclusion}

We introduced the holographic quantum recurrent neural network (HQRNN), which departs from previous quantum recurrent models in both its encoding strategy and its register-specific entanglement topology.
As a generative model, the HQRNN reproduces, for a specific choice of parameters, the output distribution of a two-dimensional IQP circuit; its family of output distributions therefore contains distributions that cannot be sampled efficiently by classical computers under standard complexity-theoretic conjectures, suggesting a potential quantum advantage.
When used for time-series forecasting with binary decomposition encoding, the HQRNN obtains each prediction from a single measurement shot, whereas quantum reservoir computing and the vQRNN of the same size, which read out expectation values, do not reach its return or directional accuracy even with 1000 shots per prediction (Table~\ref{tab:performance}).

The hidden register and the partial measurement of the data register give the HQRNN its time separability.
Consecutive partial measurements leave the hidden register in distinguishable states at different time steps, whereas a circuit of the same depth without a hidden register cannot distinguish the steps (Sec.~\ref{sec:TS}, Fig.~\ref{fig:time_separability}).
This temporal discrimination provides positional awareness without auxiliary encoding qubits or explicit time-encoding parameters.
In autoregressive image generation, it allows the HQRNN to synthesize a complete image from a single initial state without classical feed-forward between the steps.

To train the HQRNN, we introduced Gap-Matching MMD, LogSumExp-based Adaptive Class Weighting, and the FFF-mode scheduler.
These components mitigate mode collapse and stagnation in the non-convex loss landscape of PQCs: with them, the HQRNN attains the highest H-mean among the evaluated generative models in generating binary MNIST digits 0 and 1, and the highest total return and directional accuracy among the forecasting models of Table~\ref{tab:performance} on both the Bitcoin and S\&P~500 data.
The same training framework also improved the samples of several classical baselines [Fig.~\ref{fig:results1}(a)], suggesting that its applicability is not limited to quantum models.

Finally, a 14-qubit, depth-1 variant of the digit generator, with all loss evaluations during training and all samples obtained on the IBM Heron r3 processor \pittsburgh{}, generated recognizable digits [Fig.~\ref{fig:hardware} (bottom)].
Together with single-shot readout, which avoids repeated circuit executions per prediction, these results indicate that shallow recurrent circuits of this type can be trained and used for sequential tasks on current noisy quantum hardware.

\begin{acknowledgments}
This research was supported by the Yonsei University Research Fund of 2024-12-0255; the BK21FOUR (Fostering Outstanding Universities for Research), funded by the Ministry of Education (MOE) of Korea and the National Research Foundation (NRF) of Korea; and the NRF grants funded by the Korean government (Ministry of Science and Information and Communication Technology, MSIT) (No. RS-2025-16066935, RS-2025-02316431, and RS-2025-18362970).
This research used resources from the National Energy Research Scientific Computing Center (NERSC), which is supported by the Office of Science of the U.S. Department of Energy under Contract No. DE-AC02-05CH11231 using NERSC award NERSC DDR-ERCAP0029552.
We acknowledge the Yonsei University Quantum Computing Project Group for providing support and access to the Quantum System One (Eagle Processor), which is operated at Yonsei University.
\end{acknowledgments}

\appendix

\section{Circuit Details}
\label{App:CircuitDetails}

\subsection{Binary Decomposition Encoding}
\label{App:BDE}

\subsubsection{Time-Series Encoding}

Binary decomposition encoding (BDE) maps a continuous rate-of-change value to a unique computational basis state via the sign--magnitude representation of Eq.~\eqref{eq:bde}, avoiding the non-uniform resolution and data-dependent range of conventional angle encoding~\cite{schuld2021encoding}.
Given \(n_D\) data qubits, the resolution exponent \(\nu\) fixes the resolution \(\Delta = 2^{-\nu}\), and the maximum representable rate magnitude is
\begin{equation}
S = \sum_{j=0}^{n_D-2} 2^{\,j-\nu} = \bigl(2^{\,n_D-1}-1\bigr)\,\Delta .
\end{equation}
A continuous rate \(x\) is clipped to \([-S,S]\), the sign is stored in the most significant bit \(b_{n_D-1} = \mathbbm{1}[x<0]\), and the magnitude is quantized as
\begin{equation}
m = \left\lfloor\, |x| / \Delta \,\right\rceil ,
\end{equation}
where \(\lfloor\cdot\rceil\) denotes the nearest-integer operation and \(b_{n_D-2}\cdots b_0\) is the binary representation of \(m\).
The resulting string is loaded into Reg.D as a definite basis state; a single measurement shot suffices for inference, and decoding evaluates Eq.~\eqref{eq:bde} directly without rescaling.
The quantization error is bounded by \(\Delta/2\) uniformly over \([-S,S]\).

\noindent\textit{Example (S\&P~500).}
With \(n_D=6\) and \(\nu=10\): \(\Delta \approx 0.098\%\), \(S = 31\Delta \approx 3.03\%\).
A rate of \(-1.5\%\) gives \(m = 15\), encoding as \(|1\,01111\rangle\).

\subsubsection{Image Encoding}

For digit generation, \(7{\times}7\) binary images are generated row by row: the \(n_D=7\) bits measured on Reg.D at step \(t\) form row \(t\) of the image.
In the autoregressive mode used throughout this work (Sec.~\ref{sec:rowwise}), the row generated at step \(t-1\) is the input of step \(t\): since a \(Z\)-basis measurement leaves Reg.D in the computational basis state of the measured row, this input requires neither a reset nor re-encoding.
At \(t=0\), Reg.D starts in \(\ket{0}^{\otimes n_D}\).
In the teacher-forcing mode, Reg.D would instead be reset and loaded with row \(t-1\) of a training image.
Reg.H is retained across steps, accumulating spatial context from the preceding rows.

\subsection{Ansatz}
\label{App:GateDerivation}

The ansatz uses the general single-qubit gate \(U_3(\theta,\phi,\lambda)\), parameterized by three Euler angles, the \(Y\) rotation \(R_y(\theta)=e^{-i\theta Y/2}\) used for the class labels, the \(Z\) rotation \(R_z(\theta)=e^{-i\theta Z/2}\), and the Ising coupling
\begin{equation}
R_{zz}(\theta) = e^{-i\frac{\theta}{2}Z\otimes Z},
\end{equation}
which is diagonal in the computational basis.
On hardware, \(R_{zz}\) is either a native gate or compiled into two CNOT gates and one \(R_z\) rotation~\cite{mitarai2018qcl}.

\paragraph{Simulation ansatz}
In the simulations of Secs.~\ref{sec:gen_model} and~\ref{sec:ts_pred}, every QRB applies \(d\) layers of the following form: \(U_3\) gates on all qubits, followed by \(R_{zz}\) gates on three sets of qubit pairs, namely a ring within Reg.D, a ring within Reg.H, and the cross-register pairs \((D_i,H_i)\) (Fig.~\ref{fig:architecture}).
Class labels are encoded by \(R_y\) gates with class-dependent angles applied to Reg.H, providing a categorical conditioning signal~\cite{sim2019expressibility}; the unconditional time-series model uses a single fixed label.
The digit-generation simulations use \(d=7\).
The time-series model uses \(d=1\), and for this depth a final layer of \(U_3\) gates is appended to Reg.D in every QRB.
Without it, the ansatz of every QRB would end on the diagonal \(R_{zz}\) layer; since Reg.D enters the ansatz in a computational basis state, the measurement statistics of Reg.D would then be independent of Reg.H and of all earlier inputs [cf.\ Eq.~\eqref{eq:hw_no_readout}].
A final layer on Reg.H is not needed, because it would merge with the single-qubit gates applied to Reg.H at the beginning of the next QRB.

\paragraph{Hardware ansatz}
The circuit executed on \pittsburgh{} (Sec.~\ref{sec:hardware} and Appendix~\ref{App:Real_Hardware}) differs from the simulation ansatz in three respects: (i)~the intra-register rings are omitted, and the cross-register couplings form a zigzag chain \((D_i,H_i)\), \((H_i,D_{i+1})\) along a path of physical couplers, (ii)~\(d=1\), and (iii)~a final layer of \(U_3\) gates on Reg.D is appended after the \(R_{zz}\) gates of every QRB.
The final layer is required at \(d=1\): without it, the ansatz of every QRB would end on the diagonal \(R_{zz}\) gates, and the measurement statistics of Reg.D would be independent of Reg.H and of the class label [Eq.~\eqref{eq:hw_no_readout}].
As in the simulation ansatz, no final layer is applied to Reg.H.

\subsection{Partial Measurement and Memory Update}
\label{App:MeasurementDynamics}

After the ansatz, the joint state of the two registers can be written as
\begin{equation}
|\Psi\rangle = \sum_{d=0}^{2^{n_D}-1}|d\rangle\otimes|\phi_d\rangle, \qquad |\Psi\rangle\in\mathcal{H}_D\otimes\mathcal{H}_H,
\end{equation}
where \(|\phi_d\rangle\in\mathcal{H}_H\) is the unnormalized conditional state of Reg.H for outcome \(d\) of Reg.D.
When Reg.D is measured and outcome \(d^*\) is observed, which happens with probability \(p(d^*)=\langle\phi_{d^*}|\phi_{d^*}\rangle\), the L\"{u}ders rule~\cite{jacobs2006quantum} updates Reg.H to~\cite{li2023qrnn}
\begin{equation}
|h^{\mathrm{new}}\rangle = \frac{|\phi_{d^*}\rangle}{\sqrt{\langle\phi_{d^*}|\phi_{d^*}\rangle}}
\end{equation}
and leaves Reg.D in \(|d^*\rangle\).
This outcome-dependent, non-unitary update of Reg.H is the recurrent memory mechanism of the HQRNN; in the autoregressive mode, Reg.D in \(|d^*\rangle\) is also the input of the next QRB.

\section{Classical hardness from the 2D IQP circuit}
\label{App:HolographicIQP}
In this Appendix, we provide details of the mapping of the IQP circuit on a two-dimensional lattice to the HQRNN.

\subsection{IQP circuit on a two-dimensional lattice}
Let $\Lambda_{n,m}$ be an open-boundary $n\times m$ square lattice, and let $q_{r,c}$ denote the qubit in row $r\in\{1,\ldots,n\}$ and column $c\in\{1,\ldots,m\}$.
For a fixed phase configuration $\boldsymbol{\beta}=\{\beta_{r,c}\}$ with $\beta_{r,c}\in\{0,\pi/4\}$, define the product state of column $c$ by
\begin{equation}
\ket{\boldsymbol{\beta}_c} =\bigotimes_{r=1}^{n}\ket{+_{\beta_{r,c}}}, \qquad \ket{+_{\beta}} =\frac{\ket{0}+e^{i\beta}\ket{1}}{\sqrt{2}}. \label{eq:app_iqp_column_input}
\end{equation}
The vertical entangling operator within column $c$ and the horizontal operator between columns $c$ and $c+1$ are, respectively,
\begin{align}
V_c &=\prod_{r=1}^{n-1} \mathrm{CZ}_{(r,c),(r+1,c)}, \label{eq:app_iqp_vertical_operator}\\
W_c &=\prod_{r=1}^{n} \mathrm{CZ}_{(r,c),(r,c+1)}, \qquad c=1,\ldots,m-1. \label{eq:app_iqp_horizontal_operator}
\end{align}
It is convenient to absorb the vertical interactions into the state of each newly introduced column,
\begin{equation}
\ket{\chi_c}=V_c\ket{\boldsymbol{\beta}_c}. \label{eq:app_iqp_entangled_column}
\end{equation}
Because all controlled-$Z$ gates commute, the premeasurement state of Architecture~I can then be written as
\begin{equation}
\ket{\Psi_{\boldsymbol{\beta}}} =W_{m-1}\cdots W_2W_1 \bigotimes_{c=1}^{m}\ket{\chi_c}. \label{eq:app_iqp_target_state}
\end{equation}
For a column outcome $\mathbf{x}_c=(x_{1,c},\ldots,x_{n,c})\in\{0,1\}^{n}$, let
\begin{equation}
{}_X\!\bra{\mathbf{x}_c} =\bigotimes_{r=1}^{n}{}_X\!\bra{x_{r,c}} =\bra{\mathbf{x}_c}H^{\otimes n}. \label{eq:app_iqp_x_bra}
\end{equation}
The target probability for $\mathbf{x}=(\mathbf{x}_1,\ldots,\mathbf{x}_m)$ is
\begin{equation}
p_{\mathrm{IQP}}(\mathbf{x}\mid\boldsymbol{\beta}) =\left| \left(\bigotimes_{c=1}^{m}{}_X\!\bra{\mathbf{x}_c}\right) \ket{\Psi_{\boldsymbol{\beta}}} \right|^2. \label{eq:app_iqp_target_probability}
\end{equation}

\subsection{HQRNN implementation}
\label{App:HolographicIQP:Construction}

We use two $n$-qubit registers,
\begin{equation}
\mathrm{Reg.H}=(H_1,\ldots,H_n), \qquad \mathrm{Reg.D}=(D_1,\ldots,D_n).
\end{equation}
At every nonterminal recurrent step, Reg.H stores the active boundary column and Reg.D is reset to $\ket{0}^{\otimes n}$ before the next column is introduced.
Define the data-register preparation, vertical entangler, cross-register entangler, and transversal swap by
\begin{align}
P_c^{(D)} &=\bigotimes_{r=1}^{n} U_3^{(D_r)}\!\left(\frac{\pi}{2},\beta_{r,c},\pi\right), \label{eq:app_iqp_preparation_operator}\\
V^{(D)} &=\prod_{r=1}^{n-1}\mathrm{CZ}_{D_r,D_{r+1}}, \label{eq:app_iqp_data_vertical}\\
W^{(HD)} &=\prod_{r=1}^{n}\mathrm{CZ}_{H_r,D_r}, \label{eq:app_iqp_cross_operator}\\
S^{(HD)} &=\prod_{r=1}^{n}\mathrm{SWAP}_{H_r,D_r}. \label{eq:app_iqp_swap_operator}
\end{align}
The identity
\begin{equation}
U_3\!\left(\frac{\pi}{2},\beta,\pi\right)\ket{0} =\ket{+_{\beta}} \label{eq:app_iqp_u3_preparation}
\end{equation}
shows that $V^{(D)}P_c^{(D)}\ket{0}^{\otimes n}=\ket{\chi_c}_D$ after identifying the data qubits with the sites of column $c$.

The initialization block prepares column $1$ in Reg.D and applies
\begin{equation}
Q_1=S^{(HD)}V^{(D)}P_1^{(D)}. \label{eq:app_iqp_first_block}
\end{equation}
Thus Reg.H contains $\ket{\chi_1}$, whereas Reg.D contains the initial dummy hidden state $\ket{0}^{\otimes n}$.
The corresponding Reg.D measurement is discarded.
For $c=2,\ldots,m$, the recurrent block is
\begin{equation}
Q_c=S^{(HD)}W^{(HD)}V^{(D)}P_c^{(D)}. \label{eq:app_iqp_regular_block}
\end{equation}
Immediately before $S^{(HD)}$, Reg.H contains the current boundary column and Reg.D contains the newly prepared column, with all horizontal controlled-$Z$ gates between them already applied.
The swap therefore moves the completed old column to Reg.D for measurement and retains the new column in Reg.H.
After block $m$, a terminal flush block applies $S^{(HD)}$ with all preparation and entangling angles set to zero, transferring the final column to Reg.D for measurement.

An $X$-basis readout is implemented either directly or by applying $H^{\otimes n}$ to Reg.D immediately before its standard computational-basis measurement.
Since $H=U_3(\pi/2,0,\pi)$, this basis change is contained in the existing single-qubit gate family.

\subsection{Boundary-state recursion}
\label{App:HolographicIQP:BoundaryState}

For compactness, let $\mathbf{x}_{<c}=(\mathbf{x}_1,\ldots,\mathbf{x}_{c-1})$.
We define an unnormalized state $\ket{\phi_c(\mathbf{x}_{<c})}$ on the $c$th column recursively.
The initial boundary state is
\begin{equation}
\ket{\phi_1}=\ket{\chi_1}. \label{eq:app_iqp_boundary_initial}
\end{equation}
For $c=1,\ldots,m-1$, define
\begin{equation}
\ket{\phi_{c+1}(\mathbf{x}_{<c+1})} =\left({}_X\!\bra{\mathbf{x}_c}\otimes I\right) W_c \left[ \ket{\phi_c(\mathbf{x}_{<c})}\otimes\ket{\chi_{c+1}} \right]. \label{eq:app_iqp_boundary_recursion}
\end{equation}
Repeated substitution into Eq.~\eqref{eq:app_iqp_boundary_recursion} gives
\begin{equation}
{}_X\!\bra{\mathbf{x}_m} \ket{\phi_m(\mathbf{x}_{<m})} = \left(\bigotimes_{c=1}^{m}{}_X\!\bra{\mathbf{x}_c}\right) \ket{\Psi_{\boldsymbol{\beta}}}. \label{eq:app_iqp_boundary_amplitude_identity}
\end{equation}
Thus $\ket{\phi_c}$ is exactly the open quantum boundary obtained after contracting the first $c-1$ measured columns of the original square-lattice circuit.
Its Hilbert-space dimension is $2^n$, matching the dimension of Reg.H.

\subsection{Equality of the joint output distributions}
\label{App:HolographicIQP:Correctness}

\noindent\textbf{Proposition.}
For every $n$, $m$, fixed phase configuration $\boldsymbol{\beta}$, and outcome string $\mathbf{x}=(\mathbf{x}_1,\ldots,\mathbf{x}_m)$, the holographic HQRNN construction satisfies
\begin{equation}
p_{\mathrm{HQRNN}}(\mathbf{x}\mid\boldsymbol{\beta}) =p_{\mathrm{IQP}}(\mathbf{x}\mid\boldsymbol{\beta}). \label{eq:app_iqp_exact_distribution}
\end{equation}

\noindent\textit{Proof.}
We first show by induction that, immediately before column $c$ is coupled to column $c+1$, the normalized state of Reg.H is
\begin{equation}
\ket{\widehat{\phi}_c(\mathbf{x}_{<c})} =\frac{\ket{\phi_c(\mathbf{x}_{<c})}}{\|\phi_c(\mathbf{x}_{<c})\|}. \label{eq:app_iqp_normalized_boundary}
\end{equation}
The claim holds for $c=1$ by Eq.~\eqref{eq:app_iqp_first_block}.
Assume it holds for some $c<m$.
The next column is prepared in Reg.D as $\ket{\chi_{c+1}}_D$, after which $W^{(HD)}$ applies exactly the horizontal interaction $W_c$.
For arbitrary states $\ket{a}_H$ and $\ket{b}_D$, the transversal swap obeys $S^{(HD)}\ket{a}_H\ket{b}_D=\ket{b}_H\ket{a}_D$.
Consequently, projection of Reg.D after the swap is equivalent to projection of the old boundary register before the swap:
\begin{align}
&\left({}_X\!\bra{\mathbf{x}_c}_D\otimes I_H\right) S^{(HD)}W^{(HD)} \left[ \ket{\widehat{\phi}_c}_H\otimes\ket{\chi_{c+1}}_D \right] \nonumber\\
&\hspace{1.5cm}= \frac{\ket{\phi_{c+1}(\mathbf{x}_{<c+1})}_H}{\|\phi_c(\mathbf{x}_{<c})\|}, \label{eq:app_iqp_swap_projection_identity}
\end{align}
where the remaining data-register state has been relabeled as the new hidden-register state.
After normalization, Reg.H therefore contains $\ket{\widehat{\phi}_{c+1}}$, proving the induction step.

Equation~\eqref{eq:app_iqp_swap_projection_identity} also gives the conditional probability of the $c$th output column:
\begin{equation}
p_{\mathrm{HQRNN}}(\mathbf{x}_c\mid\mathbf{x}_{<c},\boldsymbol{\beta}) =\frac{\|\phi_{c+1}(\mathbf{x}_{<c+1})\|^2}{\|\phi_c(\mathbf{x}_{<c})\|^2}, \qquad c<m. \label{eq:app_iqp_conditional_probability}
\end{equation}
The final flush block produces
\begin{equation}
p_{\mathrm{HQRNN}}(\mathbf{x}_m\mid\mathbf{x}_{<m},\boldsymbol{\beta}) =\frac{\left|{}_X\!\langle\mathbf{x}_m\mid\phi_m(\mathbf{x}_{<m})\rangle\right|^2}{\|\phi_m(\mathbf{x}_{<m})\|^2}. \label{eq:app_iqp_final_probability}
\end{equation}
Multiplying Eqs.~\eqref{eq:app_iqp_conditional_probability} and \eqref{eq:app_iqp_final_probability} over all columns gives a telescoping product,
\begin{align}
p_{\mathrm{HQRNN}}(\mathbf{x}\mid\boldsymbol{\beta}) &=\prod_{c=1}^{m} p_{\mathrm{HQRNN}}(\mathbf{x}_c\mid\mathbf{x}_{<c},\boldsymbol{\beta}) \nonumber\\
&=\left|{}_X\!\langle\mathbf{x}_m\mid\phi_m(\mathbf{x}_{<m})\rangle\right|^2, \label{eq:app_iqp_telescope}
\end{align}
because $\|\phi_1\|=1$.
Applying Eq.~\eqref{eq:app_iqp_boundary_amplitude_identity} yields Eq.~\eqref{eq:app_iqp_exact_distribution}.\hfill$\square$

The proposition concerns the complete joint distribution of all column outcomes, not merely the marginal distribution observed at one recurrent step.
If the random phases are drawn according to the Architecture-I ensemble $p(\boldsymbol{\beta})$, then exact equality also holds for the enlarged experiment,
\begin{equation}
p_{\mathrm{HQRNN}}(\boldsymbol{\beta},\mathbf{x}) =p(\boldsymbol{\beta}) p_{\mathrm{IQP}}(\mathbf{x}\mid\boldsymbol{\beta}). \label{eq:app_iqp_joint_beta_distribution}
\end{equation}

\subsection{Compilation into the HQRNN gate family}
\label{App:HolographicIQP:Compilation}

The construction above was expressed using controlled-$Z$ and swap gates.
Both are exactly synthesizable using the $U_3$ and $R_{zz}$ gates of the HQRNN ansatz.
With the convention
\begin{equation}
R_{zz}^{(a,b)}(\theta) =\exp\!\left[-\frac{i\theta}{2}Z_aZ_b\right], \label{eq:app_iqp_rzz_definition}
\end{equation}
one has
\begin{equation}
\mathrm{CZ}_{a,b} =e^{i\pi/4} R_z^{(a)}\!\left(\frac{\pi}{2}\right) R_z^{(b)}\!\left(\frac{\pi}{2}\right) R_{zz}^{(a,b)}\!\left(-\frac{\pi}{2}\right). \label{eq:app_iqp_cz_decomposition}
\end{equation}
The phase $e^{i\pi/4}$ is global, and the local $R_z$ rotations can be implemented as $U_3$ gates or absorbed into adjacent single-qubit layers.
Only the paired cross-register couplings $(H_r,D_r)$ are used; all other available cross-register angles are set to zero.
Likewise, the closing edge of an intra-register ring is set to zero so that $V^{(D)}$ has the open vertical boundary required by $\Lambda_{n,m}$.

A row-wise swap can be decomposed as
\begin{align}
\mathrm{SWAP}_{H_r,D_r} &=\mathrm{CNOT}_{H_r\rightarrow D_r} \mathrm{CNOT}_{D_r\rightarrow H_r} \mathrm{CNOT}_{H_r\rightarrow D_r}, \label{eq:app_iqp_swap_decomposition}\\
\mathrm{CNOT}_{a\rightarrow b} &=(I_a\otimes H_b)\, \mathrm{CZ}_{a,b}\, (I_a\otimes H_b). \label{eq:app_iqp_cnot_decomposition}
\end{align}
All swaps associated with different rows act on disjoint qubit pairs and can therefore be performed in parallel.
Similarly, the vertical path in Reg.D is edge-colorable with two colors, so its controlled-$Z$ gates require at most two parallel layers; the horizontal cross-register gates require one parallel layer.
It follows that each recurrent block has a constant compiled ansatz depth
\begin{equation}
d=d_0=O(1), \label{eq:app_iqp_constant_depth}
\end{equation}
where $d_0$ is independent of both $n$ and $m$.
The column-dependent angles $\beta_{r,c}$ are input-instance encoding angles rather than an increase in ansatz depth.
The entangling pattern and its nonzero coupling angles can otherwise be chosen identically at every regular recurrent step.

\subsection{Resource scaling and hardness implication}
\label{App:HolographicIQP:Hardness}

The direct square-lattice realization uses $nm$ simultaneously available qubits and constant circuit depth.
The recurrent realization instead uses
\begin{equation}
N_{\mathrm{physical}}=2n \label{eq:app_iqp_physical_qubits}
\end{equation}
and $m+1$ recurrent blocks in the uniform initialization-and-flush construction.
Each regular block uses $O(n)$ elementary gates and constant depth, giving $O(nm)$ gates and $O(m)$ total recurrent depth.
Thus, the construction trades the second spatial dimension for time while preserving the target probability distribution exactly.

Suppose that a probabilistic polynomial-time classical algorithm could sample from the complete HQRNN output sequence for every allowed parameter choice within $\ell_1$ distance at most $1/22$.
Applying this algorithm to the parameter subfamily specified above would, by Eq.~\eqref{eq:app_iqp_exact_distribution}, provide a sampler for Architecture~I with exactly the same error and only polynomial overhead.
Under the average-case-hardness and anticoncentration conjectures of Ref.~\cite{bermejo2018architectures}, this would collapse the polynomial hierarchy.
Therefore, subject to the same assumptions, no such polynomial-time classical sampler exists for this HQRNN subfamily.

This conclusion is an existence statement about the expressive family of HQRNN distributions.
It does not imply that an arbitrary parameter setting, or an arbitrary trained HQRNN model, necessarily generates a classically hard distribution.

\section{Real Quantum Hardware Details}
\label{App:Real_Hardware}

This appendix details the hardware experiment of Sec.~\ref{sec:hardware}, in which a lightweight variant of the digit generator, with a circuit and an FFF-mode scheduler adapted to the hardware, was trained and sampled on the IBM quantum processor \pittsburgh{}, with only the parameter updates computed classically.

\subsection{Setup}
\label{App:HW_Setup}

\subsubsection{Circuit}

The original ansatz (Fig.~\ref{fig:architecture}) couples the qubits of each register in a ring and connects the two registers through the pairs $(D_i,H_i)$.
For $n_D=n_H=7$, its interaction graph therefore contains 7-cycles (the two rings) and 4-cycles ($D_iD_{i+1}H_{i+1}H_i$).
The heavy-hex lattice of IBM processors~\cite{chamberland2020topological} is bipartite and thus contains no odd cycles, and its shortest cycle has 12 qubits, so neither the rings nor the 4-cycles can be mapped directly onto physical couplers.
Every missing coupling must be synthesized from SWAP gates, which lengthens every recurrent step.
This overhead falls on Reg.H, which idles during the mid-circuit measurement of Reg.D at every step while carrying the entire recurrent memory.

Of the three types of couplings in the original ansatz, D--D and H--H (intra-register) and D--H (cross-register), we therefore keep only the cross-register couplings, through which the recurrence writes the data into Reg.H and reads the memory back into Reg.D, and arrange them as a zigzag chain $D_1$--$H_1$--$D_2$--$H_2$--$\cdots$--$D_7$--$H_7$: each data qubit $D_i$ is coupled to $H_i$, and each hidden qubit $H_i$ with $i<n_D$ is also coupled to $D_{i+1}$.
The chain is laid along a path of physical qubits [Fig.~\ref{fig:hardware} (top)], so each of its $n_q-1=13$ couplings acts on adjacent physical qubits without any SWAP gate.

We use ansatz depth $d=1$, which is made possible by an additional layer of $U_3$ gates on Reg.D appended to every QRB after the $R_{zz}$ gates.
Without this layer, every QRB would end on the diagonal $R_{zz}$ gates immediately before the measurement of Reg.D, and a diagonal gate changes only the phases of computational-basis amplitudes, not the measurement probabilities.
At $d=1$, Reg.D enters each step in the definite basis state $\ket{\mathbf b}$ of the previous outcome and is therefore unentangled with Reg.H; the single $U_3$ layer preserves this, so that
\begin{equation}
p\big(\mathbf x_t=\mathbf d\,\big|\,\mathbf x_{t-1}=\mathbf b\big) =\prod_{j=1}^{n_D}\big|\bra{d_j}U_3^{(D_j)}\ket{b_j}\big|^{2}, \label{eq:hw_no_readout}
\end{equation}
independent of Reg.H and of the class label: the memory would be written but never read.
The final $U_3$ layer converts the phases imprinted by $R_{zz}$ into amplitudes before the measurement, so that the state of Reg.H affects every generated row.
A final layer on Reg.H is not needed: it would merge with the single-qubit gates applied to Reg.H at the beginning of the next QRB, and Reg.H is not measured after the last QRB (Appendix~\ref{App:GateDerivation}).

\subsubsection{Device}

The experiment was performed on \pittsburgh{}, the first IBM processor of the Heron~r3 revision, with 156 superconducting qubits on a heavy-hex lattice and manufacturing improvements over Heron~r2 that target coherence, gate fidelity, and readout~\cite{ibm2025pittsburgh}.
Before training, the 14 qubits were chosen as a path on the coupling map that minimizes the calibrated two-qubit and readout errors, with Reg.D and Reg.H alternating along it [Fig.~\ref{fig:hardware} (top)]; the 13 couplers of the path, $(D_i,H_i)$ and $(H_i,D_{i+1})$, are exactly the edges of the zigzag chain.
The circuit, unrolled over the seven QRBs, was transpiled once with symbolic parameters onto this layout and verified to contain no SWAP gate; all subsequent jobs only change the parameter values.

\subsubsection{Parameter Count}

The hardware ansatz has $3n_q$ $U_3$ angles in its ansatz layer, $n_q-1$ $R_{zz}$ angles, one for each edge of the zigzag chain, $3n_D$ $U_3$ angles in the final layer on Reg.D, and $n_{\mathrm{classes}}\cdot n_H$ angles of the $R_y$ label gates, i.e., $42+13+21+14=90$ trainable parameters, about one fifth of the 413 parameters of the depth-7 simulated model (Table~\ref{tab:param_counts}).
It was trained for 2{,}000 epochs, one tenth of the 20{,}000 epochs used in simulation (Table~\ref{tab:hyperparams}).

\subsection{Training}
\label{App:HW_Training}

\subsubsection{Recurrent Mode}

Section~\ref{sec:TS} used the memory-driven mode, in which Reg.D is reset to $\ket{0}^{\otimes n_D}$ at every step, to show that Reg.H alone carries the temporal information.
The model can also be trained in the teacher-forcing mode, in which the data of the previous time step are loaded into Reg.D at every step (Sec.~\ref{sec:rowwise}).
On hardware, however, the autoregressive mode is the most natural choice.
A $Z$-basis measurement leaves each data qubit in $\ket{b_j}$, which is exactly the basis encoding of the bit just measured (Appendix~\ref{App:BDE}), so the next QRB acts directly on the post-measurement state, without reset, re-encoding, or classical feed-forward; both alternatives instead insert resets that prolong the idle time of Reg.H.
The seven QRBs therefore unroll into a single static circuit in which one shot yields one complete image, with no classical--quantum round trip within a sample, and the only exchange between the classical optimizer and the processor is one job per epoch.
Training also evaluates exactly the circuit that generates samples, avoiding any mismatch between training on data prefixes and generating from the model's own outputs.

\subsubsection{Gradient Estimation}

Gradients are estimated by simultaneous perturbation stochastic approximation (SPSA)~\cite{spall1992spsa}.
At each epoch, we draw $K=8$ directions $\boldsymbol\Delta^{(k)}\in\{\pm1\}^{90}$ with independent Rademacher entries and evaluate the loss $L_{\pm}^{(k)}=L_{\mathrm{total}}(\boldsymbol\theta\pm c_{\mathrm{SPSA}}\boldsymbol\Delta^{(k)})$ with $c_{\mathrm{SPSA}}=0.1$:
\begin{equation}
\hat{\mathbf g} =\frac{1}{K}\sum_{k=1}^{K} \frac{L_{+}^{(k)}-L_{-}^{(k)}}{2c_{\mathrm{SPSA}}}\, \boldsymbol\Delta^{(k)} . \label{eq:hw_spsa}
\end{equation}
Since $\mathbb{E}[\Delta_i\Delta_j]=\delta_{ij}$, a Taylor expansion gives $\mathbb{E}[\hat{\mathbf g}] =\nabla L_{\mathrm{total}}(\boldsymbol\theta)+O(c_{\mathrm{SPSA}}^2)$ at a cost that is independent of the number of parameters.
For every direction and sign, both class labels are evaluated with 256 shots each, so the $4K=32$ parameter sets of one epoch are submitted as a single job of 8{,}192 shots, whereas a parameter-shift gradient~\cite{mitarai2018qcl} would require $2\times90\times2=360$ circuit evaluations.
The label angles of class $c$ affect only the class-$c$ samples, so their components use the class loss $L_c$ of Eq.~\eqref{eq:gap_loss} instead of $L_{\mathrm{total}}$ of Eq.~\eqref{eq:lse_loss}.
The estimate is passed to Adam~\cite{kingma2015adam} with $\eta_0=0.03$.

\subsubsection{Noise-Adaptive FFF-mode scheduler}

The FFF-mode scheduler of Appendix~\ref{App:FFF_Scheduler} switches modes when the loss crosses fixed thresholds.
In noiseless simulation, these thresholds are reproducible and, for a fixed task, can be set once by a hyperparameter search.
On noisy hardware, the same thresholds caused the scheduler, depending on their values, either to enter Fight Mode excessively or never to enter it.
We therefore let the mode-switching conditions themselves adapt to the hardware during training.
The three Find$\to$Fight triggers of Algorithm~\ref{alg:fff} (new best, sharp drop, and volatility) are expressed in units of the current noise level of the loss,
\begin{equation}
\hat\sigma_\ell=\frac{1.4826}{\sqrt2}\, \mathrm{median}\,|\ell_t-\ell_{t-1}|, \label{eq:hw_noise}
\end{equation}
estimated over the last 100 epochs, and compared with thresholds that share a common multiplier $\kappa$.
After every Find epoch, $\kappa$ is updated by a Robbins--Monro step~\cite{robbins1951stochastic},
\begin{equation}
\log\kappa\leftarrow\log\kappa +a\,\big(\mathbbm{1}[\text{entry}]-p_{\mathrm{entry}}\big), \label{eq:hw_rm}
\end{equation}
with $a=0.7$ and $p_{\mathrm{entry}}=5\times10^{-3}$, which drives the entry rate toward five per 1{,}000 Find epochs: every epoch without an entry slightly relaxes the thresholds, and every entry tightens them by a factor $e^{a}\approx2$.
A watchdog forces an entry after $4/p_{\mathrm{entry}}=800$ Find epochs without one.
All other elements follow Appendix~\ref{App:FFF_Scheduler}, with patience $p=50$, $\eta_{\min}=3\times10^{-5}$, and protection proportion $\pi=0.2$, except that in Fight Mode an epoch counts as an improvement only when the mean loss over the last five epochs falls below its previous minimum by at least $0.25\,\hat\sigma_\ell/\sqrt5$, a quarter of its standard error, rather than whenever a single noisy epoch sets a new minimum.

\subsection{Results}
\label{App:HW_Results}

\begin{figure*}
\centering
\includegraphics[width=0.85\linewidth]{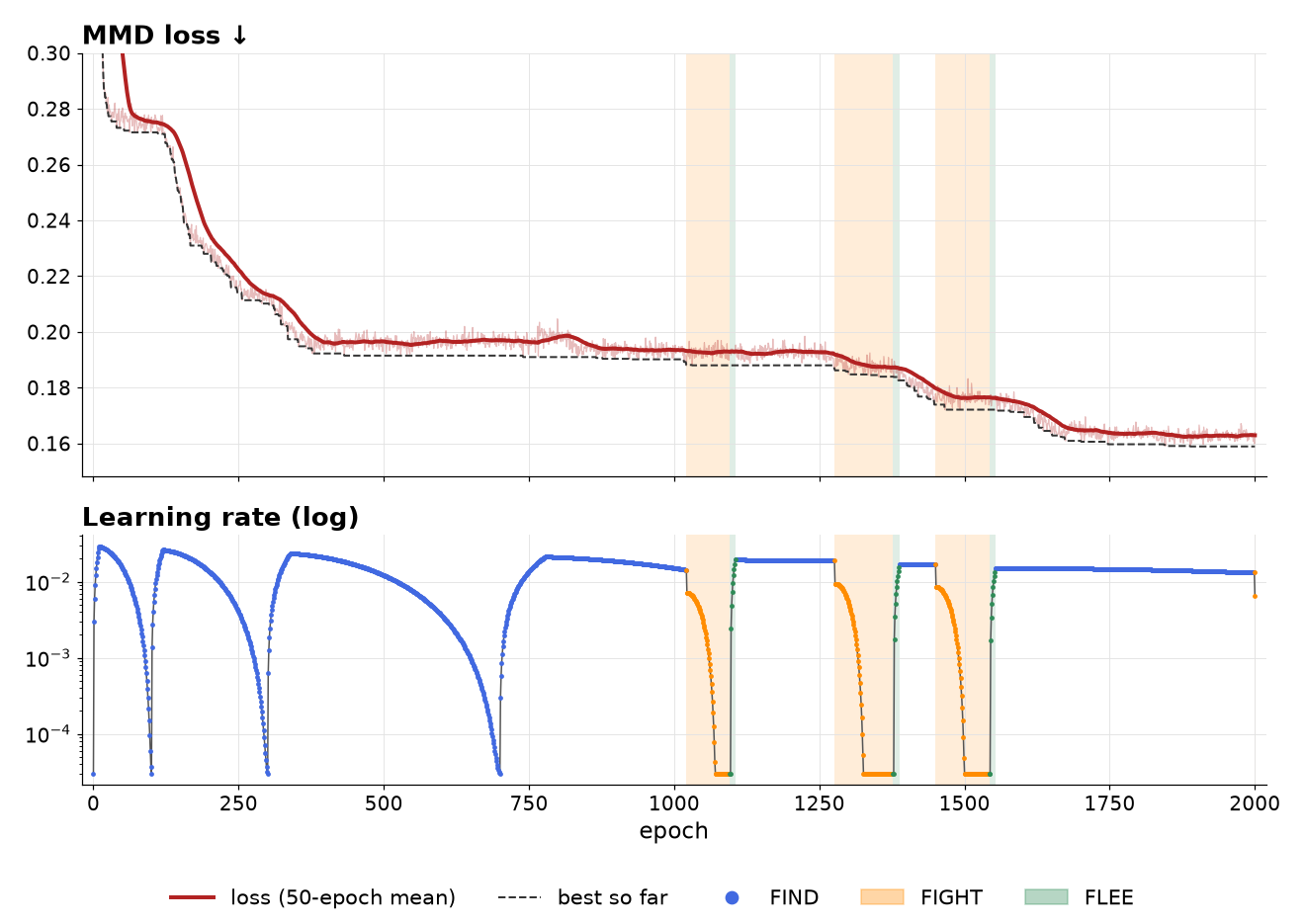}
\caption{Training dynamics on \pittsburgh{}.
Top: MMD loss per epoch (light), its 50-epoch moving average, and the best loss so far.
Bottom: learning rate on a logarithmic scale, colored by the mode of the noise-adaptive FFF-mode scheduler.
Shaded bands in both panels mark Fight (orange) and Flee (green) Modes.}
\label{fig:hw_loss_lr}
\end{figure*}

\begin{figure*}
\centering
\includegraphics[width=\linewidth]{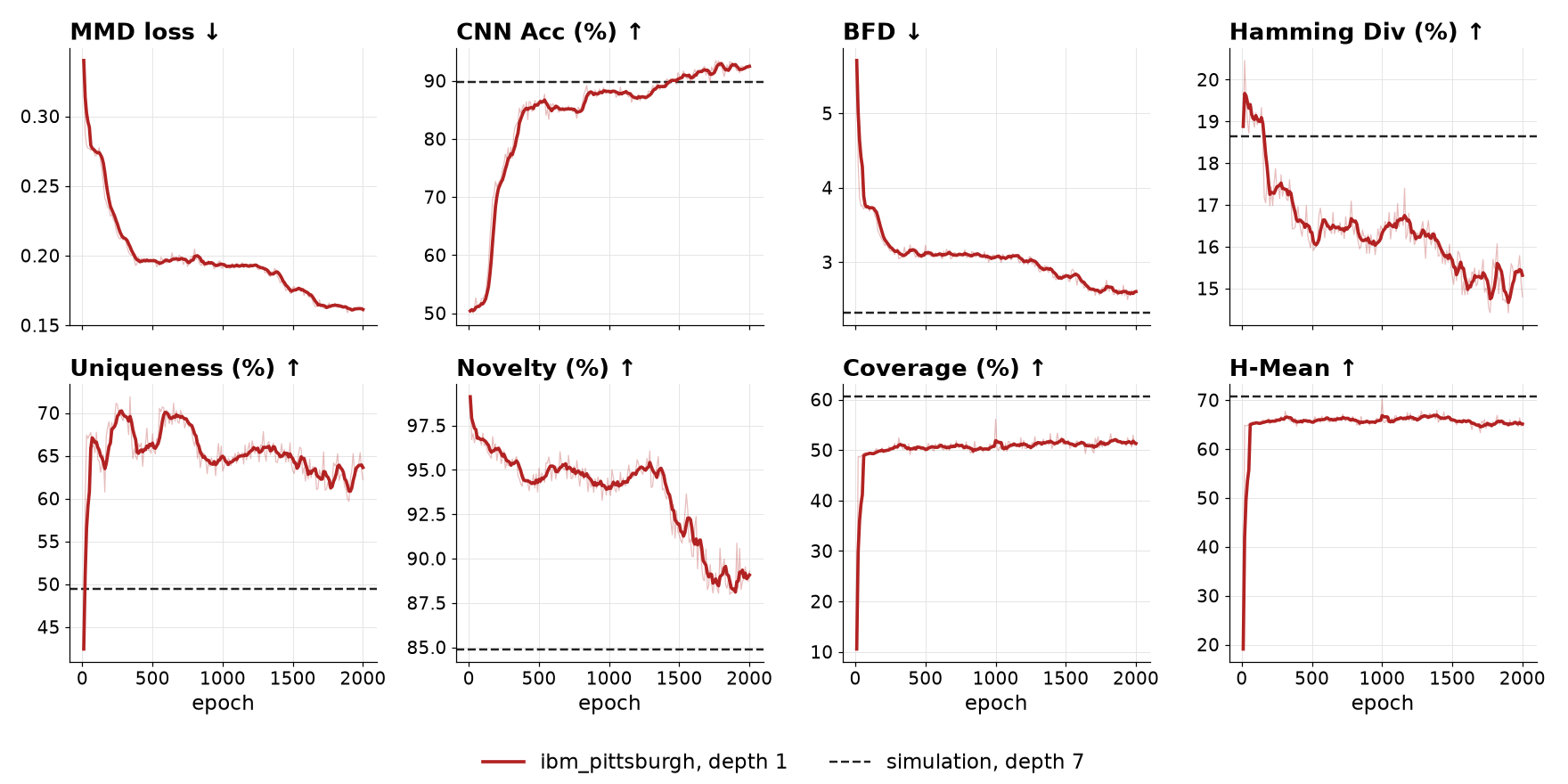}
\caption{Generative metrics during training on \pittsburgh{} (solid lines), compared with the lowest-loss epoch of the noiseless simulation (dashed lines; Table~\ref{tab:ablation}).}
\label{fig:hw_metrics}
\end{figure*}

Figure~\ref{fig:hw_loss_lr} shows the loss and the learning rate over the 2{,}000 training epochs.
The first 1{,}000 epochs were spent entirely in Find Mode.
After the steep initial decrease, the loss stopped improving once the third Find cycle reached its peak learning rate (epoch~$\approx340$) and stayed on a plateau for more than 600 epochs.
Because no entry occurred during this plateau, the entry thresholds relaxed automatically, and the scheduler entered Fight Mode at the first promising point, near epoch~1{,}020.
Neither this first Fight Mode nor the Find Mode that followed it changed the loss appreciably, so the thresholds relaxed further and a second Fight Mode began near epoch~1{,}275.
This time, the loss decreased during Fight Mode, which repeatedly reset the patience counter and extended Fight Mode to about twice its patience.
After the second Flee Mode, the loss dropped markedly in the subsequent Find Mode even though the learning rate was nearly constant.
In this situation, broad exploration at a high learning rate is more useful than returning to Fight Mode; because the preceding entry had tightened the thresholds, this Find Mode was protected from switching back to Fight Mode at the first sign of improvement, and the next entry was deferred accordingly.
The final Fight and Find Modes then produced further decreases of the loss.

Notably, the learning rate spans the same range in all modes: the peaks and troughs of the Find cycles coincide with the peak reached at the end of each Flee Mode and with the floor reached in Fight Mode.
What differs is when and how quickly the learning rate falls and rises, and this alone decides whether a converged loss stays where it is or resumes its descent.
On noisy hardware, the loss of a variational model may stall after a rapid initial decrease, as noise flattens the training landscape~\cite{wang2021noise}, or it may oscillate without converging.
The present run shows that the scheduler can resume the descent in the first situation; whether its noise-normalized entry rule also helps in the second situation remains to be tested.

Figure~\ref{fig:hw_metrics} compares the training on \pittsburgh{} (depth~1, 90 parameters, 2{,}000 epochs) with the lowest-loss epoch of the noiseless simulation (depth~7, 413 parameters, 20{,}000 epochs).
CNN accuracy keeps increasing throughout training and surpasses the simulated value, while BFD keeps decreasing toward it.
The hardware model thus generates samples that express the distinguishing features of the digits 0 and 1 more clearly, while the generated distribution still differs from the data distribution in its pixel statistics.
Novelty and uniqueness remain above the simulated values, whereas Hamming diversity decreases steadily below it: the samples of each class become more alike, concentrating around a class-typical shape, while remaining distinct from one another and from the training images.
This again departs from the data distribution, but shows that training proceeded in the direction of separating the two classes clearly.
H-mean remains below the simulation but above every classical baseline of Table~\ref{tab:fair_comparison}.
The bottom panel of Fig.~\ref{fig:hardware} shows the samples generated on \pittsburgh{}; the corresponding samples of the simulated HQRNN are shown in Fig.~\ref{fig:results1}(a).

These results show that, with a loss function, circuit structure, and scheduler adapted to the hardware, a model trained with one tenth of the epochs and about one fifth of the parameters achieves results comparable to the noiseless simulation directly on real quantum hardware.
Since all loss evaluations and samples are obtained on the processor, and the generated samples are used without classical post-processing, the framework introduced in this work applies end-to-end to current noisy hardware, rather than only to idealized simulation.

\section{FFF-mode scheduler}
\label{App:FFF_Scheduler}

The FFF-mode scheduler is a dynamic learning-rate state machine designed for the rugged, non-convex loss landscapes of parameterized quantum circuits, which can contain many poor local minima~\cite{you2021exponentially,anschuetz2022quantum}.
Fixed schedules such as cosine annealing~\cite{loshchilov2017sgdr} are prone to premature convergence to such minima; the FFF-mode scheduler instead adapts the learning rate to the observed loss trajectory.
It operates in three modes: a global exploration mode (Find Mode), a focused exploitation mode (Fight Mode), and a stagnation-escape mode (Flee Mode).
A learning-rate schedule cannot compensate for exponentially vanishing gradients (barren plateaus~\cite{mcclean2018barren,wang2021noise}), which call for other remedies such as suitable initialization~\cite{zhang2022escaping,park2024hamiltonian}; the role of the FFF-mode scheduler is to escape poor local minima and stagnation in regions where the gradient remains informative.
Figure~\ref{fig:results1}(b) shows the learning rate and the mode sequence of a representative run in noiseless simulation, and Fig.~\ref{fig:hw_loss_lr} shows those of the noise-adaptive variant on \pittsburgh{} (Appendix~\ref{App:HW_Training}).

\subsection{Hyperparameter Specifications}

\paragraph{Scheduler parameters}
The following parameters govern the overall cycle structure of the scheduler.
\begin{itemize}
\item \(T_0\): Length (in epochs) of the first cosine half-cycle in Find Mode.
\item \(\mu\): Restart period multiplier; \(T\leftarrow\lfloor\mu T\rfloor\) after each restart, allowing progressively longer exploration windows.
\item \(\rho_s\): Peak learning-rate attenuation per cycle: \(\eta_{\mathrm{peak}}^{(i+1)}=\rho_s\eta_{\mathrm{peak}}^{(i)}\).
Values below 1 cause the exploration amplitude to shrink over time.
\item \(r_{\mathrm{wu}}\): Flee-length ratio; when a Fight Mode of \(\Delta_{\mathrm{fight}}\) epochs ends, the subsequent Flee Mode lasts \(T_{\mathrm{flee}}=\max(1,\lceil r_{\mathrm{wu}}\,\Delta_{\mathrm{fight}}\rceil)\) epochs (Algorithm~\ref{alg:fff}, line~39).
\item \(b_{\mathrm{fw}}\): Boolean; if true, the number of learning-rate warm-up steps equals the number of Flee steps, tying the durations of the two transition phases.
\item \(b_{\mathrm{ws}}\): Boolean; if true, the learning rate is re-warmed after every Fight exit, preventing a sudden jump in the learning rate.
\end{itemize}

\paragraph{Mode parameters}
The following parameters control the trigger conditions and behavior of each individual mode.
\begin{itemize}
\item \(\beta_{\mathrm{EMA}}\): Exponential moving average (EMA) smoothing coefficient: \(\hat{\ell}_t=\beta_{\mathrm{EMA}}\hat{\ell}_{t-1}+(1-\beta_{\mathrm{EMA}})\ell_t\).
Higher values produce a smoother loss signal.
\item \(\pi\): Protection proportion; mode transitions are suppressed during the first \(\pi T_{\max}\) epochs to avoid premature switching during initialization.
\item \(\delta_{\mathrm{start}},\delta_{\mathrm{end}}\): Annealed relative-drop threshold for the Find\(\to\)Fight transition, decreased linearly from \(\delta_{\mathrm{start}}\) to \(\delta_{\mathrm{end}}\) over training.
\item \(r_{\mathrm{ff}}\): Learning-rate divisor on Fight entry: \(\eta_0^F=\eta_{\mathrm{find}}/r_{\mathrm{ff}}\).
Ensures exploitation begins with a smaller step size.
\item \(\lambda_{\mathrm{fd}}\): Exponential decay rate in Fight Mode: \(\eta_t=\eta_{\min}+(\eta_0^F-\eta_{\min})e^{-\lambda_{\mathrm{fd}}s}\), where \(s=t-t_{\mathrm{F}}\) is the number of epochs elapsed since the Fight entry at epoch \(t_{\mathrm{F}}\).
\item \(p\): Patience; the maximum number of non-improving epochs in Fight Mode before the transition to Flee Mode.
\item \(c\): Cooldown epochs after any mode change, preventing immediately consecutive transitions.
\item \(N_{\mathrm{stop}}\): Maximum number of Flee events before training terminates, providing a natural stopping criterion.
\item \(W_v\): Rolling window size for volatility detection.
\item \(\xi_{\mathrm{start}},\xi_{\mathrm{end}}\): Annealed coefficient-of-variation threshold for the volatility trigger.
\item \(v\): Number of consecutive volatile windows required before a volatility-triggered Find\(\to\)Fight transition.
\item \(\phi_{\mathrm{ff}}\): Hit-rate threshold for Super-Fight activation; if the fraction of improving epochs within the last \(W_{\mathrm{ff}}\) epochs exceeds \(\phi_{\mathrm{ff}}\), the learning rate is multiplied by \(m_{\mathrm{sf}}\).
\item \(W_{\mathrm{ff}}\): Sliding-window length for the Super-Fight hit-rate computation.
\item \(m_{\mathrm{sf}}\): Learning-rate multiplier in Super-Fight: \(\eta_{\mathrm{SF}}=m_{\mathrm{sf}}\,\eta_{\mathrm{fight}}\).
\end{itemize}

\subsection{Mode Transition Logic and Pseudocode}
\label{App:pse}

The annealed thresholds decrease linearly over training, so that the scheduler becomes progressively more sensitive to loss drops and to volatility as training proceeds:
\begin{align}
\delta_t &= \delta_{\mathrm{start}} -(\delta_{\mathrm{start}}-\delta_{\mathrm{end}}) \frac{t}{T_{\max}},\\
\xi_t &= \xi_{\mathrm{start}} -(\xi_{\mathrm{start}}-\xi_{\mathrm{end}}) \frac{t}{T_{\max}}
\end{align}
The relative loss drop and the rolling coefficient of variation (CV) are computed as
\begin{equation}
\Delta_{\mathrm{rel},t} = \frac{\hat{\ell}_{t-1}-\ell_t}{\hat{\ell}_{t-1}+\varepsilon}, \qquad \mathrm{CV}_t = \frac{\mathrm{std}(\{\ell_s\}_{s=t-W_v+1}^{t})}{\mathrm{mean}(\{\ell_s\}_{s=t-W_v+1}^{t})+\varepsilon}.
\end{equation}
In Algorithm~\ref{alg:fff}, \(k_{\mathrm{cd}}\) is the number of remaining cooldown epochs, \(k_{\mathrm{ni}}\) the number of consecutive non-improving Fight epochs, \(k_{\mathrm{vol}}\) the number of consecutive volatile windows, \(k_{\mathrm{flee}}\) the number of remaining Flee epochs out of \(T_{\mathrm{flee}}\), \(t_{\mathrm{F}}\) the epoch of the most recent Fight entry, \(\mathcal{W}\) the window of the last \(W_{\mathrm{ff}}\) improvement indicators, and \(\eta^{\mathrm{SGDR}}_t\) the learning rate of cosine annealing with warm restarts.

\begin{algorithm}[!tbp]
\small
\caption{State machine of the FFF-mode scheduler, executed once per epoch \(t\).}
\label{alg:fff}
\begin{algorithmic}[1]
\STATE \textbf{Input:} loss \(\ell_t\), epoch \(t\), state \((M,\ell^*,k_{\mathrm{cd}},k_{\mathrm{ni}},n_{\mathrm{flee}},k_{\mathrm{vol}},k_{\mathrm{flee}},t_{\mathrm{F}})\)
\STATE \textbf{Output:} updated mode \(M\), learning rate \(\eta_t\)
\STATE \(\hat{\ell}_t \leftarrow \beta_{\mathrm{EMA}}\hat{\ell}_{t-1}+(1-\beta_{\mathrm{EMA}})\ell_t\)
\STATE \(\Delta_{\mathrm{rel}} \leftarrow (\hat{\ell}_{t-1}-\ell_t)/(\hat{\ell}_{t-1}+\varepsilon)\)
\STATE \(I_t \leftarrow \mathbbm{1}[\ell_t < \ell^*]\) \COMMENT{improvement indicator}
\IF{\(I_t\)}
\STATE \(\ell^* \leftarrow \ell_t\)
\ENDIF
\IF{\(k_{\mathrm{cd}} > 0\)}
\STATE \(k_{\mathrm{cd}} \leftarrow k_{\mathrm{cd}} - 1\);\quad\textbf{return}
\ENDIF
\IF{\(t < \pi\cdot T_{\max}\)}
\STATE \textbf{return} \COMMENT{protection window}
\ENDIF
\IF{\(M = \mathrm{Find}\)}
\STATE \(k_{\mathrm{vol}} \leftarrow k_{\mathrm{vol}}+1\) if \(\mathrm{CV}_t > \xi_t\), else \(k_{\mathrm{vol}} \leftarrow 0\)
\IF{\(I_t\)}
\STATE \(M \leftarrow \mathrm{Fight}\), \(t_{\mathrm{F}}\leftarrow t\) \COMMENT{new global best}
\ELSIF{\(\Delta_{\mathrm{rel}} \ge \delta_t\)}
\STATE \(M \leftarrow \mathrm{Fight}\), \(t_{\mathrm{F}}\leftarrow t\) \COMMENT{sharp loss drop}
\ELSIF{\(k_{\mathrm{vol}} \ge v\)}
\STATE \(M \leftarrow \mathrm{Fight}\), \(t_{\mathrm{F}}\leftarrow t\) \COMMENT{high volatility}
\ENDIF
\IF{\(n_{\mathrm{flee}} \ge N_{\mathrm{stop}}\)}
\STATE Terminate training
\ENDIF
\ELSIF{\(M = \mathrm{Fight}\)}
\IF{\(I_t\)}
\STATE \(k_{\mathrm{ni}} \leftarrow 0\)
\ELSE
\STATE \(k_{\mathrm{ni}} \leftarrow k_{\mathrm{ni}} + 1\)
\ENDIF
\STATE Append \(I_t\) to \(\mathcal{W}\)
\STATE \(h \leftarrow \mathrm{mean}(\mathcal{W})\) \COMMENT{hit rate}
\IF{\(h \ge \phi_{\mathrm{ff}}\) \textbf{and not} Super-Fight}
\STATE Activate Super-Fight
\ENDIF
\IF{\(k_{\mathrm{ni}} \ge p\) \textbf{and} \(k_{\mathrm{cd}} = 0\)}
\STATE \(T_{\mathrm{flee}} \leftarrow \max\!\left(1,\lceil(t-t_{\mathrm{F}})\,r_{\mathrm{wu}}\rceil\right)\);\quad \(k_{\mathrm{flee}} \leftarrow T_{\mathrm{flee}}\)
\STATE \(M \leftarrow \mathrm{Flee}\);\quad \(n_{\mathrm{flee}} \leftarrow n_{\mathrm{flee}}+1\)
\ENDIF
\ELSIF{\(M = \mathrm{Flee}\)}
\STATE \(k_{\mathrm{flee}} \leftarrow k_{\mathrm{flee}} - 1\)
\IF{\(k_{\mathrm{flee}} \le 0\) \textbf{and} \(k_{\mathrm{cd}} = 0\)}
\STATE \(M \leftarrow \mathrm{Find}\)
\ENDIF
\ENDIF
\IF{\(M = \mathrm{Find}\)}
\STATE \(\eta_t \leftarrow \eta^{\mathrm{SGDR}}_t\) \COMMENT{cosine annealing with warm restarts}
\ELSIF{\(M = \mathrm{Fight}\)}
\STATE \(s \leftarrow t - t_{\mathrm{F}}\)
\STATE \(\eta_t \leftarrow \eta_{\min}+(\eta_0^F-\eta_{\min})e^{-\lambda_{\mathrm{fd}}s}\)
\IF{Super-Fight}
\STATE \(\eta_t \leftarrow m_{\mathrm{sf}}\,\eta_t\)
\ENDIF
\ELSIF{\(M = \mathrm{Flee}\)}
\STATE \(u \leftarrow 1-k_{\mathrm{flee}}/T_{\mathrm{flee}}\)
\STATE \(\eta_t \leftarrow \eta_{\min}+(\eta_{\mathrm{peak}}-\eta_{\min})\,u\) \COMMENT{linear ramp-up}
\ENDIF
\end{algorithmic}
\end{algorithm}

\noindent\textbf{Remark D.1.}
The Fight transition on the improvement indicator \(I_t\) (line~17) fires for arbitrarily small improvements that the thresholded \(\delta_t\) on line~19 would miss.
The two conditions therefore serve distinct purposes: the former captures any update of the best loss, while the latter captures large single-step drops even without a new global best.

\noindent\textbf{Remark D.2.}
The cycle peak after a Fight exit is attenuated to account for the elapsed training budget:
\begin{equation}
\eta_{\mathrm{peak}}^{\mathrm{new}} = \eta_{\mathrm{peak}}^{\mathrm{cur}} \cdot\rho_s \cdot\max\!\left(0,\;1-\frac{\Delta_{\mathrm{fight}}}{T_{\max}}\right)
\end{equation}
This prevents the scheduler from assigning a large learning-rate budget late in training, when little budget remains.

\section{Gap-Matching MMD Loss}
\label{App:GapMMD}

The Gap-Matching MMD loss is the training objective used for the binary image generation task.
Standard per-class MMD minimizes the distributional discrepancy between generated and real samples independently for each class, but provides no constraint on the relative geometry between classes.
In practice, training with this loss alone tends toward mode collapse~\cite{goodfellow2014gan,salimans2016improved}, in which the generated digit classes blend into each other.
The Gap-Matching loss addresses this by augmenting the per-class MMD with a penalty term that drives the distance between the generated samples of each class and the real data of the other class toward the inter-class distance measured on the real training data.
Combined with a LogSumExp-based adaptive weighting scheme, the loss dynamically prioritizes whichever class exhibits the higher instantaneous loss, further suppressing collapse during training.

\subsection{Hyperparameter Specifications}

\begin{itemize}
\item \(\sigma\): RBF bandwidth parameter; \(\gamma=1/(2\sigma^2)\).
Larger \(\sigma\) yields a smoother, more global kernel that is sensitive to distributional differences at a coarser scale.
A common heuristic sets \(\sigma\) to the median pairwise distance between samples~\cite{gretton2012kernel}.
\item \(\lambda\): Penalty weight on the inter-class gap term in \(L_c\).
Setting \(\lambda=0\) recovers vanilla per-class MMD; large \(\lambda\) enforces separation at the expense of per-class fidelity.
\item \(k\): LogSumExp temperature parameter.
\(k\to\infty\) approaches \(\max(L_0,L_1)\); \(k\to0^+\) approaches \(\tfrac{1}{2}(L_0+L_1)\).
\end{itemize}

\subsection{RBF Kernel and Its Reproducing Kernel Hilbert Space}

\begin{equation}
k_\gamma(x,x') = \exp\!\left(-\gamma\|x-x'\|^2\right),\qquad \gamma = \frac{1}{2\sigma^2}
\end{equation}

\noindent\textbf{Theorem E.1 (Characteristic property).}
\(\mathrm{MMD}(P,Q)=0\iff P=Q\).

\noindent\textit{Proof sketch.}
The Fourier transform \(\hat{k}_\gamma(\omega)=(\pi/\gamma)^{d/2}\exp(-\|\omega\|^2/(4\gamma))\) is strictly positive everywhere on \(\mathbb{R}^d\).
A bounded continuous translation-invariant kernel on \(\mathbb{R}^d\) is characteristic if and only if the support of its Fourier transform is all of \(\mathbb{R}^d\)~\cite{sriperumbudur2010hilbert} (see also Ref.~\cite{fukumizu2007kernel}); the RBF kernel is therefore characteristic.\hfill\(\blacksquare\)

\paragraph{Empirical estimator}
The unbiased empirical estimator of \(\mathrm{MMD}^2\) is~\cite{gretton2012kernel}:
\begin{align}
&\widehat{\mathrm{MMD}^2}_{\mathrm{u}}(P,Q) = \frac{1}{n_P(n_P{-}1)}\sum_{i\neq j}k(x_i,x_j) \nonumber\\
&\quad -\frac{2}{n_Pn_Q}\sum_{i,j}k(x_i,y_j) +\frac{1}{n_Q(n_Q{-}1)}\sum_{i\neq j}k(y_i,y_j)
\end{align}
In practice, we use the biased estimator of Sec.~\ref{sec:related_training}, which includes the diagonal terms.
It differs from the unbiased estimator by \(\mathcal{O}(1/n_P+1/n_Q)\) and, unlike the unbiased estimator, is always non-negative.

\paragraph{Bandwidth selection}
Following the median heuristic, \(\sigma\) is chosen on the order of the median pairwise distance between samples, \(\sigma^*\approx\operatorname{median}_{i,j}\|x_i-x_j\|\).

\subsection{\texorpdfstring{Gap-Matching Penalty: Role of $\lambda$}{Gap-Matching Penalty: Role of lambda}}

\paragraph{Limiting cases}
At \(\lambda=0\), the loss reduces to vanilla per-class MMD with no inter-class constraint.
As \(\lambda\to\infty\), the gap term dominates, enforcing inter-class separation at the expense of per-class fidelity.

\paragraph{Gradient decomposition}
Differentiating Equation~\eqref{eq:gap_loss} with respect to the circuit parameters \(\theta\) yields:
\begin{align}
\nabla_\theta L_c &= \nabla_\theta\mathrm{MMD}(P^{(c)},Q^{(c)}) \nonumber\\
&\quad +2\lambda\,e_c \cdot\nabla_\theta\mathrm{MMD}(P^{(c)},Q^{(\bar{c})})
\end{align}
where \(e_c=\mathrm{MMD}(P^{(c)},Q^{(\bar{c})})-\mathrm{MMD}_{\mathrm{target}}\).
When \(e_c>0\), the correction pushes \(P^{(c)}\) toward \(Q^{(\bar{c})}\); when \(e_c<0\), it pushes \(P^{(c)}\) away from \(Q^{(\bar{c})}\).
The self-annealing property follows: as the inter-class gap converges to the target, \(e_c\to0\) and the correction term vanishes automatically.

\noindent\textbf{Lemma E.2 (Global minimizers).}
If the model family contains \(Q^{(c)}\), the global minimum of \(L_c\) is zero, and it is attained exactly when \(P^{(c)}_\theta=Q^{(c)}\).
At such a point, \(\mathrm{MMD}(P^{(c)}_\theta,Q^{(\bar{c})})=\mathrm{MMD}_{\mathrm{target}}\) and \(\nabla_\theta L_c=0\).

\noindent\textit{Proof.}
Both terms of \(L_c\) are non-negative, so \(L_c\ge0\).
If \(P^{(c)}_\theta=Q^{(c)}\), the first term vanishes, and because \(Q^{(\bar{c})}\) is the fixed distribution of the real data, \(\mathrm{MMD}(P^{(c)}_\theta,Q^{(\bar{c})})=\mathrm{MMD}(Q^{(c)},Q^{(\bar{c})})=\mathrm{MMD}_{\mathrm{target}}\), so the second term vanishes as well and \(L_c=0\).
Conversely, \(L_c=0\) requires \(\mathrm{MMD}(P^{(c)}_\theta,Q^{(c)})=0\), i.e., \(P^{(c)}_\theta=Q^{(c)}\) by Theorem~E.1.
Since \(L_c\) attains its minimum at such a point, \(\nabla_\theta L_c=0\) there.\hfill\(\blacksquare\)

\subsection{LogSumExp Adaptive Class Weighting}

The LogSumExp (LSE) aggregation provides a smooth, differentiable approximation to the maximum of the two per-class losses:
\begin{equation}
\mathrm{LSE}_k(L_0,L_1) = \frac{1}{k}\log\!\left(e^{kL_0}+e^{kL_1}\right)
\end{equation}

\noindent\textbf{Theorem E.3 (Approximation bound).}
For any \(L_0,L_1\ge0\) and \(k>0\):
\begin{equation}
\max(L_0,L_1) \le \mathrm{LSE}_k(L_0,L_1) \le \max(L_0,L_1)+\frac{\log 2}{k}
\end{equation}

\noindent\textit{Proof.}
\emph{Lower bound:} \(e^{kL_0}+e^{kL_1}\ge e^{k\max(L_0,L_1)}\).
\emph{Upper bound:} Let \(M=\max(L_0,L_1)\).
Then \(e^{kL_0}+e^{kL_1}\le2e^{kM}\), giving \(\mathrm{LSE}_k\le M+(\log2)/k\).\hfill\(\blacksquare\)

The gradient of \(L_{\mathrm{total}}\) with respect to each class loss is the softmax weight:
\begin{equation}
\frac{\partial L_{\mathrm{total}}}{\partial L_c} = \frac{e^{kL_c}}{e^{kL_0}+e^{kL_1}} \eqqcolon\sigma_k(L_c)
\end{equation}
When \(L_0\gg L_1\), \(\sigma_k(L_0)\to1\) and the optimizer focuses entirely on the harder class; when \(L_0\approx L_1\), both classes receive equal weight.
The full gradient decomposes as:
\begin{equation}
\nabla_\theta L_{\mathrm{total}} = \sigma_k(L_0)\nabla_\theta L_0 +\sigma_k(L_1)\nabla_\theta L_1
\end{equation}
In the training run of Fig.~\ref{fig:results1}(b), the digit-0 loss remains above the digit-1 loss for most of the run, and the total loss lies just above the digit-0 loss, within the bound of Theorem~E.3; the larger gradient weight is therefore assigned to digit~0, the harder class.

\subsection{Target MMD and Mode-Collapse Prevention}

The reference inter-class distance is estimated once from the training set prior to training~\cite{gretton2012kernel}:
\begin{equation}
\mathrm{MMD}_{\mathrm{target}}=\mathrm{MMD}(Q^{(0)},Q^{(1)})
\end{equation}
Without the gap term, a generator minimizing only per-class MMD may satisfy both class losses by collapsing \(P^{(0)}_\theta\approx P^{(1)}_\theta\), if the collapsed distribution is close to both real classes in the kernel metric.
By the triangle inequality in the reproducing kernel Hilbert space \(\mathcal{H}_k\) of the kernel \(k\):
\begin{align}
&\mathrm{MMD}(P^{(0)}_\theta,P^{(1)}_\theta) \ge\nonumber \\
&\qquad\mathrm{MMD}_{\mathrm{target}} -\mathrm{MMD}(P^{(0)}_\theta,Q^{(0)}) -\mathrm{MMD}(P^{(1)}_\theta,Q^{(1)})
\end{align}
This bound involves the per-class terms alone: once the per-class fidelity is high, the generated inter-class distance is already close to \(\mathrm{MMD}_{\mathrm{target}}\), consistent with Lemma~E.2.
The gap term therefore does not change the optimum of the loss.
Its role is to regularize the training path: it penalizes intermediate states in which the generated classes drift toward a common distribution while the per-class losses are still large.

\section{Evaluation Details}
\label{App:Evaluation}

\subsection{Hyperparameter Configuration}

Table~\ref{tab:hyperparams} lists all hyperparameters for both experimental settings.

\begin{table}[!t]
\centering
\caption{Hyperparameters for digit generation in noiseless simulation and for time-series prediction (S\&P~500).
A dash denotes a parameter that does not apply.}
\label{tab:hyperparams}
\begin{tabular}{lcc}
\toprule
\textbf{Parameter} & \textbf{\shortstack{Digit\\ generation}} & \textbf{\shortstack{Time\\ series}} \\
\midrule
\multicolumn{3}{l}{\textit{Architecture}} \\
\(n_D\) (data qubits) & 7 & 6 \\
\(n_H\) (hidden qubits) & 7 & 6 \\
Depth \(d\) & 7 & 1 \\
Sequence length \(L_{\mathrm{seq}}\) & 7 & 10 \\
Resolution exponent \(\nu\) & --- & 10 \\
Final \(U_3\) layer on Reg.D & No & Yes \\
\midrule
\multicolumn{3}{l}{\textit{Training}} \\
Max epochs & 20{,}000 & 1{,}000 \\
\(\eta_0\) & 0.1 & 0.01 \\
\(\eta_{\min}\) & 1e-8 & 1e-6 \\
Clip norm & 1e-4 & 1e-6 \\
Weight decay & 0.0 & 0.0 \\
\midrule
\multicolumn{3}{l}{\textit{FFF-mode scheduler: scheduler parameters}} \\
\(T_0\) & 100 & 20 \\
\(\mu\) & 2.0 & 2.0 \\
\(\rho_s\) & 0.9 & 0.9 \\
\(r_{\mathrm{wu}}\) & 0.1 & 0.05 \\
\(b_{\mathrm{fw}}\) & True & True \\
\(b_{\mathrm{ws}}\) & True & True \\
\midrule
\multicolumn{3}{l}{\textit{FFF-mode scheduler: mode parameters}} \\
\(\beta_{\mathrm{EMA}}\) & 0.95 & 0.90 \\
\(\pi\) & 0.2 & 0.5 \\
\(\delta_{\mathrm{start}}\) & 0.25 & 0.50 \\
\(\delta_{\mathrm{end}}\) & 0.20 & 0.30 \\
\(r_{\mathrm{ff}}\) & 2.0 & 2.0 \\
\(\lambda_{\mathrm{fd}}\) & 0.005 & 0.01 \\
\(p\) & 500 & 100 \\
\(c\) & 10 & 10 \\
\(N_{\mathrm{stop}}\) & 10 & 10 \\
\(W_v\) & 50 & 50 \\
\(\xi_{\mathrm{start}}\) & 0.25 & 0.40 \\
\(\xi_{\mathrm{end}}\) & 0.15 & 0.30 \\
\(v\) & 10 & 5 \\
\(\phi_{\mathrm{ff}}\) & 0.2 & 0.5 \\
\(W_{\mathrm{ff}}\) & 50 & 40 \\
\(m_{\mathrm{sf}}\) & 0.5 & 0.5 \\
\midrule
\multicolumn{3}{l}{\textit{MMD loss}} \\
\(\sigma\) & 3.0 & 3.0 \\
\(\lambda\) & 0.5 & --- \\
\(k\) & 15.0 & --- \\
\bottomrule
\end{tabular}
\end{table}

\subsection{Parameter Count Analysis}

\subsubsection{HQRNN Parameter Formula}

Let \(n_q=n_D+n_H\).
The total parameter count is:
\begin{align}
&\underbrace{3\,d\,n_q}_{\theta_{\mathrm{1q}}} +\underbrace{d\,n_D}_{\theta_{\mathrm{zzD}}} +\underbrace{d\,n_H}_{\theta_{\mathrm{zzH}}} \nonumber\\
&\quad +\underbrace{\min(n_D,n_H)}_{\theta_{\mathrm{zzX}}} +\underbrace{n_{\mathrm{classes}}\cdot n_H}_{\mathrm{label}} \label{eq:param_count}
\end{align}
The cross-register angles \(\theta_{\mathrm{zzX}}\) are shared among the \(d\) layers and therefore do not scale with \(d\).
For the time-series model (\(d=1\)), the final \(U_3\) layer on Reg.D adds \(\theta_{\mathrm{1q}}^{\mathrm{f}}=3n_D\) parameters (Appendix~\ref{App:GateDerivation}).

\begin{table}[!t]
\centering
\caption{Breakdown of the HQRNN parameter count.}
\label{tab:param_formula}
\resizebox{\columnwidth}{!}{\begin{tabular}{lll}
\toprule
\textbf{Variable} & \textbf{Formula} & \textbf{Description} \\
\midrule
\(\theta_{\mathrm{1q}}\) & \(3\times d\times n_q\) & \(U_3\) rotation angles \\
\(\theta_{\mathrm{zzD}}\) & \(d\times n_D\) & Intra-Reg.D ZZ coupling \\
\(\theta_{\mathrm{zzH}}\) & \(d\times n_H\) & Intra-Reg.H ZZ coupling \\
\(\theta_{\mathrm{zzX}}\) & \(\min(n_D,n_H)\) & Cross-register ZZ coupling (shared across layers) \\
label & \(n_{\mathrm{classes}}\times n_H\) & \(R_y\) label embedding \\
\(\theta_{\mathrm{1q}}^{\mathrm{f}}\) & \(3\times n_D\) & Final \(U_3\) layer on Reg.D (time series) \\
\midrule
\textbf{Total} & \multicolumn{2}{l}{\(4\,d\,n_q+\min(n_D,n_H)+n_{\mathrm{classes}}\cdot n_H\) (\(+\,3n_D\) for the time series)} \\
\bottomrule
\end{tabular}}
\end{table}

\subsubsection{Digit Generation and Time-Series Prediction}

Table~\ref{tab:param_counts} evaluates Eq.~\eqref{eq:param_count} for the two configurations used in this work: \(n_D=n_H=7\), \(n_q=14\), \(d=7\), and \(n_{\mathrm{classes}}=2\) for digit generation, and \(n_D=n_H=6\), \(n_q=12\), \(d=1\), and \(n_{\mathrm{classes}}=1\) for time-series prediction.
The time-series model is unconditional: its label embedding reduces to the \(n_H=6\) angles of a single fixed label.
Together with the 18 angles of the final \(U_3\) layer on Reg.D, the model has 78 trainable parameters.

\begin{table}[!t]
\centering
\caption{HQRNN parameter counts for digit generation and time-series prediction.}
\label{tab:param_counts}
\setlength{\tabcolsep}{4pt}
\begin{tabular}{lcccc}
\toprule
& \multicolumn{2}{c}{\textbf{Digit generation}} & \multicolumn{2}{c}{\textbf{Time series}} \\
\cmidrule(lr){2-3}\cmidrule(lr){4-5}
\textbf{Variable} & \textbf{Calculation} & \textbf{Count} & \textbf{Calculation} & \textbf{Count} \\
\midrule
\(\theta_{\mathrm{1q}}\) & \(3\times7\times14\) & 294 & \(3\times1\times12\) & 36 \\
\(\theta_{\mathrm{zzD}}\) & \(7\times7\) & 49 & \(1\times6\) & 6 \\
\(\theta_{\mathrm{zzH}}\) & \(7\times7\) & 49 & \(1\times6\) & 6 \\
\(\theta_{\mathrm{zzX}}\) & \(\min(7,7)\) & 7 & \(\min(6,6)\) & 6 \\
label & \(2\times7\) & 14 & \(1\times6\) & 6 \\
\(\theta_{\mathrm{1q}}^{\mathrm{f}}\) & --- & --- & \(3\times6\) & 18 \\
\midrule
\textbf{Total} & & \textbf{413} & & \textbf{78} \\
\bottomrule
\end{tabular}
\end{table}

\subsubsection{Classical Baselines --- Digit Generation}

Table~\ref{tab:classical_gen} lists the parameters of the six classical generative baselines, whose totals lie between 413 and 418.

\begin{table}[!t]
\centering
\caption{Parameter counts of the six classical generative baselines for \(7{\times}7\) images.}
\label{tab:classical_gen}
\resizebox{\columnwidth}{!}{\begin{tabular}{lllc}
\toprule
\textbf{Model} & \textbf{Parameter} & \textbf{Shape} & \textbf{Count} \\
\midrule
\multirow{5}{*}{\shortstack[l]{MADE~\cite{germain2015made}\\$H_1=3$, $H_2=4$}} & Input layer \(W_1, b_1\) & \(49\times3,\;3\) & 150 \\
& Hidden layer \(W_2, b_2\) & \(3\times4,\;4\) & 16 \\
& Output layer \(W_3, b_3\) & \(4\times49,\;49\) & 245 \\
& Label embedding & \(2\times3\) & 6 \\
\cmidrule{2-4}
& \textbf{Total} & & \textbf{417} \\
\midrule
\multirow{5}{*}{\shortstack[l]{NADE~\cite{uria2016nade}\\$H_1=3$, $H_2=4$}} & Input layer \(W, c\) & \(49\times3,\;3\) & 150 \\
& Hidden layer \(W_2, b_2\) & \(3\times4,\;4\) & 16 \\
& Output layer \(V, b\) & \(4\times49,\;49\) & 245 \\
& Label embedding & \(2\times3\) & 6 \\
\cmidrule{2-4}
& \textbf{Total} & & \textbf{417} \\
\midrule
\multirow{5}{*}{\shortstack[l]{PixelRNN~\cite{oord2016pixel}\\$H=8$, $O=6$}} & LSTM \(W_{ih}, W_{hh}, b\) & \(1{\times}32,\;8{\times}32,\;32\) & 320 \\
& Label embeddings (\(h_0\), \(c_0\)) & \(2{\times}8,\;2{\times}8\) & 32 \\
& Hidden layer \(W_1, b_1\) & \(8\times6,\;6\) & 54 \\
& Output layer \(W_2, b_2\) & \(6\times1,\;1\) & 7 \\
\cmidrule{2-4}
& \textbf{Total} & & \textbf{413} \\
\midrule
\multirow{6}{*}{\shortstack[l]{PixelCNN~\cite{oord2016pixel}\\$H=6$}} & Label embedding & \(2\times6\) & 12 \\
& Masked conv.~1 (weights, bias) & \(3{\times}3{\times}1{\times}6,\;6\) & 60 \\
& Masked conv.~2 (weights, bias) & \(3{\times}3{\times}6{\times}6,\;6\) & 330 \\
& \(1{\times}1\) conv.\ (weights, bias) & \(6\times1,\;1\) & 7 \\
& Output layer (weights, bias) & \(1\times2,\;2\) & 4 \\
\cmidrule{2-4}
& \textbf{Total} & & \textbf{413} \\
\midrule
\multirow{7}{*}{\shortstack[l]{CVAE~\cite{sohn2015cvae}\\$H=3$, $Z=4$, $E=5$}} & Encoder \(W_1, b_1\) & \(49\times3,\;3\) & 150 \\
& Encoder \(W_\mu, b_\mu\) & \(3\times4,\;4\) & 16 \\
& Encoder \(W_{\log\sigma^2}, b_{\log\sigma^2}\) & \(3\times4,\;4\) & 16 \\
& Label embedding & \(2\times5\) & 10 \\
& Decoder \(W_1, b_1\) & \((4{+}5)\times3,\;3\) & 30 \\
& Decoder \(W_2, b_2\) & \(3\times49,\;49\) & 196 \\
\cmidrule{2-4}
& \textbf{Total} & & \textbf{418} \\
\midrule
\multirow{4}{*}{\shortstack[l]{RBM~\cite{hinton2012rbm}\\$H=7$}} & Weights \(W\) & \(49\times7\) & 343 \\
& Biases \(b_v, b_h\) & \(49,\;7\) & 56 \\
& Label embedding & \(2\times7\) & 14 \\
\cmidrule{2-4}
& \textbf{Total} & & \textbf{413} \\
\bottomrule
\end{tabular}}
\end{table}

\subsubsection{Classical Baselines --- Time-Series Prediction}

Table~\ref{tab:classical_ts} lists the parameters of the classical time-series baselines defined in Appendix~\ref{App:ClassicalBaselineDesc}.

\begin{table}[!t]
\centering
\caption{Parameter counts of the classical time-series baselines.}
\label{tab:classical_ts}
\begin{tabular}{lcp{4cm}}
\toprule
\textbf{Model} & \textbf{Params} & \textbf{Note} \\
\midrule
MA & 0 & Fixed window (\(W=L_{\mathrm{seq}}=10\)) \\
Momentum & 0 & Na\"{i}ve persistence \\
LinearReg & 2 & Ordinary least squares; re-fitted per step \\
ARIMA (Value)~\cite{brockwell2016timeseries} & \(\approx11\) & Autoregression on price; lags\(=\min(10,\,t/3)\) \\
ARIMA (Rate)~\cite{brockwell2016timeseries} & \(\approx11\) & Autoregression on return series \\
\bottomrule
\end{tabular}
\end{table}

\subsubsection{Quantum Baselines --- Time-Series Prediction}

Table~\ref{tab:quantum_params} lists the parameters of the QRC and the vQRNN of Appendix~\ref{App:QuantumBaselines}; both have 78 trainable parameters, and their remaining coefficients are fixed.
In the QRC, only the weights of the linear readout \(\hat{y}=\sum_{m=1}^{78}w_mF_m\) on the features \(F_m\in\{\langle Z_i\rangle,\langle Z_iZ_j\rangle\}\) are trained, by a single least-squares fit to the exact features of the 160 training windows; unlike Ref.~\cite{mujal2023qrc}, the readout has no bias.
The reservoir \(H=\frac{h}{2}\sum_iZ_i+\sum_{i<j}J_{ij}X_iX_j\) couples all 12 qubits, with \(J_{ij}\sim U[-J_s/2,J_s/2]\), \(h=10J_s\), and time step \(\Delta t=10/J_s\), as in Ref.~\cite{mujal2023qrc}.
In the vQRNN, each of the two layers applies \(R_x(\alpha)R_z(\beta)R_x(\gamma)\) to every qubit, followed by the fixed entangler \(e^{-iH_{\mathrm{int}}\tau}\) with \(H_{\mathrm{int}}=\sum_ja_jX_j+\sum_{j<k}J_{jk}Z_jZ_k\), \(a_j,J_{jk}\sim U[-1,1]\), and \(\tau=0.2\); the six output weights \(w_i\) replace the single scalar of Ref.~\cite{takaki2021learning}.
The fixed coefficients of both models are drawn once from a fixed random seed and are not trained.

\begin{table}[!t]
\centering
\caption{Parameter counts of the quantum time-series baselines.
Fixed coefficients are listed with a count of zero.}
\label{tab:quantum_params}
\resizebox{\columnwidth}{!}{\begin{tabular}{lllc}
\toprule
\textbf{Model} & \textbf{Parameter} & \textbf{Shape} & \textbf{Count} \\
\midrule
\multirow{4}{*}{\shortstack[l]{QRC~\cite{mujal2023qrc}\\12 qubits}} & Readout weights on \(\langle Z_i\rangle\) & \(12\) & 12 \\
& Readout weights on \(\langle Z_iZ_j\rangle\) & \(66\) & 66 \\
& Reservoir \(J_{ij}\), \(h\) (fixed) & \(66,\;1\) & 0 \\
\cmidrule{2-4}
& \textbf{Total} & & \textbf{78} \\
\midrule
\multirow{4}{*}{\shortstack[l]{vQRNN~\cite{takaki2021learning}\\12 qubits}} & Rotation angles \(R_xR_zR_x\) & \(2\times12\times3\) & 72 \\
& Entangler \(a_j\), \(J_{jk}\) (fixed) & \(12,\;66\) & 0 \\
& Output weights \(w_i\) & \(6\) & 6 \\
\cmidrule{2-4}
& \textbf{Total} & & \textbf{78} \\
\bottomrule
\end{tabular}}
\end{table}

\subsection{Evaluation Metrics}
\label{App:EvalMetrics}

This section provides formal definitions and intuitive descriptions of all evaluation metrics used in the experiments.
All generated samples are binarized as \(\tilde{x}=\mathbbm{1}[x>0.5]\) before any generative metric computation.
Let \(N_g\) and \(N_r\) denote the number of generated and real samples respectively, and \(D=49\) be the dimensionality of a \(7{\times}7\) image.

\subsubsection{Digit Generation Metrics}

\paragraph{Generation quality}
\textit{CNN accuracy} measures the \emph{structural validity} of generated samples---whether they are recognizable as their intended digit class.
A convolutional neural network classifier (implemented in Flax~\cite{flax2020}) trained on real binary MNIST images is used as a proxy for structural correctness.
High CNN accuracy indicates that generated samples carry the class-discriminative features of the target digit; low accuracy indicates blurred or ambiguous shapes.
Formally:
\begin{equation}
\mathrm{CNN\,Acc} = \frac{1}{N_g}\sum_{i=1}^{N_g} \mathbbm{1}\!\left[f_{\mathrm{CNN}}(\tilde{x}_i)=y_i\right] \times100
\end{equation}

\textit{Binary Fr\'{e}chet distance (BFD)} measures the \emph{distributional discrepancy} between the generated and real sample sets.
It is adapted from the Fr\'{e}chet Inception Distance~\cite{heusel2017fid}, but it is computed directly on the 49-dimensional binary pixel vectors instead of on the features of a pretrained network: \(\boldsymbol{\mu}_r\), \(\boldsymbol{\mu}_g\) and \(\Sigma_r\), \(\Sigma_g\) are the means and covariance matrices of the binarized pixels of the real and generated samples, and a diagonal regularizer \(10^{-6}I\) is added to each covariance matrix for numerical stability.
A lower BFD indicates that the first two moments of the generated pixel distribution are closer to those of the real data.
Formally:
\begin{equation}
\mathrm{BFD} = \|\boldsymbol{\mu}_r-\boldsymbol{\mu}_g\|^2 +\mathrm{Tr}\!\left(\Sigma_r+\Sigma_g -2(\Sigma_r\Sigma_g)^{1/2}\right)
\end{equation}

\paragraph{Sample diversity}
\textit{Hamming diversity (HD)} quantifies the \emph{average pairwise dissimilarity} among generated samples within each class, measured using the Hamming distance between binary vectors.
Higher values indicate that the model produces a richer variety of distinct patterns rather than repeatedly generating the same sample.
It is averaged over classes to account for class-specific generation:
\begin{equation}
\mathrm{HD} = \frac{1}{|\mathcal{C}|}\sum_{c\in\mathcal{C}} \frac{2}{n_c(n_c-1)}\sum_{i<j} \frac{d_H\!\left(\tilde{x}_i^{(c)},\tilde{x}_j^{(c)}\right)}{D} \times100
\end{equation}

\textit{Uniqueness} measures the \emph{proportion of non-duplicate samples} in the generated set.
A model that repeatedly outputs the same pattern will have low uniqueness; a model that produces novel, distinct samples at every step will have high uniqueness.
It is computed by packing each binary sample into an integer and counting distinct values:
\begin{equation}
\mathrm{Uniq} = \frac{|\{\mathrm{pack}(\tilde{x}_i):i=1,\ldots,N_g\}|}{N_g} \times100
\end{equation}

\paragraph{Meaningful generalization}
\textit{Novelty} measures the \emph{percentage of generated samples that do not appear verbatim in the training set}.
While high diversity is desirable, trivially copying training samples would yield high quality but no generalization.
Novelty ensures the model is not simply memorizing and replaying training data:
\begin{equation}
\mathrm{Nov} = \frac{|\{\tilde{x}_g:\mathrm{pack}(\tilde{x}_g) \notin\mathcal{S}_{\mathrm{real}}\}|}{N_g} \times100
\end{equation}

\textit{Coverage} (\(k\)-nearest neighbors (\(k\)-NN), \(k=5\))~\cite{naeem2020reliable} measures \emph{how well the generated distribution covers the real data distribution}: it is the fraction of real samples whose \(k\)-nearest-neighbor ball, built from the other real samples, contains at least one generated sample.
High coverage implies that the model covers the modes of the real distribution.
Low coverage, even with high CNN accuracy, indicates mode dropping (the model only generates a subset of the true diversity).
Coverage is computed on random subsets of at most 500 real and 500 generated samples:
\begin{equation}
\mathrm{Coverage} = \frac{1}{N_r}\sum_{i=1}^{N_r} \mathbbm{1}\!\left[\min_j d_H(r_i,g_j)\le r_k(r_i)\right] \times100
\end{equation}
where \(r_k(r_i)\) is the Hamming distance from \(r_i\) to its \(k\)-th nearest neighbor among the other real samples.

\textit{H-mean} is the harmonic mean of novelty and coverage, analogous to the \(F_1\) summary of precision and recall~\cite{sajjadi2018precision}, and captures the \emph{quality--diversity trade-off} in a single scalar.
A model that memorizes training data achieves high coverage but low novelty; a model that generates only random noise achieves high novelty but low coverage.
H-mean rewards models that achieve both simultaneously:
\begin{equation}
\mathrm{H\text{-}Mean} = \frac{2\cdot\mathrm{Coverage}\cdot\mathrm{Nov}}{\mathrm{Coverage}+\mathrm{Nov}+\varepsilon}
\end{equation}

\subsubsection{Time-Series Prediction Metrics}

Following Sec.~\ref{sec:ts_setup}, we evaluate the forecasts with trading-oriented metrics, together with rate RMSE as a precision reference.

Throughout, \(y_t\) denotes the opening price on day \(t\), and \(\hat{y}_t\) the predicted opening price.
For the HQRNN, \(\hat{y}_t\) is obtained by compounding all predicted rates from the initial price \(y_0\) (Sec.~\ref{sec:ts_protocol}); for the classical baselines, it is the one-step forecast of Appendix~\ref{App:ClassicalBaselineDesc}.
The HQRNN forecast is thus never re-anchored to the observed price: its trading decisions and the predicted return rate \(\hat{r}_t\) defined below include the prediction error accumulated since the first evaluation day, whereas for the re-anchored classical baselines \(\hat{r}_t\) reduces to the one-step predicted rate, so that rate RMSE is a stricter measure for the HQRNN.
On each day, the predicted price is compared with the previous opening price: the action is \emph{buy} if \(\hat{y}_t>y_{t-1}(1+\epsilon)\), \emph{sell} if \(\hat{y}_t<y_{t-1}(1-\epsilon)\), and \emph{hold} otherwise, with a neutral band \(\epsilon=10^{-9}\)~\cite{moody2001trading}.
We use a hold-asset or hold-cash strategy without short positions: the position \(\mathrm{pos}_t\in\{0,1\}\) indicates whether the asset (\(\mathrm{pos}_t=1\)) or cash (\(\mathrm{pos}_t=0\)) is held; it is set to 1 by a buy and to 0 by a sell, and a hold leaves it unchanged, \(\mathrm{pos}_t=\mathrm{pos}_{t-1}\).
The decision to compare the predicted absolute price with the previous opening price---rather than using the sign of the predicted rate directly---follows the framework in which the model's forecast value acts as an estimate of fair value, and positions are taken based on the discrepancy between this estimated value and the current market price~\cite{moody2001trading}.
Define the actual and predicted return rates
\begin{equation}
r_t^{\mathrm{act}} = \frac{y_t-y_{t-1}}{y_{t-1}}\times100, \qquad \hat{r}_t = \frac{\hat{y}_t-y_{t-1}}{y_{t-1}}\times100,
\end{equation}
and the step return \(r_t=\mathrm{pos}_t\, r_t^{\mathrm{act}}/100\) with cumulative return curve \(C_t=\prod_{\tau=1}^{t}(1+r_\tau)\).

\textit{Total return} is the overall \emph{cumulative profit or loss} from the trading strategy over the evaluation window, expressed as a percentage.
It is the primary measure of profitability:
\begin{equation}
\mathrm{Return} = \left(\prod_{t=1}^{T}(1+r_t)-1\right)\times100\%
\end{equation}

\textit{Sharpe ratio}~\cite{sharpe1994sharpe} is the \emph{risk-adjusted return}, the annualized mean daily return divided by the annualized standard deviation of daily returns.
A higher Sharpe ratio indicates better return per unit of risk.
A ratio above 1 is generally considered acceptable; above 2 is considered strong.
We annualize with \(\sqrt{252}\) for both datasets: Bitcoin trades on all 365 days of the year, but the same factor is used for consistency with the S\&P~500:
\begin{equation}
\mathrm{Sharpe} = \frac{\bar{r}\sqrt{252}}{\hat{\sigma}_r}, \quad \hat{\sigma}_r = \sqrt{\frac{1}{T-1}\sum_{t=1}^{T}(r_t-\bar{r})^2}
\end{equation}

\textit{Maximum drawdown (MDD)} measures the \emph{worst peak-to-trough decline} in the cumulative return curve over the evaluation period.
It quantifies the worst-case downside risk a trader would have experienced, and is reported as a positive percentage.
A smaller MDD indicates better capital preservation:
\begin{equation}
\mathrm{MDD} = \max_{1\le t\le T} \left(1-\frac{C_t}{\displaystyle\max_{s\le t}C_s}\right) \times100\%
\end{equation}

\textit{Rate RMSE} is the root-mean-square error (RMSE) between predicted and actual return rates.
While low RMSE does not guarantee profitable signals~\cite{maciejowska2025evaluation}, it is reported as a baseline precision reference to facilitate comparison with classical forecasting literature:
\begin{equation}
\mathrm{RMSE} = \sqrt{\frac{1}{T}\sum_{t=1}^{T} \left(\hat{r}_t-r_t^{\mathrm{act}}\right)^2}
\end{equation}

\textit{Directional accuracy (DA)} measures the \emph{percentage of time steps at which the model correctly predicts the direction of price movement} (up vs.\ down).
This is arguably the most practically important precision metric: a model that consistently gets directions right can be profitable even if its magnitude estimates are imperfect:
\begin{equation}
\mathrm{DA} = \frac{1}{T}\sum_{t=1}^{T} \mathbbm{1}\!\left[\mathrm{sgn}(\hat{r}_t) =\mathrm{sgn}(r_t^{\mathrm{act}})\right] \times100\%
\end{equation}

\textit{Information coefficient (IC)} is the \emph{Pearson correlation} between predicted and actual return rates.
IC is widely used in quantitative finance as a measure of forecast skill that does not depend on the scale of the predicted rates.
IC~$>0$ indicates positive forecasting skill; IC near 0 or negative indicates that the predictions carry no useful directional information.
Let \(\bar{\hat{r}}\) and \(\bar{r}^{\mathrm{act}}\) denote the means of \(\hat{r}_t\) and \(r_t^{\mathrm{act}}\) over the \(T\) evaluation days; then
\begin{equation}
\mathrm{IC} = \frac{\displaystyle\sum_{t=1}^{T} (\hat{r}_t-\bar{\hat{r}})(r_t^{\mathrm{act}}-\bar{r}^{\mathrm{act}})}{\sqrt{\displaystyle\sum_{t=1}^{T}(\hat{r}_t-\bar{\hat{r}})^2 \sum_{t=1}^{T}(r_t^{\mathrm{act}}-\bar{r}^{\mathrm{act}})^2}}
\end{equation}

\subsection{Classical Baseline Model Descriptions}
\label{App:ClassicalBaselineDesc}

This subsection provides formal definitions of the four classical time-series forecasting baselines used in the comparison.
All baselines operate on the same rate-of-change sequence \(\{r_t\}_{t=1}^{T}\) where \(r_t=(y_t-y_{t-1})/y_{t-1}\), and predictions \(\hat{r}_{t+1}\) are converted to absolute price forecasts via \(\hat{y}_{t+1}=y_t(1+\hat{r}_{t+1})\), i.e., re-anchored to the most recent observed price.

\paragraph{Moving Average (MA)}
The MA baseline predicts the next rate as the simple arithmetic mean of the most recent \(W\) observed rates (window size \(W=L_{\mathrm{seq}}=10\))~\cite{brockwell2016timeseries}:
\begin{equation}
\hat{r}_{t+1}^{\mathrm{MA}} = \frac{1}{W}\sum_{k=0}^{W-1}r_{t-k}
\end{equation}

\paragraph{Na\"{i}ve Persistence (Momentum)}
The Momentum (na\"{\i}ve persistence) baseline simply projects the most recently observed rate forward as the prediction for the next step~\cite{brockwell2016timeseries}.
It requires no parameters and serves as a lower bound for meaningful forecasting:
\begin{equation}
\hat{r}_{t+1}^{\mathrm{Mom}} = r_t
\end{equation}

\paragraph{Linear Regression}
Linear Regression fits a line through the most recent \(W\) observed rates and extrapolates it by one step.
The slope and intercept are re-estimated at each prediction step:
\begin{equation}
r_{t-W+\tau}=\alpha+\beta\,\tau+\varepsilon_\tau, \qquad\tau=1,\ldots,W
\end{equation}
\begin{equation}
\hat{\beta} = \frac{\sum_{\tau}(\tau-\bar{\tau})(r_{t-W+\tau}-\bar{r})}{\sum_{\tau}(\tau-\bar{\tau})^2}, \quad \hat{\alpha}=\bar{r}-\hat{\beta}\,\bar{\tau}
\end{equation}
\begin{equation}
\hat{r}_{t+1}^{\mathrm{LR}}=\hat{\alpha}+\hat{\beta}(W+1)
\end{equation}

\paragraph{ARIMA}
The ARIMA\((p,d,q)\) model~\cite{brockwell2016timeseries} is applied in two configurations: fitted to the absolute price series (Value) and to the rate-of-change series (Rate), with \(p=\min(10,\lfloor t/3\rfloor)\) and \(d=q=0\) (i.e., an autoregressive AR\((p)\) model refitted via rolling window):
\begin{equation}
r_t = c+\sum_{i=1}^{p}\phi_i\,r_{t-i}+\varepsilon_t, \qquad\varepsilon_t\sim\mathcal{N}(0,\sigma^2)
\end{equation}
\begin{equation}
\hat{r}_{t+1}^{\mathrm{AR}} = \hat{c}+\sum_{i=1}^{p}\hat{\phi}_i\,r_{t+1-i}
\end{equation}

\section{Performance on Time-Series Prediction}
\label{App:Performance}

\subsection{Ours + Classical Baselines}
\label{App:OursClassical}

\begin{figure}[htbp]
\centering
\includegraphics[width=\linewidth]{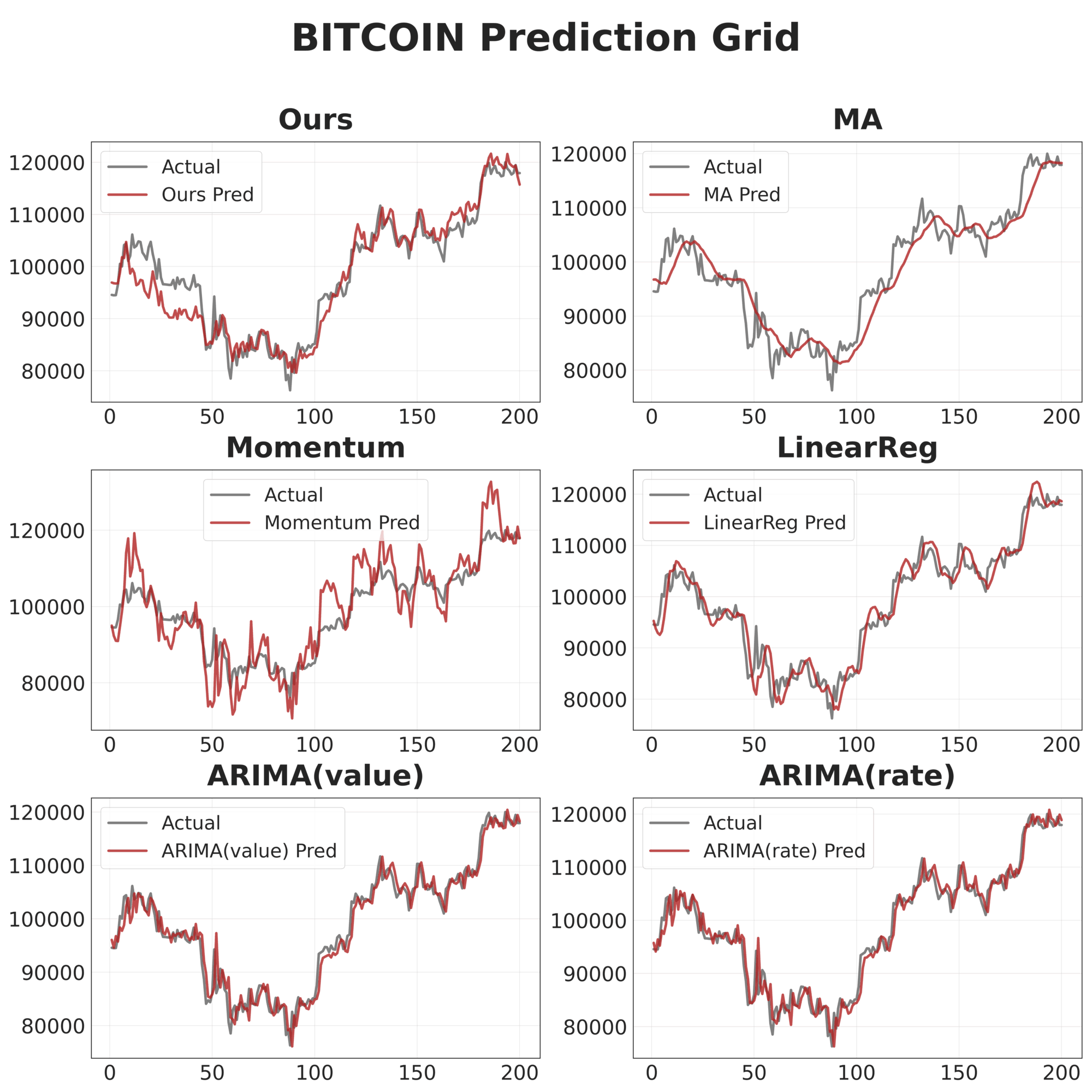}
\caption{Predicted and actual Bitcoin prices of the HQRNN and the five classical baselines over the 200-day evaluation window.}
\label{fig:ours_pred_btc}
\end{figure}

\begin{figure}[htbp]
\centering
\includegraphics[width=\linewidth]{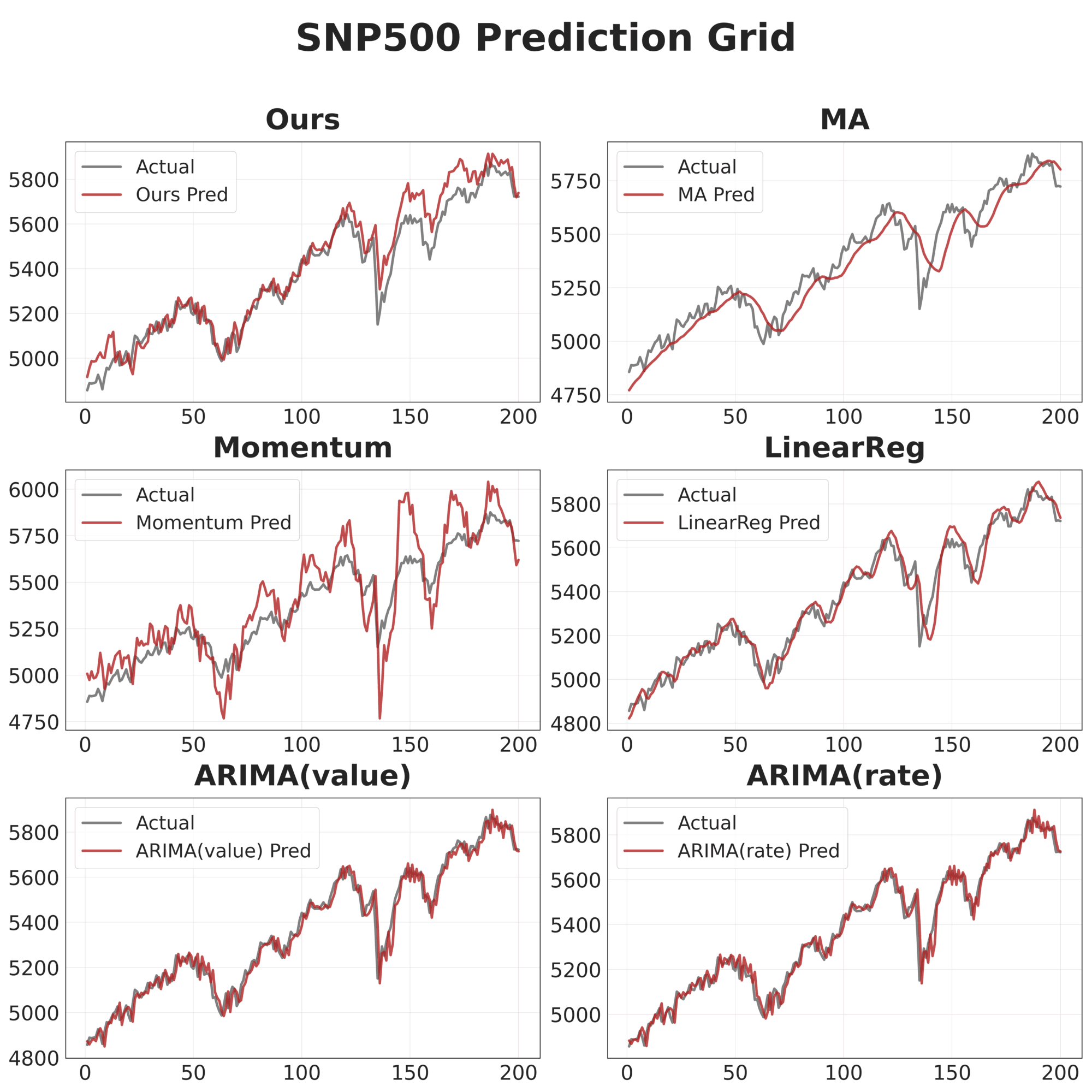}
\caption{Predicted and actual S\&P~500 prices of the HQRNN and the five classical baselines over the 200-day evaluation window.}
\label{fig:ours_pred_snp}
\end{figure}

\begin{figure}[htbp]
\centering
\includegraphics[width=\linewidth]{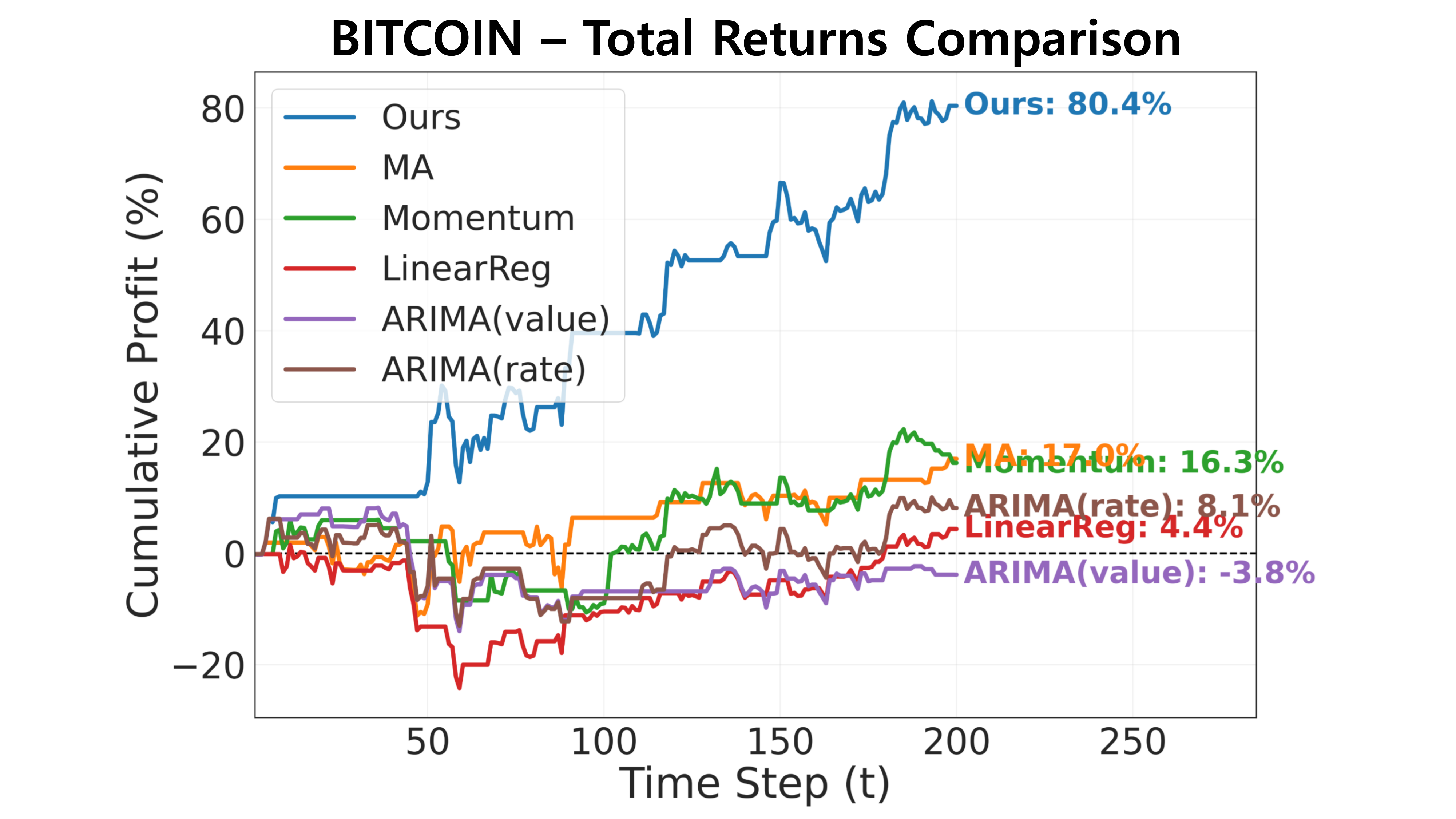}
\includegraphics[width=\linewidth]{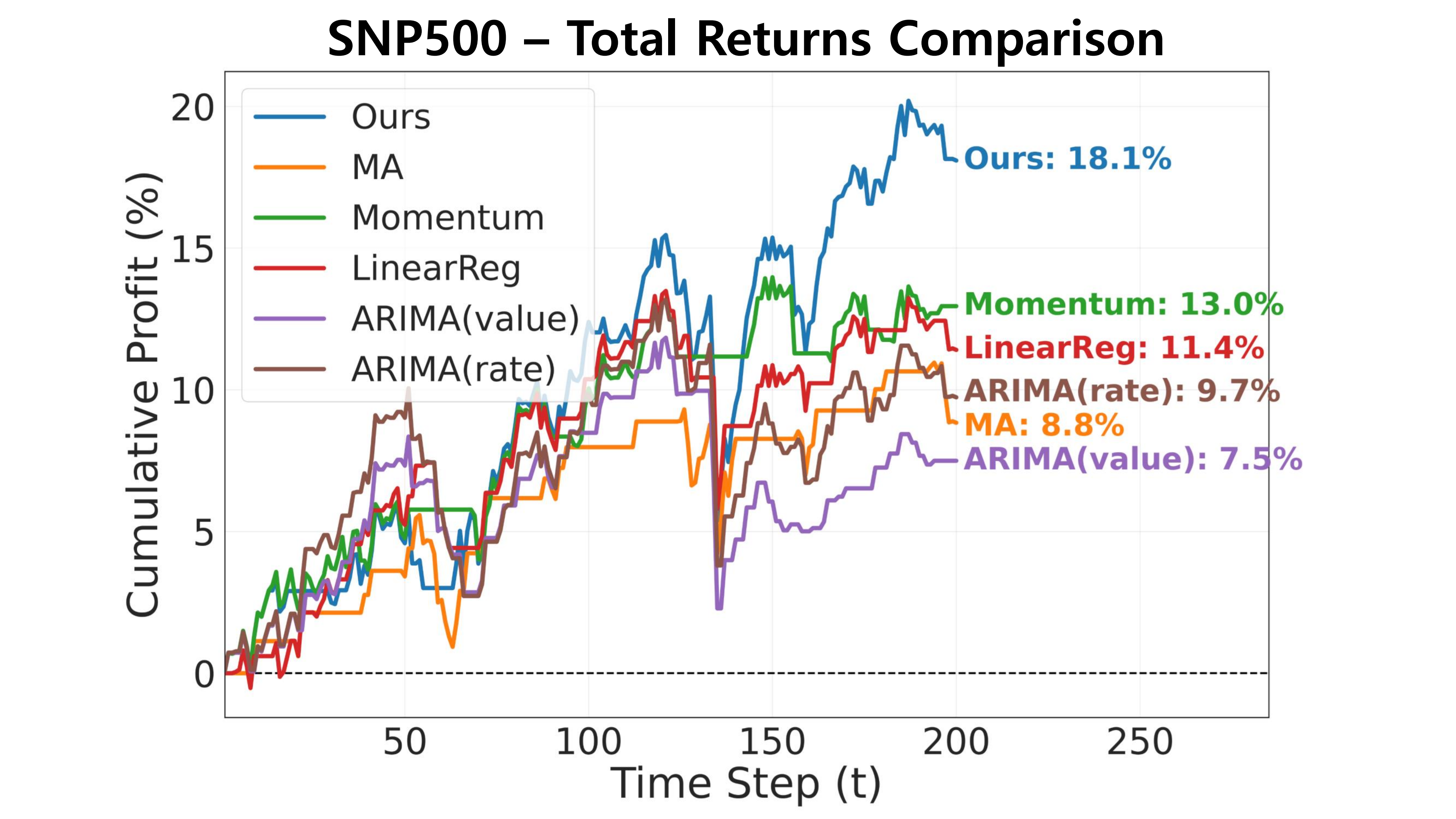}
\caption{Cumulative profit of the HQRNN and the five classical baselines over the 200-day evaluation window on Bitcoin (top) and the S\&P~500 (bottom).}
\label{fig:ours_returns}
\end{figure}

Full quantitative results for HQRNN and all classical baselines are reported in Table~\ref{tab:performance} in the main text.
Figures~\ref{fig:ours_pred_btc}--\ref{fig:ours_returns} show the corresponding price trajectories and cumulative returns.

\subsection{Quantum Baselines}
\label{App:QuantumBaselines}

Table~\ref{tab:shots} reports two quantum models of the same size as the HQRNN, each with 12 qubits and 78 parameters.
The QRC of Mujal~et~al.~\cite{mujal2023qrc} is a fixed transverse-field Ising reservoir whose 12 observables $\langle Z_i\rangle$ and 66 observables $\langle Z_iZ_j\rangle$ are combined by a linear readout.
The vQRNN of Takaki~et~al.~\cite{takaki2021learning} is a two-layer variational circuit on six memory qubits and six input--output qubits, with output $\sum_i w_i\langle Z_i\rangle$.
For a fair comparison, both models use the same input window ($L_{\mathrm{seq}}=10$) as the HQRNN, and the vQRNN is trained with the same optimizer, FFF-mode scheduler, number of epochs, and batch size as the HQRNN (Table~\ref{tab:hyperparams}) instead of the BFGS optimizer of Ref.~\cite{takaki2021learning}, whereas the QRC readout is fitted once by least squares.
As for the HQRNN, training uses exact expectation values; with $n$ shots, the window of each prediction day is executed $n$ times and the expectation values are estimated from the $n$ measured bitstrings, and $\infty$ denotes exact expectation values.

\begin{table*}
\centering
\caption{Dependence of the QRC~\cite{mujal2023qrc} and the vQRNN~\cite{takaki2021learning} on the number of shots per prediction over the 200-day evaluation window (single run, seed 42).
$\infty$ denotes exact expectation values, and Buy \& Hold is a passive position held over the same 200-day window; the columns are those of Table~\ref{tab:performance}.}
\label{tab:shots}
\begin{tabular}{@{}llcccccc@{}}
\toprule
Model & Shots & Return (\%) $\uparrow$ & Sharpe $\uparrow$ & MDD (\%) $\downarrow$ & Rate RMSE $\downarrow$ & Dir.\ Acc.\ (\%) $\uparrow$ & Info.\ Coeff.\ $\uparrow$ \\
\midrule
\multicolumn{8}{l}{\textit{Panel A: Bitcoin}} \\
\midrule
\multirow{5}{*}{QRC} & 1 & 6.13 & 1.47 & 0.08 & 38.55 & 49.5 & 0.065 \\
& 10 & 17.43 & 0.76 & 24.78 & 25.16 & 52.0 & 0.072 \\
& 100 & 5.52 & 1.12 & 0.00 & 22.61 & 49.5 & 0.066 \\
& 1000 & 12.80 & 0.80 & 10.77 & 25.48 & 51.5 & 0.063 \\
& $\infty$ & 37.07 & 1.57 & 15.83 & 10.48 & 53.0 & 0.157 \\
\midrule
\multirow{5}{*}{vQRNN} & 1 & 18.15 & 0.90 & 15.83 & 12.61 & 52.5 & 0.081 \\
& 10 & 11.89 & 0.66 & 15.83 & 13.11 & 50.0 & 0.080 \\
& 100 & 7.89 & 0.47 & 19.07 & 12.63 & 52.0 & 0.087 \\
& 1000 & 7.89 & 0.47 & 19.07 & 12.88 & 52.0 & 0.084 \\
& $\infty$ & 7.89 & 0.47 & 19.07 & 12.83 & 52.0 & 0.085 \\
\midrule
Buy \& Hold & --- & 24.52 & 0.93 & 28.14 & --- & --- & --- \\
HQRNN & 1 & 80.39 & 2.80 & 13.35 & 3.49 & 55.5 & 0.229 \\
\midrule
\multicolumn{8}{l}{\textit{Panel B: S\&P~500}} \\
\midrule
\multirow{5}{*}{QRC} & 1 & 3.50 & 1.38 & 1.17 & 44.40 & 42.0 & 0.046 \\
& 10 & 2.45 & 0.96 & 1.32 & 30.63 & 41.5 & 0.057 \\
& 100 & 4.94 & 1.12 & 3.23 & 33.08 & 42.5 & 0.036 \\
& 1000 & 6.40 & 0.79 & 8.73 & 10.74 & 52.5 & -0.039 \\
& $\infty$ & 26.96 & 4.67 & 1.45 & 2.20 & 53.0 & 0.338 \\
\midrule
\multirow{5}{*}{vQRNN} & 1 & 10.46 & 1.55 & 4.36 & 2.58 & 45.0 & 0.182 \\
& 10 & 5.51 & 0.93 & 4.19 & 2.04 & 46.0 & 0.205 \\
& 100 & 7.67 & 1.29 & 4.19 & 2.41 & 45.5 & 0.200 \\
& 1000 & 16.29 & 2.41 & 4.19 & 1.98 & 52.0 & 0.198 \\
& $\infty$ & 17.02 & 2.50 & 4.19 & 1.96 & 52.5 & 0.201 \\
\midrule
Buy \& Hold & --- & 17.91 & 1.77 & 8.73 & --- & --- & --- \\
HQRNN & 1 & 18.09 & 1.90 & 8.73 & 1.43 & 60.5 & 0.098 \\
\bottomrule
\end{tabular}
\end{table*}

The trained vQRNN predicts almost the same rate on every day, so that its predicted price path is nearly a straight line, and increasing the number of shots only converges to this nearly constant prediction.

With exact expectation values, the QRC attains a high return over the 200 days, 160 of which are training days: 26.96\% on the S\&P~500 and 37.07\% on Bitcoin.
With a finite number of shots, this performance collapses, to 6.40\% and 12.80\% at 1000 shots.
Reference~\cite{mujal2023qrc} itself uses $N_{\mathrm{meas}}=1.5\times10^{6}$ measurements per expectation value, and on noisy hardware the $\infty$-shot results are not guaranteed.

\subsection{Performance Comparison}
\label{App:PerformanceComparison}

All experiments were conducted with five distinct random seeds.
Evaluation was performed over a 200-day inference window using both the best (lowest training loss) and final checkpoints; for runs using the FFF-mode scheduler, the checkpoint at the Fight-to-Flee transition was additionally recorded.
The ablations in this section use a separate 200-day evaluation window of the S\&P~500.
Three metrics are reported: total return under the hold-asset or hold-cash strategy (Appendix~\ref{App:EvalMetrics}) as a measure of profitability, maximum drawdown (MDD) as a measure of risk management, and rate RMSE as the canonical precision reference for rate-based training and inference.

\subsubsection{Depth}

\begin{figure}
\centering
\includegraphics[width=0.8\linewidth]{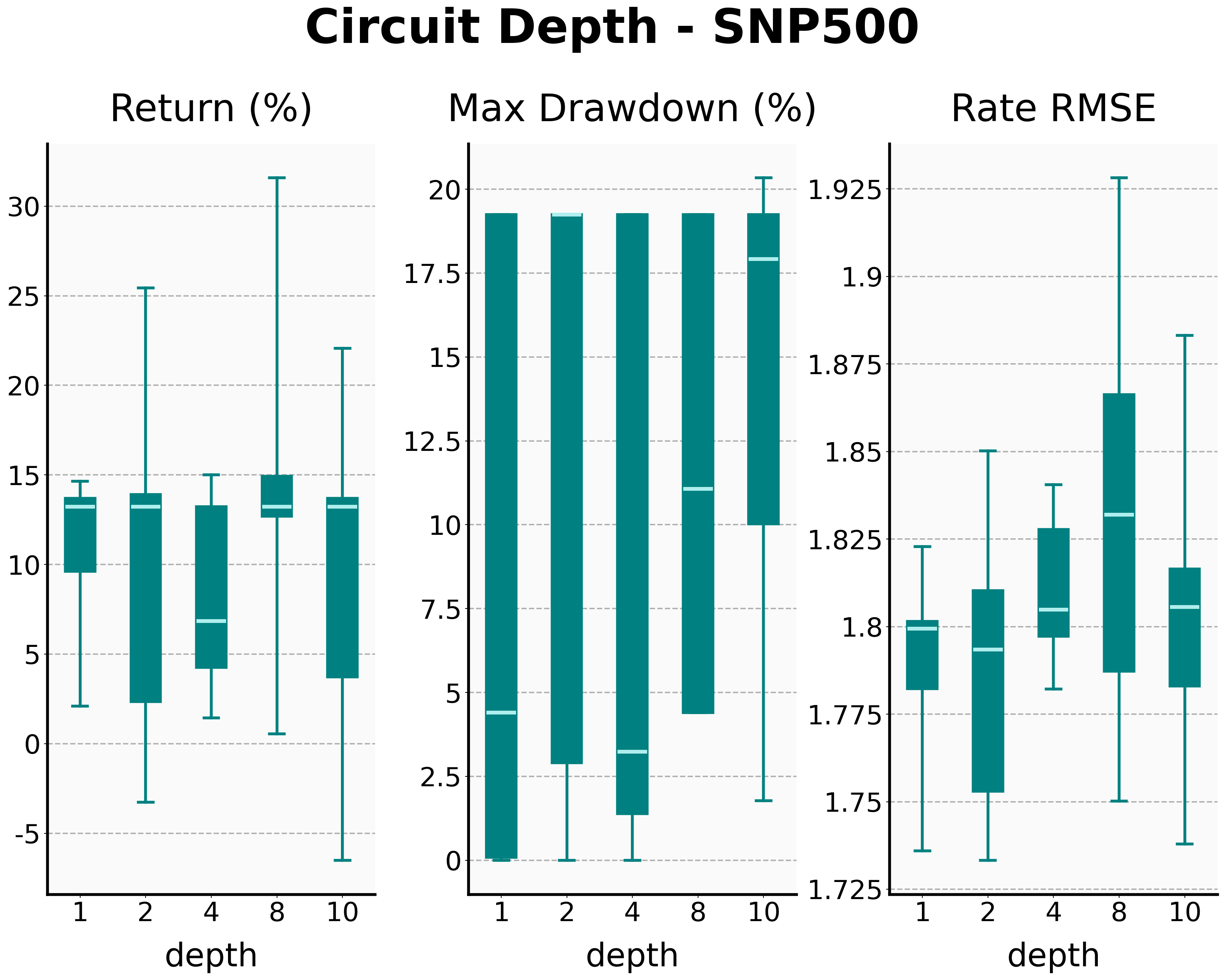}
\caption{Ablation over the circuit depth \(d\) on the S\&P~500.
Boxes span the interquartile range over five seeds, and white lines mark the medians.}
\label{fig:depth_snp}
\end{figure}

Figure~\ref{fig:depth_snp} shows results across circuit depths \(d\in\{1,2,4,8,10\}\) on the S\&P~500; for \(d=1\), the final \(U_3\) layer on Reg.D (Appendix~\ref{App:GateDerivation}) is included.
The passive buy-and-hold return over the 200-day window is 12.22\%; nearly all depth conditions exceed this benchmark, indicating that the HQRNN generates actionable directional signals across a wide range of circuit depths.
The median return at depth~1 is among the highest, and its spread across seeds is smaller than that of the deeper circuits, so that its performance does not rely on a few favorable seeds.
On the risk side, the realized maximum drawdown of the S\&P~500 over the same period was 17.6\%, whereas depths~1 and~4 both achieve a median MDD below 5\%.
Taking the circuit depth into account, depth~1 offers the best combination of return, risk, and stability across seeds at the lowest circuit cost, which motivated its adoption as the primary configuration (78 trainable parameters) in the main experiments.

\subsubsection{Qubit Number}

\begin{figure}
\centering
\includegraphics[width=0.8\linewidth]{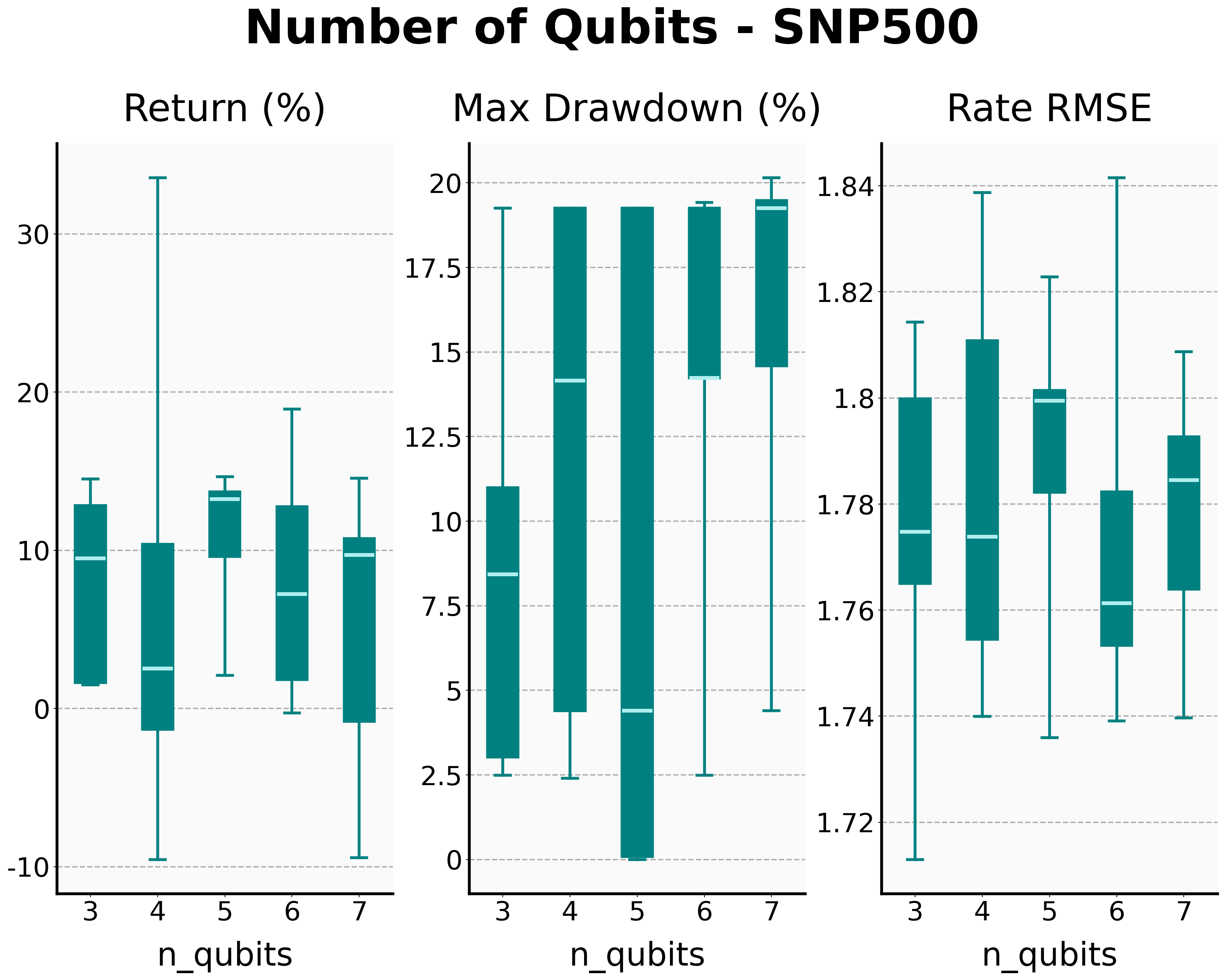}
\caption{Ablation over the register size \(n_D=n_H\) (\texttt{n\_qubits}) on the S\&P~500, displayed as in Fig.~\ref{fig:depth_snp}.}
\label{fig:qubits_snp}
\end{figure}

Figure~\ref{fig:qubits_snp} compares register sizes \(n_D=n_H\in\{3,4,5,6,7\}\), corresponding to \(\{8,16,32,64,128\}\) representable rate states, respectively.
\(n_D=5\) (32 rate states) achieves the best median return and the lowest median MDD, whereas \(n_D=6\) attains a lower median rate RMSE.
The median rate RMSE varies only within a narrow range (1.76--1.80) across all register sizes, indicating that the encoding resolution is sufficient for every tested size.
In the main experiments, we adopt \(n_D=n_H=6\) for its greater expressivity: it doubles the number of representable rate states, which at a fixed resolution doubles the range of representable rates, and it enlarges the hidden register.

\subsubsection{FFF-mode scheduler vs.\ Cosine Annealing}

\begin{figure}
\centering
\includegraphics[width=0.8\linewidth]{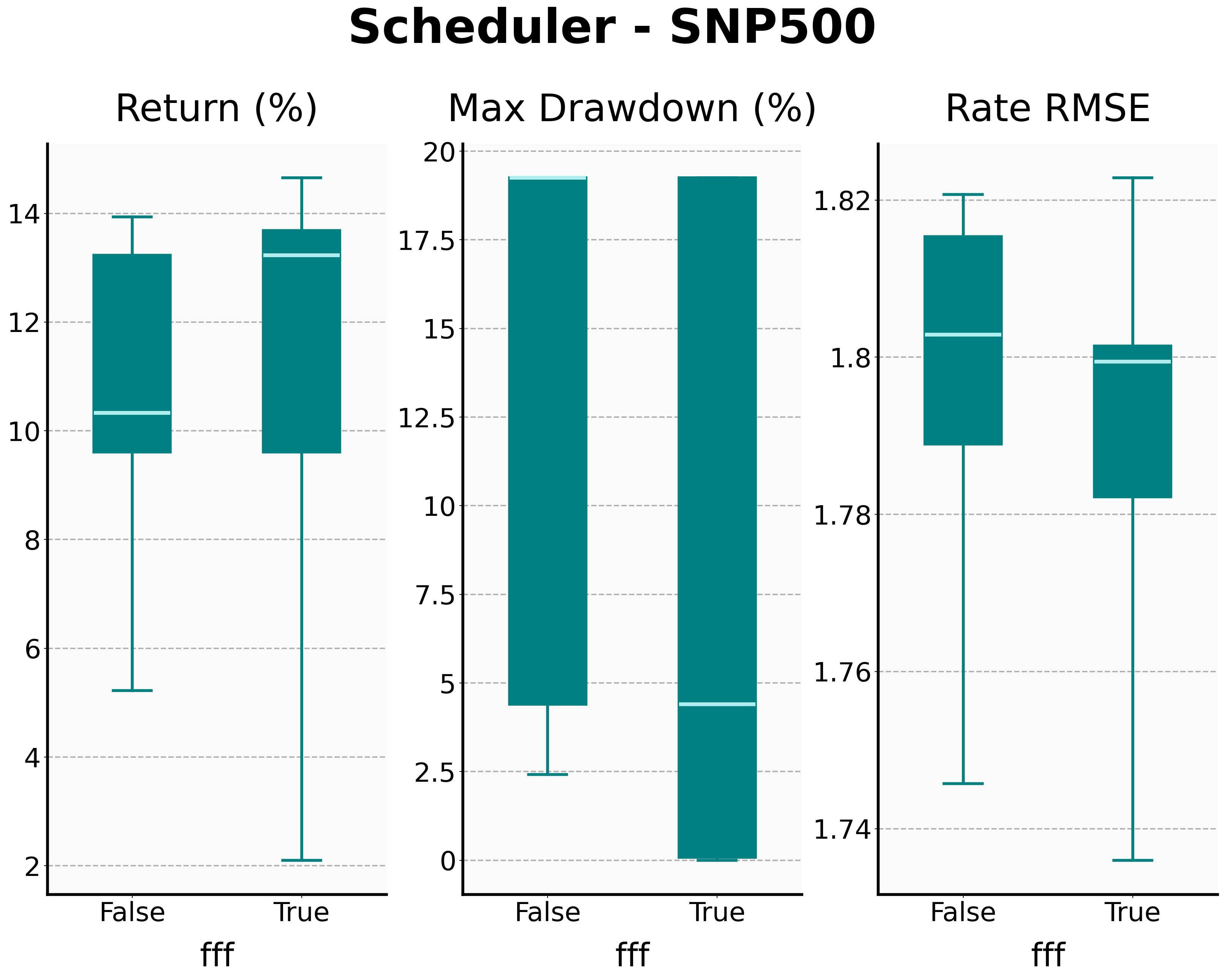}
\caption{Ablation over the learning-rate schedule on the S\&P~500, displayed as in Fig.~\ref{fig:depth_snp}.
\texttt{fff} = True and False denote the FFF-mode scheduler and cosine annealing, respectively.}
\label{fig:fff_snp}
\end{figure}

Figure~\ref{fig:fff_snp} compares the FFF-mode scheduler with standard cosine annealing on the S\&P~500.
With cosine annealing alone, the median return falls below the 12.22\% buy-and-hold benchmark, and the median MDD exceeds the realized market drawdown of 17.6\%, consistent with the fixed schedule settling in suboptimal minima that leave the model exposed to sustained losses.
With the FFF-mode scheduler, the median return rises above the buy-and-hold benchmark, and the median MDD falls below 5\%, a more than threefold reduction.
Rate RMSE also improves under the FFF-mode scheduler.
These results indicate that the FFF-mode scheduler improves time-series prediction as well as digit generation (Table~\ref{tab:ablation}).

\begin{figure}
\centering
\includegraphics[width=0.8\linewidth]{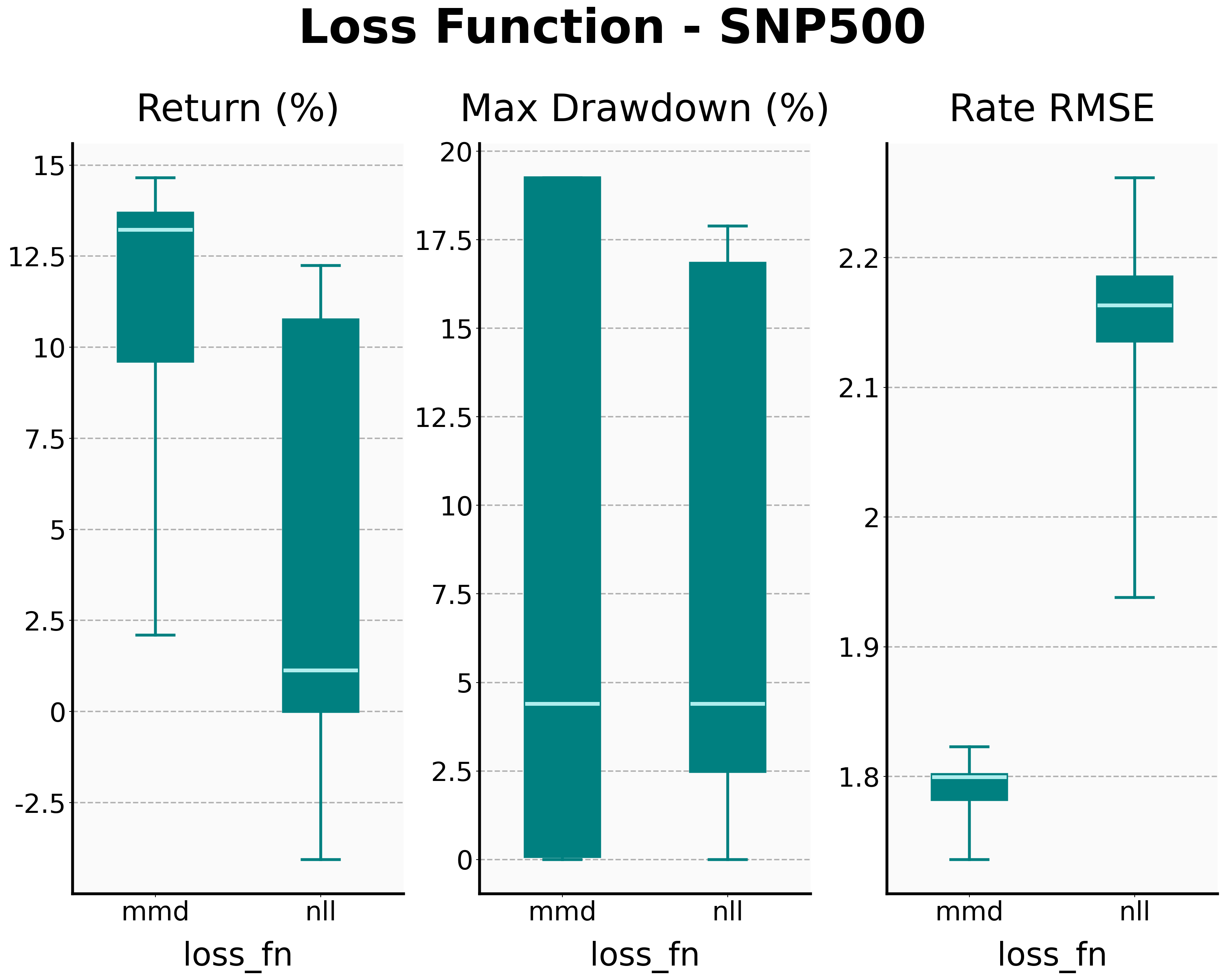}
\caption{Ablation over the training objective (MMD versus NLL) on the S\&P~500, displayed as in Fig.~\ref{fig:depth_snp}.}
\label{fig:loss_snp}
\end{figure}

\subsubsection{MMD vs.\ NLL Loss}

Figure~\ref{fig:loss_snp} compares maximum mean discrepancy (MMD) with negative log-likelihood (NLL) as the training objective.
NLL is impractical on physical quantum hardware, as it requires per-outcome probability estimates that diverge for unobserved outcomes at finite shot counts (Sec.~\ref{sec:related_training}).
We nevertheless include this controlled comparison, since NLL is a standard objective for generative training on classical hardware.
With NLL, the median return is close to zero, several runs incur losses, and the rate RMSE is substantially higher.
With MMD, most runs exceed the buy-and-hold benchmark, and the rate RMSE is markedly lower.
Negative returns are not specific to NLL, as they also occur in individual runs of other configurations (Figs.~\ref{fig:depth_snp} and~\ref{fig:qubits_snp}), but NLL lowers the performance distribution as a whole.
These results indicate that, for this task, MMD is preferable to NLL on empirical grounds as well, independently of hardware constraints.

\FloatBarrier

\bibliographystyle{apsrev4-2}
\bibliography{bibliography}

\end{document}